\documentclass[11pt,a4paper]{article}
\ifdefined\pdfminorversion\pdfminorversion=7\relax\fi
\usepackage[T1]{fontenc}
\usepackage[a4paper,textwidth=162mm,top=24mm,bottom=26mm,footskip=13mm]{geometry}
\usepackage{amsmath}
\usepackage{newtxtext,newtxmath}
\usepackage{mathrsfs,graphicx,booktabs,tabularx,placeins,microtype}
\usepackage[authoryear,round]{natbib}
\setcitestyle{aysep={},citesep={;}}
\usepackage[font=small,labelfont=bf,labelsep=period]{caption}
\usepackage{xcolor}
\definecolor{linkblue}{HTML}{314F72}
\usepackage[colorlinks=true,linkcolor=linkblue,citecolor=linkblue,urlcolor=linkblue]{hyperref}
\numberwithin{equation}{section}
\newcolumntype{Y}{>{\raggedright\arraybackslash}X}

\title{Mode-2 internal solitary waves and their oscillatory tails}
\author{Zihan Zhang, Qinghe Zhang, Tongqing Chen}
\date{}
\hypersetup{pdftitle={Mode-2 internal solitary waves and their oscillatory tails},pdfauthor={Zihan Zhang, Qinghe Zhang, Tongqing Chen}}
\begin{document}
\begin{center}
{\LARGE\bfseries Mode-2 internal solitary waves\\and their oscillatory tails\par}
\vspace{1.2em}
{\large Zihan Zhang, Qinghe Zhang and Tongqing Chen\par}
\vspace{.65em}
{\small State Key Laboratory of Hydraulic Engineering Intelligent Construction and Operation,\\Tianjin University, Tianjin, 300072, China\par}
\vspace{.4em}
{\small Corresponding author: Tongqing Chen, \href{mailto:tqchen@tju.edu.cn}{tqchen@tju.edu.cn}\par}
\end{center}

\begin{abstract}
Mode-2 internal solitary waves in the stratified ocean are nonlinear waves with opposing upper and lower isopycnal displacements. Some have been observed with trailing mode-1 wave trains. To explain tail formation and suppression in asymmetric continuous stratification, we present a complete numerical method for the Dubreil-Jacotin-Long equation. It combines preconditioned Newton--Krylov iteration with stratification parameter continuation to determine the wave speed, core and any accompanying tail in one steady solution. We find that the core can nonlinearly excite short mode-1 waves whose phase speed matches the core speed. Excitations from different core regions reinforce or cancel one another according to the short waves' horizontal phase, determining tail strength and polarity. A small-amplitude, narrowband packet with such a carrier propagates in the core's direction but moves backward relative to it because its group velocity is lower than the core speed. At fixed main-wave amplitude, increasing the upper pycnocline's share of the density jump weakens the lower lobe, whereas increasing the upper pycnocline's relative thickness weakens the upper lobe. Both changes strengthen the tail but produce opposite polarities at the same far boundary. Shifting both pycnoclines upward leaves the lobes nearly equal in amplitude. The tail strengthens, weakens and strengthens again after reversing polarity. Adjusting stratification parameters can yield tail-free solutions in asymmetric stratification. In these solutions the core can still excite phase-matched short waves locally, but contributions from different positions cancel exactly when summed according to the short waves' horizontal phase, leaving no persistent oscillatory mode-1 tail in the far field.
\end{abstract}

\section{Introduction}\label{sec:1}

Internal solitary waves (ISWs) play an important role in energy transfer and mixing in the stratified ocean. ISWs of the first and second baroclinic modes are commonly observed at sea. In mode-1 ISWs, isopycnals at different depths are displaced in the same direction. These waves have been observed on the New Jersey shelf \citep{Shroyer2011NewJerseyShelf}, in the northern South China Sea \citep{Yang2023Mode1Seaglider}, and in the central Andaman Sea \citep{Peng2026AndamanMode1}. In mode-2 ISWs, the upper and lower isopycnals are displaced in opposite directions. In recent years, these waves have been observed in several regions, including the continental slope of the northern South China Sea \citep{Yang2009Mode2Observations}, the New Jersey shelf \citep{Shroyer2010Mode2Shelf}, Heng-Chun Ridge \citep{Ramp2012Mode2HengChun}, and the Australian North West Shelf \citep{Rayson2019Mode2Observations}. Closed recirculation regions can form within the core of a large-amplitude mode-2 ISW, trapping some of the fluid so that it travels with the wave \citep{Salloum2012Mode2MassTransport}. The wave\textquotesingle s capacity for mass transport is closely linked to its core structure \citep{Brandt2014Mode2MassTransport, DeepwellStastna2016Mode2MassTransport}. Field observations and laboratory experiments have also shown that a propagating mode-2 ISW can be accompanied by a tail of short mode-1 waves \citep{Shroyer2010Mode2Shelf, CarrDaviesHoebers2015Mode2Stability}. Radiation of these short waves can carry energy away from the main wave and is an important factor in its decay during propagation.

Obtaining theoretical or numerical solutions for mode-2 ISWs is important for understanding the properties of these waves. Previous studies of mode-2 ISWs have used approaches ranging from weakly nonlinear long-wave approximations to fully nonlinear steady models. Weakly nonlinear theories, exemplified by the Korteweg--de Vries (KdV) equation, can describe the balance between nonlinearity and dispersion in small-amplitude long waves. The small-amplitude and long-wave assumptions, however, limit the applicability of their mode-2 ISW solutions \citep{Akylas1992OscillatoryTails, Tung1982LongMode2}. \citet{Zhang2027Mode2DJL} showed that at larger amplitudes, even when the KdV wave speed is close to the fully nonlinear value, the predicted wave width, available potential energy (APE), and internal flow can differ substantially from their fully nonlinear counterparts. A KdV wave field reconstructed with an invertible isopycnal mapping cannot contain a closed recirculating core. Adding a cubic nonlinear term to the KdV equation gives the Gardner-type extended KdV (eKdV) equation. In their comparison, eKdV gave a closer estimate of the fully nonlinear APE than KdV did, although an appreciable discrepancy in wave width remained. At still larger amplitudes, the second-order isopycnal reconstruction for eKdV can no longer yield single-valued density and velocity fields because the mapping loses invertibility. Another class of models represents the water column as three homogeneous layers of different densities. \citet{Barros2020StronglyNonlinear} used the three-layer Miyata--Choi--Camassa (MCC3) model, which retains full nonlinearity under the long-wave approximation, to study the profiles and solution families of finite-amplitude mode-2 ISWs. \citet{Doak2022Mode2DJL} solved the full Euler equations directly in the same three-layer setting and compared the resulting profiles with the MCC3 long-wave solutions. Both models confine the density jumps to two interfaces. This idealization omits the continuous variation of density in a real water column, making it difficult to examine directly how pycnocline thickness and the density gradient within each pycnocline affect the wave profile.

In a fluid whose density varies continuously with depth, the Dubreil-Jacotin-Long (DJL) equation can provide a fully nonlinear description of large-amplitude ISWs \citep{Long1953StratifiedFluidsI}. Numerical methods for computing mode-1 DJL solutions are now relatively well established. Given the stratification and boundary conditions, these methods can determine both the isopycnal displacement field of a large-amplitude ISW and its propagation speed for a prescribed amplitude or APE. \citet{TurkingtonEydelandWang1991DJL} prescribed the APE to set the wave strength and used variational iteration to compute the corresponding mode-1 profile and speed. \citet{DunphySubichStastna2011Spectral} adopted this iteration and used a spectral method to compute the isopycnal displacement field at each step, obtaining mode-1 solutions. Computations of mode-2 DJL waves have focused mainly on symmetric stratification. \citet{Tung1982LongMode2} solved the DJL equation by Newton iteration and obtained fully nonlinear, large-amplitude mode-2 solutions in symmetric stratification. \citet{Zhang2027Mode2DJL} proved that the target mode-2 displacement field in symmetric stratification has zero weighted projection onto the first long-wave mode of the background stratification at every horizontal position. Their proof relied on the field\textquotesingle s odd symmetry about the mid-depth plane. They therefore removed the mode-1 component introduced by numerical errors during the DJL spectral iteration and obtained fully nonlinear mode-2 solutions in symmetric stratification. \citet{LiZhang2026NeuralDJLPreprint} also computed mode-2 wave profiles in symmetric stratification using a neural network, constraining its output displacement field to be odd about the mid-depth plane.

In asymmetric stratification, the isopycnal displacement field need not be odd about the mid-depth plane. It can have a nonzero weighted projection onto the first long-wave mode of the background stratification. In calculations with a pycnocline offset, \citet{Zhang2027Mode2DJL} showed that if the zero-projection constraint is retained, the resulting wave field can leave a substantial residual in the original DJL equation even after the iteration has converged. It is therefore necessary to determine the core and its accompanying mode-1 tail together in a single steady solution. Recent studies have examined mode-2 DJL solutions in asymmetric stratification. \citet{Doak2022Mode2DJL} computed a multi-humped, tail-free DJL solution for a continuously stratified fluid with an asymmetric double-pycnocline profile and compared it with three-layer results. \citet{Doak2026ContinuousStratificationsPreprint} subsequently computed fully nonlinear mode-2 DJL solutions in asymmetric continuous stratification and examined the branch structure of multi-humped waves and their limiting profiles at large amplitudes. In their double-pycnocline cases, asymmetry arose from a common vertical shift of the two pycnoclines. Because the upper and lower pycnoclines had equal density jumps and equal thicknesses, those cases did not address the effects of density-jump asymmetry or pycnocline-thickness asymmetry. \citet{LiZhang2026NeuralDJLPreprint} applied a modal projection constraint similar to that of \citet{Zhang2027Mode2DJL} to the output of a neural network. Removing the long-wave mode-1 component from the displacement field yielded a quasi-steady mode-2 core in asymmetric stratification. They used the residual of the original DJL equation evaluated for this core as a wave source to estimate the mode-1 tail amplitude in a linear approximation, without solving directly for the mode-1 tail itself.

Indeed, when the speed of the main mode-2 wave in asymmetric stratification matches the phase speed of short mode-1 waves, a persistent mode-1 tail is usually present in the far field, although tail-free solutions are possible at particular parameter values. Some theoretical and numerical studies have examined the conditions for this resonance and whether tail-free solutions can exist when those conditions are met. \citet{Akylas1992OscillatoryTails} showed that, in the small-amplitude, long-wave limit, a persistent oscillatory tail can form in the far field when the speed of the main mode-2 wave lies within the range of linear mode-1 phase speeds. The tail consists of short mode-1 waves whose phase speed matches the speed of the main wave. The authors also discussed the selection of tail amplitude and phase and noted that the leading-order tail oscillation may vanish for particular parameter values. \citet{ShaVandenBroeck1997Stratification} retained non-Boussinesq effects in a fluid with a smooth density transition centered at mid-depth. They computed steady wave fields in which the main mode-2 wave coexisted with a mode-1 tail and identified particular solutions in which the tail oscillations nearly vanished. Using the full three-layer Euler equations, \citet{RusasGrue2002ConjugateFlows} obtained generalized solitary waves (GSWs) consisting of a main mode-2 wave and a mode-1 tail whose oscillations persist into the far field. By choosing particular parameter values, subsequent numerical studies of three-layer models and continuously stratified fluids obtained asymmetric embedded solitary waves (ESWs) whose speeds still lie within the range of linear mode-1 phase speeds even though the persistent tail is absent \citep{Barros2020StronglyNonlinear, Doak2022Mode2DJL, Doak2026ContinuousStratificationsPreprint}. These studies established the theoretical and numerical basis for understanding resonant tails and for selecting parameters that yield tail-free solutions. For finite-amplitude mode-2 waves in asymmetric continuous stratification, however, it remains unclear how contributions from the upper and lower parts of the core and from different horizontal positions combine to determine tail amplitude and polarity (i.e., whether the displacement of the fundamental harmonic of the mode-1 tail is upward or downward at a common far-field reference position). Existing studies have yet to explain how asymmetric pycnoclines alter the spatial contributions of the mode-2 core to the tail, or how the mode-1 tail is suppressed when the stratification still admits short waves of matching phase speed.

To address these questions, we propose a numerical method for obtaining full DJL solutions for steady wave fields with a single localized mode-2 core in a continuously stratified fluid with an asymmetric double-pycnocline profile. Given the stratification, the amplitude of the main wave, and the boundary conditions, the method can determine the mode-2 core and its accompanying mode-1 tail together in the same finite domain. We further show quantitatively how stratification asymmetry changes the relative effects of the upper and lower parts of the core on short waves whose phase speed matches the speed of the main wave. We also analyze the specific mechanism by which the mode-1 tail disappears.

The remainder of this paper is organized as follows. Section~\ref{sec:2} presents the mathematical model, the method for solving the full DJL equation for mode-2 ISWs in asymmetric stratification, and numerical verification. Section~\ref{sec:3} examines how different parts of the core act on short mode-1 waves whose phase speed matches the speed of the core, and explains how these contributions combine according to the horizontal phase of the short waves to form the tail. Section~\ref{sec:4} compares the effects of density-jump asymmetry, pycnocline-thickness asymmetry and pycnocline offset on the core and tail, and examines the conditions under which the persistent tail vanishes in the asymmetric stratifications considered here. Drawing on earlier work, Section~\ref{sec:5} discusses how phase-speed matching relates to the formation and suppression of the tail. It then uses group velocity to explain the direction in which small-amplitude mode-1 wave packets in the far field move relative to the core. Section~\ref{sec:6} summarizes the main conclusions. Appendix~\ref{sec:A} gives details of the numerical implementation. Appendix~\ref{sec:B} reports the numerical checks on the two tail-free solutions in Section~\ref{sec:4.3}.

\FloatBarrier

\section{Fully nonlinear solutions for mode-2 internal solitary waves}\label{sec:2}

\subsection{Mathematical formulation}\label{sec:2.1}

\subsubsection{Density distribution}\label{sec:2.1.1}

Consider a two-dimensional, continuously stratified fluid of depth \(H\), with background density \(\bar\rho(z)\), bounded above by a horizontal rigid lid and below by a rigid bed. The vertical coordinate \(z\) increases upward, with \(-H\leq z\leq0\).

Continuous density profiles formed by superposing two hyperbolic tangent transitions have been used in studies of mode-2 internal waves \citep{Terletska2016BreatherStep, Zhang2027Mode2DJL}. We adopt this functional form and vary the position, density change and width of each component to quantify asymmetry in the pycnocline as a whole and in the distribution of density gradients across its upper and lower parts. With \(\rho_0\) as the reference density, we write the total density change across the pycnocline as the sum of two hyperbolic tangent components,

\begin{equation}
\bar\rho(z)=\rho_0-
\frac{\Delta\rho_1}{2}\tanh\!\left(\frac{z-z_1}{d_1}\right)
-\frac{\Delta\rho_2}{2}\tanh\!\left(\frac{z-z_2}{d_2}\right),
\qquad -H<z_2<z_1<0.
\label{eq:2.1}
\end{equation}

The two hyperbolic tangent terms in \eqref{eq:2.1} represent density transitions centered at \(z_1\) and \(z_2\), respectively, with \(z_1\) above \(z_2\). The two transition regions can overlap, and their superposition determines the density profile across the entire pycnocline. For component \(j\) (\(j=1,2\)), \(\Delta\rho_j>0\) is the nominal density jump and \(d_j>0\) is the characteristic vertical thickness. Figure~\ref{fig:1}(a) marks \(z_1,z_2\) and the distance \(\ell\) between the two centers. The nominal density jump is the density change across the full asymptotic transition of a single component. The two jumps sum to \(\Delta\rho_{\mathrm{tot}}=\Delta\rho_1+\Delta\rho_2\). When extended upward and downward, the density profile approaches \(\rho_0-\Delta\rho_{\mathrm{tot}}/2\) and \(\rho_0+\Delta\rho_{\mathrm{tot}}/2\), respectively. The reference density \(\rho_0\) is thus the mean of these two limiting densities. In finite depth, the actual density difference between the bed and the lid is \(\bar\rho(-H)-\bar\rho(0)\). This difference is close to \(\Delta\rho_{\mathrm{tot}}\) when the pycnocline is sufficiently far from both boundaries.

Differentiating \eqref{eq:2.1} gives the squared buoyancy frequency of the background stratification,

\begin{equation}
\begin{aligned}
B(z)\equiv N^2(z)&=-\frac{g}{\rho_0}\frac{\mathrm d\bar\rho}{\mathrm dz}
=B_1(z)+B_2(z),\\
B_j(z)&=\frac{g\Delta\rho_j}{2\rho_0d_j}
\operatorname{sech}^{2}\!\left(\frac{z-z_j}{d_j}\right).
\end{aligned}
\label{eq:2.2}
\end{equation}

Here \(g\) is the acceleration due to gravity. Since \(B_1\) and \(B_2\) are both positive, the background density decreases monotonically with height. Each \(B_j\) is centered at \(z_j\) and has a peak value of \(g\Delta\rho_j/(2\rho_0d_j)\). At fixed \(\Delta\rho_j\), increasing \(d_j\) broadens the corresponding density transition and thus reduces its peak density gradient in magnitude. Figure~\ref{fig:1}(b) illustrates this relationship for components with equal density jumps. The thicker upper component has a lower peak and the thinner lower component a higher peak. The brackets mark the width scales \(d_1,d_2\), which together with the distance \(\ell=z_1-z_2\) between the centers control the degree of overlap between the two components. Superposition of the components determines the peak locations and shape of the total \(N^2\) profile, which may have one or two peaks.

\begin{figure}[htbp]
\centering
\includegraphics[width=\linewidth]{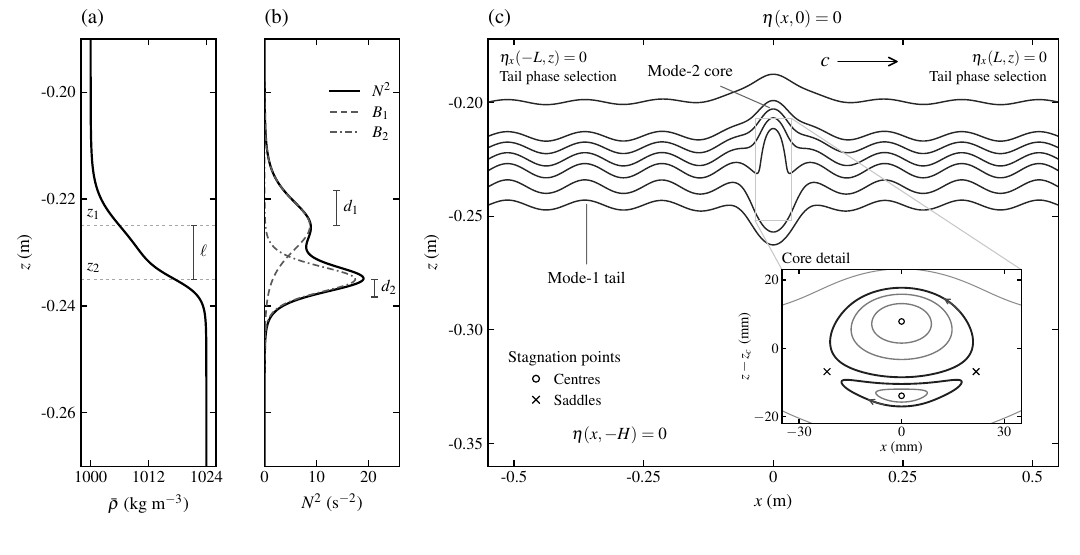}
\caption{Asymmetric stratification and the mode-2 ISW field. (a) Background density. (b) Squared buoyancy frequency and its two components. (c) Isopycnals of the wave field with its oscillatory tail. The inset shows an enlarged view of streamlines in the wave-moving frame within the core. Open circles and crosses mark elliptic and hyperbolic stagnation points, respectively. Arrows in the inset indicate the flow direction in the wave-moving frame, and \(z_c=(z_1+z_2)/2\). The equations around the panel indicate the conditions at the rigid lid, the rigid bed and the horizontal endpoints. All panels show the same case of pycnocline-thickness asymmetry.}
\label{fig:1}
\end{figure}

For the analysis that follows, we describe asymmetric stratification relative to a reference state in which \(N^2\) is symmetric about mid-depth. Let \(\ell\) be the distance between the component centers, \(d\) the mean thickness parameter and \(\Delta\rho\) the mean nominal density jump. We define

\begin{equation}
\begin{aligned}
z_{1,2}&=-\frac H2\pm\frac\ell2+h\epsilon_P,
&h&=\frac{H-\ell}{2},\\
\Delta\rho_{1,2}&=\Delta\rho(1\pm\epsilon_D),
&d_{1,2}&=d(1\pm\epsilon_T).
\end{aligned}
\label{eq:2.3}
\end{equation}

The parameter \(\epsilon_P\) specifies the pycnocline offset. The entire profile is shifted vertically by \(h\epsilon_P\), preserving the distance between the component centers and the shape of the profile. The density-jump asymmetry \(\epsilon_D\) redistributes the density change between the two components while keeping \(\Delta\rho_{\mathrm{tot}}=2\Delta\rho\) fixed. The pycnocline-thickness asymmetry \(\epsilon_T\) varies the thicknesses of the two components while keeping \((d_1+d_2)/2=d\) fixed. Here, pycnocline-thickness asymmetry refers specifically to asymmetry in this thickness parameter. The three parameters can be specified independently or varied in combination. Taking \(0<\ell<H\) and \(|\epsilon_P|,|\epsilon_D|,|\epsilon_T|<1\) keeps both component centers within the water column and both the density jumps and the width parameters positive. When all three asymmetry parameters are zero, \(N^2\) is symmetric about \(z=-H/2\).

Each of the three forms of asymmetry can also be expressed as a dimensionless ratio \(r\). For pycnocline offset, let \(h_{\mathrm U}=-z_1=h(1-\epsilon_P)\) be the distance from the rigid lid to the center of the upper component and \(h_{\mathrm L}=H+z_2=h(1+\epsilon_P)\) the distance from the center of the lower component to the rigid bed. The ratio is then \(r=h_{\mathrm L}/h_{\mathrm U}\). For density-jump asymmetry, we take \(r=\Delta\rho_1/\Delta\rho_2\). For pycnocline-thickness asymmetry, we take \(r=d_1/d_2\). By \eqref{eq:2.3}, all three ratios satisfy \(r=(1+\epsilon)/(1-\epsilon)\), or equivalently \(\epsilon=(r-1)/(r+1)\), with \(\epsilon\) denoting \(\epsilon_P\), \(\epsilon_D\) or \(\epsilon_T\), respectively. When one form of asymmetry is examined in isolation, the other two parameters are set to zero, so that \(r=1\) gives the same symmetric reference profile in each case. All panels in figure~\ref{fig:1} show the same case of pycnocline-thickness asymmetry, with \(d_1/d_2=2\), or equivalently \(\epsilon_T=1/3\), and \(\epsilon_P=\epsilon_D=0\).

\subsubsection{Governing equation and boundary conditions}\label{sec:2.1.2}

We treat the fluid as inviscid and incompressible, neglect rotation and use the Boussinesq approximation with the reference density \(\rho_0\) of Section~\ref{sec:2.1.1}. In the fixed frame, which is stationary relative to the rigid bed, the horizontal coordinate is \(x_{\mathrm{lab}}\) and the background velocity is zero. For a wave traveling horizontally at speed \(c>0\), we introduce the wave-moving coordinate \(x=x_{\mathrm{lab}}-ct\) and place the center of the core at \(x=0\). We seek the full wave field that retains its shape in this frame. In figure~\ref{fig:1}(c), the main mode-2 wave displaces isopycnals in opposite directions in the upper and lower parts of the pycnocline. The main wave and the oscillatory mode-1 tail outside the core together form a steady wave field. The phase speed of the tail matches the speed of the main wave.

We describe the wave profile by the isopycnal displacement \(\eta(x,z)\) and set \(q=z-\eta\) as the coordinate at which the background density is sampled. The displacement field and the wave speed satisfy the Dubreil-Jacotin-Long (DJL) equation \citep{DubreilJacotin1932PermanentWaves, Long1953StratifiedFluidsI, TurkingtonEydelandWang1991DJL}

\begin{equation}
F(\eta,c)\equiv\eta_{xx}+\eta_{zz}
+\frac{B(z-\eta)}{c^2}\eta=0.
\label{eq:2.4}
\end{equation}

The nonlinear coefficient is evaluated at the displaced coordinate \(z-\eta\), accounting for the change in the position at which the density gradient is sampled under finite displacement. We solve \eqref{eq:2.4} for the full displacement field comprising the core and its tail. For a given background stratification and boundary conditions, both \(\eta\) and \(c\) are unknown. Waves of different strengths are selected by the amplitude constraint in Section~\ref{sec:2.2}.

Once \(\eta\) and \(c\) are known, the density, the velocity in the fixed frame and the streamfunction in the wave-moving frame are given, respectively, by

\begin{equation}
\begin{aligned}
\rho(x,z)&=\bar\rho(q),\qquad q=z-\eta,\\
u&=c\eta_z,\qquad w=-c\eta_x,\\
\psi&=c(\eta-z)=-cq,\qquad
u-c=\psi_z,\quad w=-\psi_x
\end{aligned}
\label{eq:2.5}
\end{equation}

where \(u,w\) are the horizontal and vertical velocities in the fixed frame, respectively, and the corresponding velocity in the wave-moving frame is \((u-c,w)\). For zero background flow, the velocity of the DJL solution in the wave-moving frame is \((-c(1-\eta_z),-c\eta_x)\) \citep{StastnaLegare2024ShoalingPerspectives}. With the streamfunction convention \(u-c=\psi_z\), \(w=-\psi_x\) and the choice \(\psi=0\) at the rigid lid, integration gives \(\psi=c(\eta-z)=-cq\). In the relation \(\rho(x,z)=\bar\rho(q)\), \(q\) serves as a density label on each streamline, and the background profile gives the corresponding density. Since \(q\) is proportional to the streamfunction in the wave-moving frame, \(q\) is constant along each streamline in that frame. Density is therefore also conserved along each streamline, and the velocity given by \eqref{eq:2.5} satisfies incompressibility. Because the background density profile is monotonic, the isopycnals in figure~\ref{fig:1}(c) are also streamlines in the wave-moving frame. On each streamline, the density and the Bernoulli constant take their values from the quiescent background at the corresponding \(q\). We assume that this prescription for both quantities also applies on closed streamlines within the core that do not connect to the far field.

The main panel of figure~\ref{fig:1}(c) shows the local wave profile in the core and the adjacent tail. The annotations around the panel refer to the rigid lid, the rigid bed and the two horizontal endpoints \(x=\pm L\) of the full computational domain. At the rigid lid and bed, the isopycnal displacement vanishes everywhere along each boundary. Equation \eqref{eq:2.5} then gives \(w=0\), satisfying the impermeability condition. We select profiles that are symmetric about the core center \(x=0\), so that \(\eta(-x,z)=\eta(x,z)\). The horizontal slope therefore vanishes at the core center, and the full wave profile can be recovered from the solution on the right half-domain \(0\le x\le L\). The boundary conditions on the half-domain are

\begin{equation}
\eta(x,-H)=\eta(x,0)=0,\qquad
\eta_x(0,z)=\eta_x(L,z)=0.
\label{eq:2.6}
\end{equation}

The zero-slope condition at the far boundary allows the displacement \(\eta(L,z)\) to be nonzero. In the nearly sinusoidal tail in figure~\ref{fig:1}(c), for example, an isopycnal has a horizontal tangent at a crest or trough while still displaced from its background height. Such a tail can extend to the boundary of the computational domain. The prescribed half-domain length \(L\) and the zero-slope condition together constrain the phase of the tail at the endpoint.

\subsection{Numerical approach}\label{sec:2.2}

To obtain the mode-2 waveform and wave speed in asymmetric stratification at a prescribed amplitude of the main wave, we start with a mode-2 solution of the same amplitude (the maximum absolute isopycnal displacement near the core) in symmetric stratification. We then vary the stratification parameters in steps until the target asymmetric stratification is reached. Each step starts from the preceding solution. With the main-wave amplitude held fixed, we adjust the displacement field throughout the domain and the wave speed together to satisfy the DJL equation for the new stratification and the boundary conditions \eqref{eq:2.6}. Figure~\ref{fig:2}(a) shows how the stratification parameters are advanced, and figure~\ref{fig:2}(b) details the amplitude-constrained Newton correction at each trial stratification. This procedure yields the core and any accompanying tail together. Finally, we extract the mode-1 component of the displacement field far from the core to determine the amplitude and wavenumber of the tail. The numerical procedure is outlined below.

\begin{figure}[htbp]
\centering
\includegraphics[width=\linewidth]{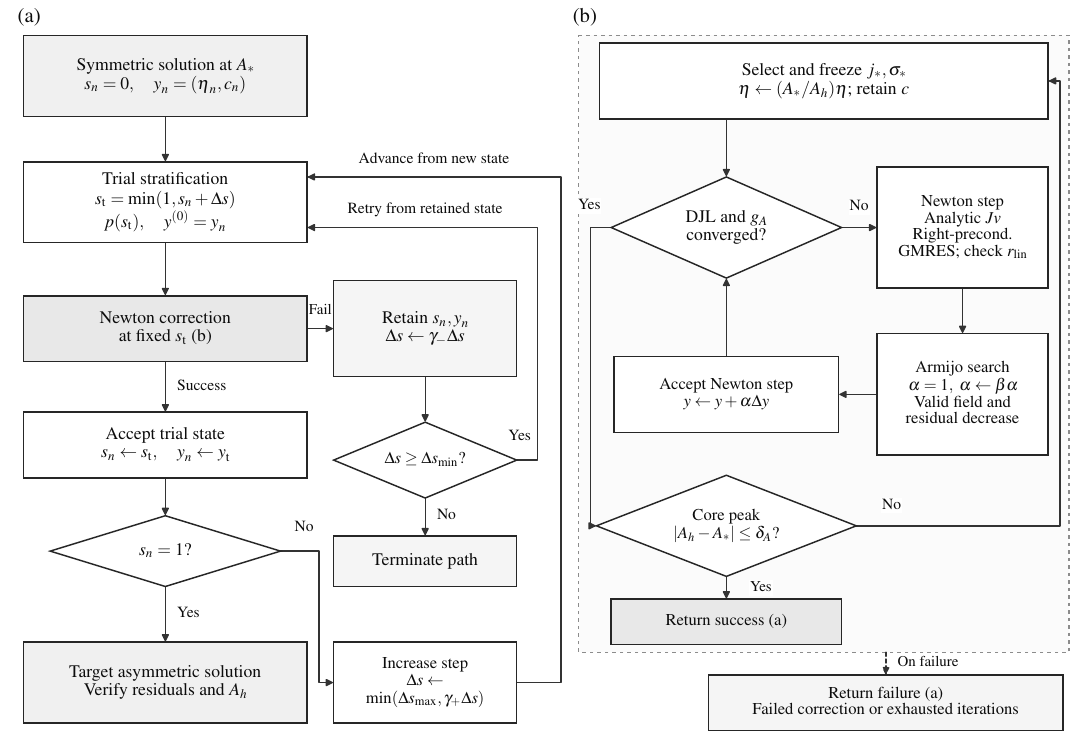}
\caption{Continuation procedure. (a) Continuation in the stratification parameters and return to the last accepted state after a failed step. (b) Amplitude-constrained Newton correction with the trial stratification held fixed.}
\label{fig:2}
\end{figure}

\subsubsection{Discretization and nonlinear solution}\label{sec:2.2.1}

\begin{figure}[htbp]
\centering
\includegraphics[width=\linewidth]{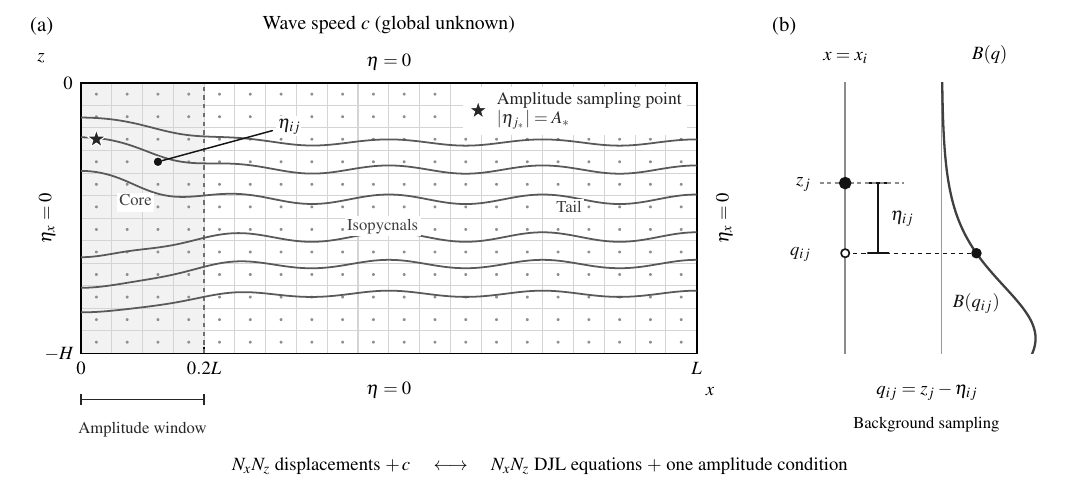}
\caption{Schematic of the DJL solution method. (a) Half-domain grid and isopycnals. The star marks the amplitude sampling point. (b) Sampling of the background profile for the grid point marked by the filled circle. The vertical bracket indicates \(\eta_{ij}=z_j-q_{ij}\). The isopycnals are generated from an illustrative analytical displacement field. The grid resolution and spatial proportions are schematic.}
\label{fig:3}
\end{figure}

Sha and Vanden-Broeck \citeyearpar{ShaVandenBroeck1997Stratification} expressed streamline height as a single-valued function \(z(x,\psi)\). To represent closed streamlines that can pass through different heights at the same horizontal position, we solve directly for the displacement field in the wave-moving coordinates \((x,z)\) and determine the streamline shapes from the contours of \(\psi\). We use a uniform, cell-centered grid of \(N_x\times N_z\) points on the half-domain. The grid coordinates are \(x_i=(i-1/2)\Delta x\) and \(z_j=-H+(j-1/2)\Delta z\), where \(\Delta x=L/N_x\) and \(\Delta z=H/N_z\). As shown in figure~\ref{fig:3}(a), the unknowns are the displacements \(\eta_{ij}\) at the grid points and the wave speed \(c\) common to the entire field. The grid coordinates remain fixed during iteration.

With cosine basis functions in the horizontal direction and sine basis functions in the vertical, the two-dimensional spectral expansion of the displacement field is

\begin{equation}
\eta_h(x,z)=\sum_{m=0}^{N_x-1}\sum_{n=1}^{N_z}
\widehat\eta_{mn}\cos\!\left(\frac{m\pi x}{L}\right)
\sin\!\left(\frac{n\pi(z+H)}{H}\right).
\label{eq:2.7}
\end{equation}

This expansion automatically satisfies \eqref{eq:2.6}, with zero displacement at the top and bottom and zero slope at the two horizontal endpoints. The horizontal cosine expansion preserves even symmetry about \(x=0\). We retain all the vertical sine components so that the upper and lower lobes and the accompanying tail can adjust to the stratification asymmetry. We compute spatial derivatives by Fourier transformation after even extension in the horizontal and odd extension in the vertical. As shown in figure~\ref{fig:3}(b), the displacement \(\eta_{ij}\) at a fixed grid point \((x_i,z_j)\) determines the coordinate \(q_{ij}=z_j-\eta_{ij}\) at which the background profile is sampled. Updating the displacement therefore also changes the nonlinear coefficient \(B(q_{ij})\). We evaluate the nonlinear term \(B(q_{ij})\eta_{ij}/c^2\) directly at the grid points and combine it with the spectral Laplacian of the displacement to form the discrete residual \(\boldsymbol F_h\) of the full nonlinear equation.

The discretization has \(N=N_x\times N_z\) grid points. The displacements at these points and the wave speed \(c\) common to the entire field give \(N+1\) unknowns, so the \(N\) discrete DJL equations require one additional scalar condition. We control the wave amplitude through the maximum absolute displacement near the core by setting

\begin{equation}
A_h=\max_{x_i\leq0.2L,\,z_j}|\eta_{ij}|,
\qquad |A_h-A_*|\leq\delta A,
\label{eq:2.8}
\end{equation}

where \(A_*\) is the target amplitude and \(\delta A\) is the tolerance. The maximum in \eqref{eq:2.8} is taken over all vertical nodes at horizontal positions satisfying \(0\leq x_i\leq0.2L\) near the core center. The larger of the two peak displacement magnitudes in the upper and lower lobes thus sets the main-wave amplitude, and the equations determine the amplitude of the other lobe. As the stratification parameters change, the grid remains fixed, but the displacement distribution changes and the node attaining the maximum may change as well. If the maximum itself is used as the Newton constraint, the derivative of the constraint function can be discontinuous when the peak shifts from one node to another. We therefore first identify the node with the largest absolute displacement in this region of the initial field. We denote its index in the displacement vector by \(j_*\) and the sign of its displacement by \(\sigma_*\). Holding \(j_*\) and \(\sigma_*\) fixed, we solve jointly for the displacement field and wave speed by applying the Newton--Krylov method to the system

\begin{equation}
\boldsymbol R(\boldsymbol y)=
\begin{pmatrix}
\boldsymbol F_h(\boldsymbol\eta,c)\\
g_A(\boldsymbol\eta)
\end{pmatrix}=\boldsymbol0,
\qquad g_A=\frac{\sigma_*\eta_{j_*}}{A_*}-1,
\qquad \boldsymbol y=(\boldsymbol\eta,c).
\label{eq:2.9}
\end{equation}

The star in figure~\ref{fig:3}(a) marks the grid point \(j_*\) where the amplitude constraint is imposed. The constraint \(g_A=0\) requires the displacement at that point to be \(\sigma_*A_*\). To construct the initial iterate, we multiply the entire displacement field by \(A_*/A_h\) and retain the initial wave speed. All Newton iterations in a given solve of \eqref{eq:2.9} use the same sampling point. After convergence, we recompute the maximum absolute displacement \(A_h\) over the entire near-core region. If the peak occurs at a different node and \(|A_h-A_*|>\delta A\), we follow the return path on the right of figure~\ref{fig:2}(b), reset the amplitude constraint using the new peak node and the sign of its displacement, and solve \eqref{eq:2.9} again.

Each Newton iteration corrects the displacement field and wave speed using the current equation residual. Let \(v(x,z)\) denote a trial change in isopycnal displacement at the grid points and \(\gamma\) a trial change in wave speed. Differentiating each term in the DJL residual gives the first-order change in the residual due to these two perturbations,

\begin{equation}
\mathrm DF[v,\gamma]=\nabla^2v+
\frac{B(q)-\eta B'(q)}{c^2}v
-\frac{2B(q)\eta}{c^3}\gamma,
\qquad q=z-\eta.
\label{eq:2.10}
\end{equation}

Here \(B'\) is the derivative of the squared background buoyancy frequency with respect to the coordinate at which it is sampled. A displacement change of \(v\) shifts the sampling height \(q=z-\eta\) by \(-v\), so the second term in \eqref{eq:2.10} includes contributions from changes in both the displacement itself and the height at which the background is sampled. The third term gives the contribution from the change in wave speed. Let \(J\) denote the Jacobian of the augmented residual \(\boldsymbol R\) in \eqref{eq:2.9} with respect to the unknowns \((\boldsymbol\eta,c)\). The first \(N\) rows of \(J\) correspond to the DJL equations at the grid points and the last row to the amplitude constraint \(g_A=0\). To compute the product of \(J\) with a trial vector \((v,\gamma)\), we apply \eqref{eq:2.10} directly on the grid for the first \(N\) components. The last component is the first-order change in the amplitude constraint, \(\mathrm Dg_A[v,\gamma]=\sigma_*v_{j_*}/A_*\).

We solve the linear Newton equations by the generalized minimal residual (GMRES) method with right preconditioning \citep{SaadSchultz1986GMRES}. To account for both the stiffness associated with spectral differentiation and the nonuniform stratification, the preconditioner approximates the linear operator in the displacement equation by

\begin{equation}
\mathcal P_\eta=\partial_{xx}+\partial_{zz}+\overline V(z),
\qquad
\overline V(z_j)=\frac{1}{N_x}\sum_{i=1}^{N_x}
\frac{B(z_j-\eta_{ij})-\eta_{ij}B'(z_j-\eta_{ij})}{c^2}.
\label{eq:2.11}
\end{equation}

This approximation retains the full vertical spectral operator. Horizontal averaging removes the dependence of the coefficient on \(x\), so the approximate operator can be inverted mode by mode using horizontal cosine modes and vertical eigenmodes. To apply the preconditioner, we first eliminate the displacement correction from the approximate linear system. We then determine the wave-speed correction from the amplitude constraint and recover the displacement correction by back-substitution. The preconditioner thus accounts for the coupling between waveform and wave speed. GMRES computes the full Newton correction using \eqref{eq:2.10}.

In the linear iteration we normalize the displacement, wave speed and residuals by their respective fixed scales. We check the linear residual of the resulting correction by applying the original Jacobian. For the Newton update we use a backtracking line search, starting with the full correction and successively reducing the step length until the normalized residual decreases sufficiently and the shifted coordinate \(q=z-\eta\) stays within the domain of the background profile.

We test nonlinear convergence using separate criteria for the unscaled equation residual and the constraint at the sampling point,

\begin{equation}
\|\boldsymbol F_h\|_\infty\leq10^{-8}\,\mathrm{m^{-1}},
\qquad |g_A|\leq10^{-10}.
\label{eq:2.12}
\end{equation}

At the end of each correction, we recompute the equation residual and the sampling-point constraint for the final field. The Newton correction is deemed converged when both satisfy \eqref{eq:2.12}. We also check the actual peak over the entire near-core region against \eqref{eq:2.8}. These checks separately control the displacement accuracy at the selected node and the deviation of the peak amplitude over the core from its target. Appendices~\ref{sec:A.1} and \ref{sec:A.2} give details of the scaling of the augmented system, the construction of the preconditioner and the iteration controls.

\subsubsection{Parameter continuation from symmetric to asymmetric stratification}\label{sec:2.2.2}

To obtain solutions in asymmetric stratification, we start from a converged, fully nonlinear, symmetric mode-2 solution \citep{Zhang2027Mode2DJL} and vary the stratification parameters in steps until the target asymmetric state is reached. The continuation in the stratification parameters proceeds as follows.

Let \(\boldsymbol p=(z_1,z_2,d_1,d_2,\Delta\rho_1,\Delta\rho_2)\) denote the vector of stratification parameters and \(\boldsymbol p_0\) and \(\boldsymbol p_*\) its values at the start and target of each continuation segment. Within each segment the path is

\begin{equation}
\boldsymbol p(s)=\boldsymbol p_0+s(\boldsymbol p_*-\boldsymbol p_0),
\qquad 0\leq s\leq1.
\label{eq:2.13}
\end{equation}

Here \(s\) measures progress along the segment. The first segment starts from the symmetric state, and each subsequent segment starts from the converged endpoint of the preceding one. At each trial position \(s+\Delta s\), we construct an initial guess from the most recent converged state, extrapolating the displacement field and wave speed when a secant is available. We then update the amplitude sampling point and correct the trial solution by solving the full augmented system. After an accepted step, we multiply its step size by a prescribed factor to obtain the next trial step size, subject to a specified upper limit. If the trial fails, we follow the failure branch in figure~\ref{fig:2}(a), reduce the step size and retry from the last accepted state. On reaching \(s=1\), we recheck the equation residual and the near-core peak at the target stratification. Throughout continuation, \(H,L,N_x,N_z\) remain fixed, while the wave speed, core shape and tail adjust together as the stratification changes. Appendix~\ref{sec:A.3} details the update of the amplitude constraint, the adjustment of step size and the return to the last accepted state after a failed trial.

In symmetric stratification, the weighted projection of the target mode-2 displacement field onto the first long-wave mode of the background stratification is zero at every horizontal position. On this basis, the earlier study imposed a zero-projection constraint during iteration to filter out the mode-1 component introduced by numerical errors \citep{Zhang2027Mode2DJL}, obtaining the symmetric solution used here as the starting point for continuation. During continuation we release the zero-projection constraint and use the near-core amplitude condition to select the strength of the main wave. Solving the DJL equation for the full displacement field then determines the core, wave speed and mode-1 component self-consistently in the same nonlinear iteration.

\subsubsection{Extraction of tail parameters}\label{sec:2.2.3}

To quantify the strength of the mode-1 tail in the nonlinear solution, we first extract the corresponding modal component from the computed displacement field and then determine the amplitude and wavenumber of the tail. For each solution, we use its background stratification and actual wave speed \(c\) to solve the vertical eigenvalue problem

\begin{equation}
\begin{aligned}
\phi_1''+\frac{B(z)}{c^2}\phi_1&=k_*^2\phi_1,
\qquad \phi_1(-H)=\phi_1(0)=0,\\
\phi_1(z)&>0\quad(-H<z<0),\qquad \max_z\phi_1=1.
\end{aligned}
\label{eq:2.14}
\end{equation}

The eigenfunction \(\phi_1(z)\), which has no interior zeros, describes the vertical displacement profile of a mode-1 wave. When \(k_*^2>0\), \(k_*\) is the horizontal wavenumber of the linear mode-1 wave whose phase speed matches the speed of the core. In the computation we use the same spectral operator for the second vertical derivative as in the DJL equation. We take \(\phi_1\) to be positive in the interior of the fluid and normalize it to a maximum of one at the vertical grid points.

At each horizontal position \(x\), we project the displacement profile \(\eta(x,z)\) onto \(\phi_1(z)\) to obtain the mode-1 displacement coefficient \(a_1(x)\) at that cross-section. We evaluate the depth integrals by the midpoint rule on the cell-centered grid. With \(\phi_{1,j}=\phi_1(z_j)\), we have

\begin{equation}
I_0=\int_{-H}^{0}\phi_1^2\,\mathrm dz,
\qquad
a_1(x)=\frac{1}{I_0}\int_{-H}^{0}\phi_1(z)\eta(x,z)\,\mathrm dz,
\qquad
a_{1,h}(x_i)=\frac{\Delta z\sum_j\phi_{1,j}\eta_{ij}}
{\Delta z\sum_j\phi_{1,j}^2}.
\label{eq:2.15}
\end{equation}

The extracted mode-1 displacement is \(a_1(x)\phi_1(z)\). With this choice of sign and normalization, positive and negative values of \(a_1(x)\) indicate upward and downward displacements of this component, respectively, and \(|a_1(x)|\) gives its maximum absolute displacement at that cross-section.

To determine the amplitude, wavenumber and phase of the tail, we fit the horizontal oscillations of \(a_1(x)\) over an interval far from the core. We call the fitting interval with right endpoint \(x=L\) the far-field fitting window and denote it by \(\mathcal W_f=[fL,L]\). Our main fitting window is \([0.7L,L]\). Within the window we fit \(a_1(x)\) as the sum of a mean and the first three harmonics,

\begin{equation}
a_{1,\mathrm{fit}}(x)=a_0+
\sum_{n=1}^{3}\left[C_n\cos(nk_{\mathrm{fit}}x)
+D_n\sin(nk_{\mathrm{fit}}x)\right].
\label{eq:2.16}
\end{equation}

For each trial wavenumber, we obtain \(a_0,C_n,D_n\) by linear least squares. We search near the resonant wavenumber \(k_*\) and take the trial wavenumber that minimizes the sum of squared fitting residuals as the fundamental wavenumber \(k_{\mathrm{fit}}\) of the tail. For the symmetric reference solution, \(a_1(x)\) is close to zero, and the wavelength and phase are difficult to discern within the fitting window. For this solution we fix \(k_{\mathrm{fit}}=k_*\) and use only the fitted amplitude of the fundamental harmonic to quantify the residual mode-1 component.

We define the amplitude and phase of the fundamental harmonic of the tail, the relative wavenumber shift and the fitting error, respectively, by

\begin{equation}
\begin{aligned}
A_1&=(C_1^2+D_1^2)^{1/2},
&\theta_1&=\operatorname{atan2}(D_1,C_1),\\
\delta k&=\frac{k_{\mathrm{fit}}}{k_*}-1,
&e_{\mathrm{fit}}&=
\frac{\|a_{1,h}-a_{1,\mathrm{fit}}\|_{2,\mathcal W_f}}
{\|a_{1,h}\|_{2,\mathcal W_f}}.
\end{aligned}
\label{eq:2.17}
\end{equation}

With this phase convention, the fundamental harmonic is \(A_1\cos(k_{\mathrm{fit}}x-\theta_1)\). We compute the 2-norms from values at the horizontal sampling points in the fitting window and evaluate the projection at off-grid points using the spectral expansion. The relative amplitudes of the second and third harmonics are \(\sqrt{C_n^2+D_n^2}/A_1\) (\(n=2,3\)). We also fit the full displacement field at each height using the same wavenumber and window. This gives the vertically varying coefficients \(C_1(z),D_1(z)\) of the fundamental harmonic, from which we define the shape error

\begin{equation}
e_{\mathrm{shape}}=
\frac{\|[C_1(z),D_1(z)]-\phi_1(z)[C_1,D_1]\|_{\mathrm F}}
{\|[C_1(z),D_1(z)]\|_{\mathrm F}}.
\label{eq:2.18}
\end{equation}

Here \(\|\cdot\|_{\mathrm F}\) is the Frobenius norm of a matrix, given by the square root of the sum of squares over all vertical grid points and both coefficients of the fundamental harmonic. Equation \eqref{eq:2.18} compares the vertical shape of the fundamental harmonic in the full field with that of the single mode-1 wave whose phase speed matches the speed of the core. This comparison can be used to assess how well the modal projection represents the actual tail.

When the mode-1 response is strongly suppressed, other vertical components, the mean or higher harmonics may still give rise to a discernible residual tail. We therefore also record the peak absolute displacement of the full field in the main fitting window,

\begin{equation}
M=\max_{x_i\geq0.7L,\,z_j}|\eta_{ij}|.
\label{eq:2.19}
\end{equation}

\(A_1\) measures the amplitude of the fundamental harmonic of the mode-1 component, and \(M\) measures the maximum displacement magnitude in the full tail field. Together they indicate how strongly the tail is suppressed. When the projection or its fundamental harmonic is close to zero, the phase and relative errors are sensitive to small perturbations, so we give priority to comparisons of absolute displacements and of the full tail fields.

\subsection{Numerical robustness}\label{sec:2.3}

The baseline computational domain has half-length \(L_0=1.63\,\mathrm m\) and depth \(H=0.46\,\mathrm m\). In the symmetric reference case, the centers of the two density transitions are separated by \(\ell=10\,\mathrm{mm}\), their mean width is \(d=5\,\mathrm{mm}\), and their mean density jump is \(\Delta\rho=12\,\mathrm{kg\,m^{-3}}\). We use \(\rho_0=1012\,\mathrm{kg\,m^{-3}}\) and \(g=9.81\,\mathrm{m\,s^{-2}}\). The grid comparison includes this reference field and three \(r=2\) wave fields obtained by varying the pycnocline position, density jumps and pycnocline thicknesses separately according to \eqref{eq:2.3}.

For each set of comparisons, we locate the grid point with the largest absolute displacement near the core in the baseline field for that set. We use this point as the reference point \((x_{\mathrm{ref}},z_{\mathrm{ref}})\). Denoting the sign of the displacement at this point by \(\sigma_{\mathrm{ref}}\), we use the spectral expansion to impose the amplitude constraint at the same physical location on every grid,

\begin{equation}
\sigma_{\mathrm{ref}}\eta_h(x_{\mathrm{ref}},z_{\mathrm{ref}})
=A_{\mathrm{ref}},\qquad A_{\mathrm{ref}}=20\,\mathrm{mm}.
\label{eq:2.20}
\end{equation}

Here \(\eta_h\) is the numerical displacement field. Equation \eqref{eq:2.20} fixes the isopycnal displacement at this location. We record the near-core maximum separately for each grid. For each grid-refinement comparison, we select the reference point from the corresponding \(128\times480\) field. For the domain-length comparison, we select it from the \(512\times480\) field with a near-core peak of \(20\,\mathrm{mm}\) in the baseline domain.

\subsubsection{Sensitivity to grid resolution}\label{sec:2.3.1}

\begin{figure}[htbp]
\centering
\includegraphics[width=\linewidth]{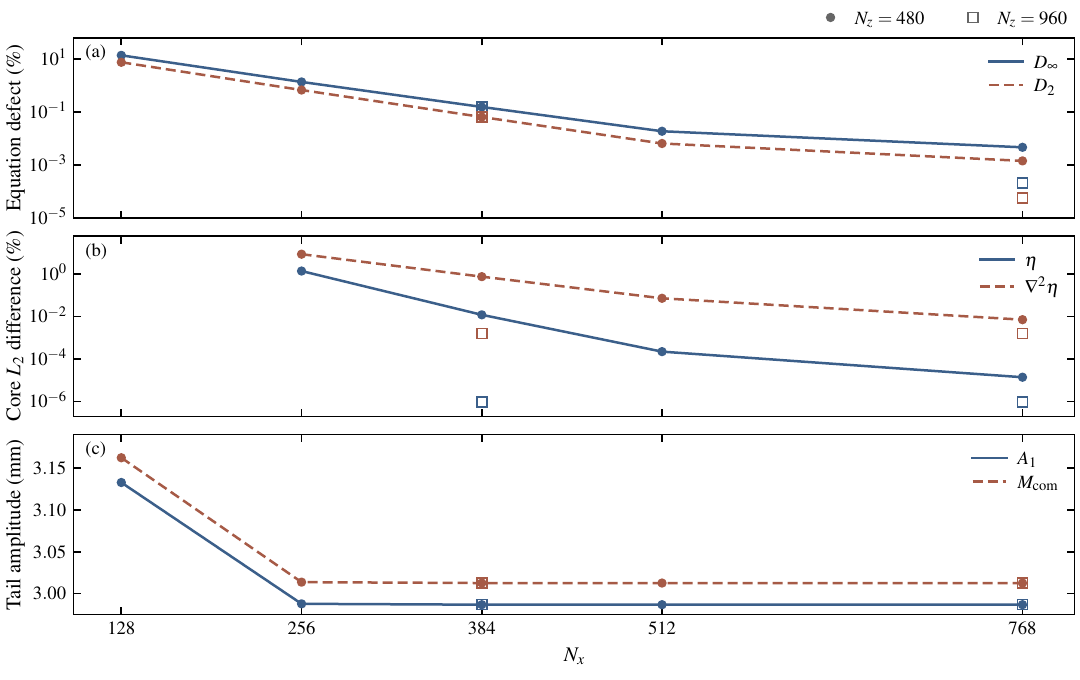}
\caption{Sensitivity to grid resolution for the case of pycnocline-thickness asymmetry with \(r=2\). (a) Relative off-grid equation defects \(D_\infty\) and \(D_2\). (b) Relative \(L_2\) differences in the core displacement and its Laplacian between successive grids. The abscissa gives \(N_x\) on the refined grid. (c) Amplitude \(A_1\) of the mode-1 fundamental harmonic and peak absolute displacement \(M_{\mathrm{com}}\) in the full tail field at common physical sample points. Filled circles denote \(N_z=480\) and open squares denote \(N_z=960\). In (b), filled circles compare successive levels of horizontal refinement, and open squares compare grids with \(N_z\) increased from 480 to 960 at fixed \(N_x\). The stratification, domain length and displacement at the reference point are the same for all solutions.}
\label{fig:4}
\end{figure}

Figure~\ref{fig:4} compares solutions on different grids for the case of pycnocline-thickness asymmetry with \(r=2\). We successively refine the horizontal grid at fixed \(N_z=480\) and also increase \(N_z\) to \(960\) at \(N_x=384\) and \(768\). We form the evaluation set \(\mathcal S\) by sampling at midpoints at four times the original grid density in each direction. We evaluate the displacement \(\eta_h\) and its spatial derivatives at these points using the spectral expansion and substitute them, together with the wave speed \(c_h\), into \eqref{eq:2.4} to obtain

\begin{equation}
\mathcal N_h(x,z)=\frac{B(z-\eta_h)}{c_h^2}\eta_h,
\qquad
d_h(x,z)=F(\eta_h,c_h)=\nabla^2\eta_h+\mathcal N_h.
\label{eq:2.21}
\end{equation}

Here \(\mathcal N_h\) is the nonlinear term in the DJL equation, and \(d_h\) is the equation residual evaluated away from the solution grid points. We refer to this residual as the off-grid equation defect. On every solution grid, the iterations satisfy the convergence criteria in \eqref{eq:2.12}. We normalize the off-grid defect as follows.

\begin{equation}
D_\infty=
\frac{\|d_h\|_{\infty,\mathcal S}}
{\max\!\left(\|\nabla^2\eta_h\|_{\infty,\mathcal S},
\|\mathcal N_h\|_{\infty,\mathcal S}\right)},
\qquad
D_2=\frac{\|d_h\|_{2,\mathcal S}}
{\|\mathcal N_h\|_{2,\mathcal S}}.
\label{eq:2.22}
\end{equation}

The subscript \(\mathcal S\) denotes evaluation on this sample set. The quantities \(D_\infty\) and \(D_2\) measure the maximum local imbalance and the overall imbalance in the equation, respectively (figure~\ref{fig:4}(a)).

On a common \(1536\times1920\) midpoint grid, the sample points in the core region \(\Omega_C=[0,0.3L_0]\times[-H,0]\) form the set \(\mathcal S_C\). Denoting the displacement fields before and after refinement by \(\eta_a\) and \(\eta_b\), respectively, we define their relative \(L_2\) difference as

\begin{equation}
E_{\eta,C}=
\left[
\frac{\displaystyle\sum_{(x,z)\in\mathcal S_C}|\eta_b-\eta_a|^2}
{\displaystyle\sum_{(x,z)\in\mathcal S_C}|\eta_b|^2}
\right]^{1/2}.
\label{eq:2.23}
\end{equation}

Replacing each displacement field in \eqref{eq:2.23} with its Laplacian gives \(E_{\nabla^2\eta,C}\). These two measures compare the displacement and its second derivatives over the entire core region before and after refinement (figure~\ref{fig:4}(b)). Figure~\ref{fig:4}(c) compares the amplitude \(A_1\) of the mode-1 fundamental harmonic and the peak absolute displacement in the full tail field, \(M_{\mathrm{com}}=\max_{\mathcal S_T}|\eta_h|\), where \(\mathcal S_T\) is the set of points with \(x\geq0.7L_0\) on the common grid.

At fixed \(N_z=480\), increasing \(N_x\) from 128 to 512 reduces the maximum relative off-grid defect \(D_\infty\) from \(13.4\%\) to \(0.0187\%\) (figure~\ref{fig:4}(a)). At \(N_x=768\), vertical refinement further reduces the off-grid defect. The differences between successive grids decrease with horizontal refinement for both the core displacement and its Laplacian. The Laplacian is more sensitive to grid resolution (figure~\ref{fig:4}(b)). Both measures of tail amplitude tend to stabilize after the first horizontal refinement. On the \(512\times480\) grid, \(A_1\) and \(M_{\mathrm{com}}\) are approximately \(2.99\) and \(3.01\,\mathrm{mm}\), respectively (figure~\ref{fig:4}(c)).

\begin{figure}[htbp]
\centering
\includegraphics[width=\linewidth]{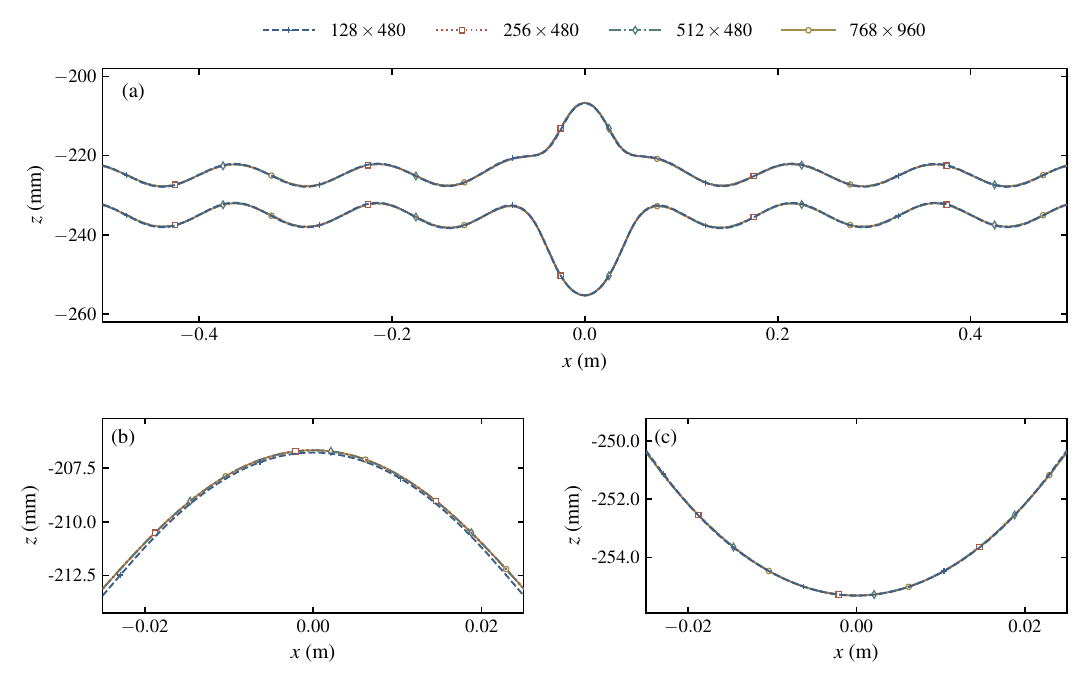}
\caption{Wave profiles on different grids. (a) The core and its adjacent tail. (b, c) Enlarged views of the upper and lower wave profiles near the core, respectively. For the upper and lower profiles, we select the contours of \(q=z-\eta=z_1\) and \(q=z_2\), respectively, that connect to the far field. Here \(z_1=-0.225\,\mathrm m\) and \(z_2=-0.235\,\mathrm m\). Line styles and markers distinguish the four grids. All solutions have the same stratification, computational domain and prescribed displacement at the reference point.}
\label{fig:5}
\end{figure}

In figure~\ref{fig:5}(a), the four grids give nearly coincident profiles for the two-lobed core and the adjacent wave train. The enlarged views show that the upper isopycnal lies slightly lower on the \(128\times480\) grid. Refinement from \(512\times480\) to \(768\times960\) produces no discernible change in either the upper or the lower isopycnal (figure~\ref{fig:5}(b,c)).

Table~\ref{tab:1} extends the grid comparison to the symmetric reference field and the three asymmetric fields with \(r=2\). For refinement from the \(512\times480\) grid (\(a\)) to the \(768\times960\) grid (\(b\)), the relative change in the amplitude of the fundamental harmonic of the tail is \(\delta A_1=(A_{1,b}-A_{1,a})/A_{1,a}\). The values of \(D_\infty\) in the last column are from the coarser grid.

\begin{table}
\renewcommand{\arraystretch}{1.10}
\centering\small
\begin{tabular}{@{}lrrrr@{}}
\toprule
Stratification & \(E_{\eta,C}\) & \(E_{\nabla^2\eta,C}\) & \(\delta A_1\) & \(D_\infty\) \\
\midrule
Symmetric reference & \(7.66\times10^{-9}\) & \(1.28\times10^{-5}\) & --- & \(3.39\times10^{-5}\) \\
Pycnocline offset & \(1.14\times10^{-8}\) & \(1.48\times10^{-5}\) & \(7.70\times10^{-3}\) & \(4.00\times10^{-5}\) \\
Density-jump asymmetry & \(1.76\times10^{-7}\) & \(1.67\times10^{-4}\) & \(3.33\times10^{-2}\) & \(4.52\times10^{-4}\) \\
Pycnocline-thickness asymmetry & \(1.38\times10^{-5}\) & \(7.28\times10^{-3}\) & \(7.60\times10^{-3}\) & \(1.87\times10^{-2}\) \\
\bottomrule
\end{tabular}
\caption{Sensitivity to grid resolution for the symmetric reference case and the three types of asymmetric stratification. The quantities \(E_{\eta,C}\) and \(E_{\nabla^2\eta,C}\) are the relative \(L_2\) differences in the core displacement and its Laplacian, respectively. The quantity \(\delta A_1\) is the relative change in the amplitude of the mode-1 fundamental harmonic in the tail, and \(D_\infty\) is the maximum relative off-grid equation defect defined in \eqref{eq:2.22}. All values are percentages.}
\label{tab:1}
\end{table}

In table~\ref{tab:1}, the relative differences in the core displacement and its Laplacian are both largest for the case of pycnocline-thickness asymmetry. In the symmetric field, \(A_1\) is approximately \(10^{-17}\,\mathrm m\). When the mode is normalized by its peak value at the grid points as in Section~\ref{sec:2.2.3}, the largest relative change in \(A_1\) among the three asymmetric fields is approximately \(0.0333\%\). When the modal peak between grid points is estimated from the spectral expansion and used to renormalize the mode, the largest relative change in \(A_1\) between the two grids among the three asymmetric cases is approximately \(4.17\times10^{-8}\). For the peak absolute displacement \(M_{\mathrm{com}}\) of the full field at common sample points in the fitting window, the largest relative change is approximately \(3.24\times10^{-8}\). Refinement also preserves the structure of the closed streamlines in the core. We therefore use the \(512\times480\) grid for the stratifications, wave amplitude and domain length considered here.

\subsubsection{Sensitivity to domain length}\label{sec:2.3.2}

For the case of pycnocline-thickness asymmetry with \(r=2\), the fitted tail wavelength in the baseline domain is \(\lambda\approx0.15\,\mathrm m\). The far boundary satisfies \(\eta_x(L,z)=0\). We extend the half-domain by one wavelength in one case and by two wavelengths in the other to keep the tail phase approximately the same at the three far boundaries. We fix the displacement at the reference point according to \eqref{eq:2.20} and solve the full DJL equation anew in each domain. The horizontal grid spacings differ by less than \(0.1\%\).

\begin{figure}[htbp]
\centering
\includegraphics[width=\linewidth]{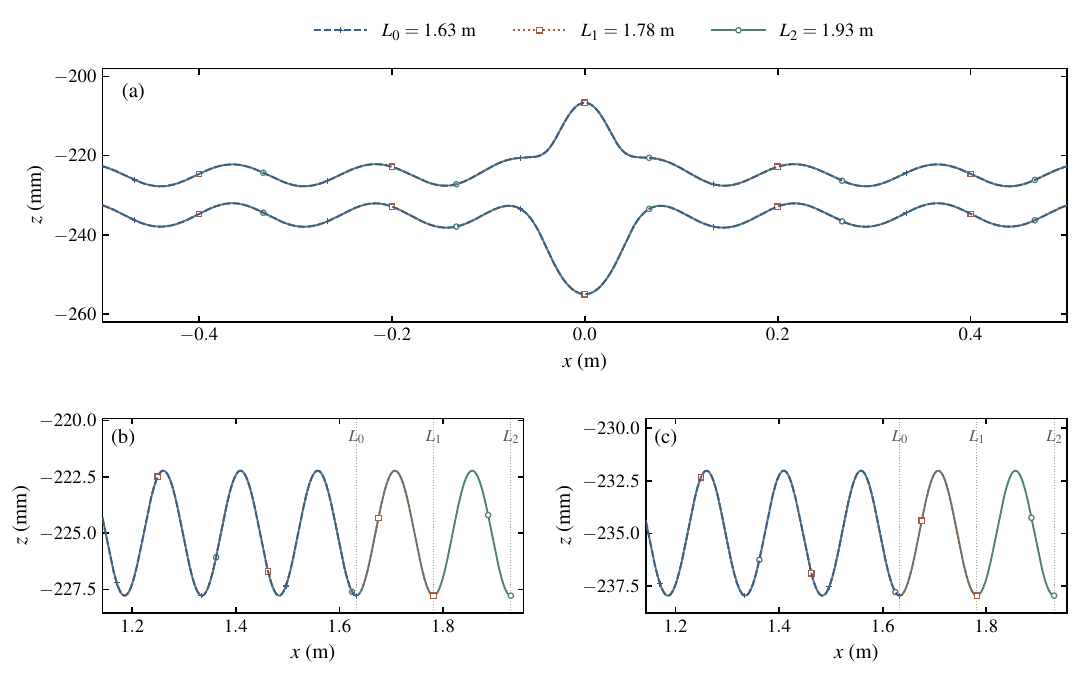}
\caption{Wave profiles for different domain lengths. (a) The core and its adjacent tail. (b, c) Enlarged views of the upper and lower wave profiles in the far tail, respectively. Gray vertical lines mark the far boundaries of the computational half-domains. For the upper and lower profiles, we select the contours of \(q=z-\eta=z_1\) and \(q=z_2\), respectively, that connect to the far field. The half-domain lengths are \(L_0=1.63\,\mathrm m\), \(L_1=1.78\,\mathrm m\) and \(L_2=1.93\,\mathrm m\). Successive lengths differ by approximately one tail wavelength. All three domains have the same stratification and displacement at the reference point, and comparable grid spacings. The profiles are superimposed in physical coordinates and end at their respective domain boundaries.}
\label{fig:6}
\end{figure}

In figure~\ref{fig:6}(a), the profiles of the core and adjacent tail nearly coincide across the three domains. Over the common interval in the far tail, the crest and trough positions agree across the three domains for both the upper and the lower profiles, with no discernible differences in amplitude for either profile. In the longer domains, the tail continues with the same spatial period. Each of the three far boundaries lies at a trough (figure~\ref{fig:6}(b,c)).

We take the displacement field in the longest domain \(L_2\) as the reference. Over the common fitting window \([0.7L_0,L_0]\), the relative \(L_2\) difference between the full displacement fields in the baseline and longest domains is approximately \(1.06\times10^{-6}\). For these domain lengths, with nearly the same tail phase at the far boundary in each case, extending the domain has little effect on the core or the tail.

We repeat the fit in three windows \(x\geq fL\) (\(f=0.6,0.7,0.8\)) and denote the amplitude of the fundamental harmonic in each window by \(A_1^{(f)}\). In the grid comparison, we hold the wavenumber for each field fixed at the value fitted in that field\textquotesingle s main window (\(f=0.7\)). For all fields in the domain-length comparison, we use the mode-1 eigenfunction and the wavenumber fitted in the main window, both from the baseline domain. Normalizing the range of amplitudes across the three windows by the main-window amplitude gives

\begin{equation}
S_A=
\frac{\displaystyle\max_{f\in\{0.6,0.7,0.8\}}A_1^{(f)}
-\displaystyle\min_{f\in\{0.6,0.7,0.8\}}A_1^{(f)}}
{A_1^{(0.7)}}.
\label{eq:2.24}
\end{equation}

The quantity \(S_A\) measures the relative range of tail amplitudes obtained as the position and length of the fitting window change. We find \(S_A<5.4\times10^{-7}\) for all nine \(128\times480\) baseline fields (\(r=1.05,1.5,2\) for each of the three types of asymmetry), the seven fields computed on different grids for the case of pycnocline-thickness asymmetry with \(r=2\), and the fields for all three domain lengths in figure~\ref{fig:6}. The fundamental harmonic amplitude is thus insensitive to the choice of fitting window in the fields tested.

\FloatBarrier

\section{Mechanism of tail formation}\label{sec:3}

In figure~\ref{fig:1}(c), the upper isopycnals bend upward and the lower isopycnals bend downward at the center of the wave core. Farther from the center on either side, the upper and lower isopycnals gradually come to rise and fall together. The enlarged views of the far tail in figure~\ref{fig:6}(b,c) show the two isopycnals rising together at a crest and falling together at the adjacent trough. How can a mode-2 core with opposing upper and lower displacements be accompanied by such a mode-1 tail? We first examine how the upper and lower parts of the core at a given cross-section contribute to the excitation of short waves whose phase speed matches the speed of the core. We then trace how the contributions from different cross-sections combine to determine the far-field oscillations.

The symmetric reference solution S has the symmetric background stratification described in Section~\ref{sec:2.3}. The water depth is \(H=0.46\,\mathrm m\). The centers of the two density transitions are \(10\,\mathrm{mm}\) apart, and each transition has a thickness parameter of \(5\,\mathrm{mm}\) and a nominal density jump of \(12\,\mathrm{kg\,m^{-3}}\). Starting from S, we vary one asymmetry parameter in \eqref{eq:2.3} at a time to obtain three solutions with tails. In case D1 (density-jump asymmetry), \(\epsilon_D=1/12\), giving nominal density jumps of \(13\) and \(11\,\mathrm{kg\,m^{-3}}\) across the upper and lower transitions, respectively. In case T1 (pycnocline-thickness asymmetry), \(\epsilon_T=1/12\), so the upper transition thickens and the lower one thins. In case P1 (pycnocline offset), \(\epsilon_P=1/12\), and the two transitions shift upward together while retaining their shapes and separation. For all four solutions we use a half-domain of length \(L=1.63\,\mathrm m\), a \(512\times480\) grid and the boundary conditions in \eqref{eq:2.6}. We fix the amplitude of the main wave at \(A=20\,\mathrm{mm}\), where \(A\) is the maximum absolute displacement on the continuous vertical displacement profile at the core center (Appendix~\ref{sec:A.1}).

\subsection{Effect of the wave core on short waves of matching phase speed}\label{sec:3.1}

In the upper part of the mode-2 core the isopycnals bend upward, and in the lower part they bend downward, increasing the separation between the two sets of isopycnals at the core center. With increasing horizontal distance from the center, the displacements in both lobes gradually diminish and the isopycnals approach their respective background heights. In the far field, however, the upper and lower isopycnals rise and fall together with small amplitude, primarily due to the mode-1 tail whose phase speed matches the speed of the core. We compare the contributions of the upper and lower lobes at the same cross-section to the excitation of this short wave. We examine why these contributions cancel exactly in the symmetric solution S and how much net excitation remains in D1, where the density jumps are unequal.

To compare the contributions of the two lobes, we first need the relative displacements induced by the short wave at different heights. The vertical eigenfunction \(\phi_1(z)\) used in \eqref{eq:2.15} to extract the mode-1 component from the full displacement field gives precisely this vertical variation in the magnitude of the isopycnal displacement. The wave train retains its shape in the wave-moving frame, so the phase speed of the linear mode-1 short wave matches the core speed \(c\) \citep{Akylas1992OscillatoryTails}. Given the background profile \(N^2(z)\) for the solution, we obtain \(\phi_1(z)\) and the corresponding horizontal wavenumber \(k_*\) by solving the finite-wavenumber Taylor--Goldstein eigenvalue problem \eqref{eq:2.14},

\begin{equation}
\begin{aligned}
\phi_1''+\frac{N^2(z)}{c^2}\phi_1&=k_*^2\phi_1,
\qquad \phi_1(-H)=\phi_1(0)=0,\\
\phi_1(z)&>0\quad(-H<z<0),
\qquad \max_z\phi_1=1
\end{aligned}
\label{eq:3.1}
\end{equation}

We take the positive eigenfunction \(\phi_1\) with no interior zeros. Its positive eigenvalue \(k_*^2\) determines the horizontal wavenumber at which the phase speed of the linear short wave satisfies \(c_{p,1}(k_*)=c\). For D1, \(k_*=42.1\,\mathrm{m^{-1}}\), corresponding to a wavelength of \(2\pi/k_*=0.149\,\mathrm m\).

Equation \eqref{eq:3.1} uses \(N^2(z)\) evaluated at height \(z\) in the background fluid at rest. By \eqref{eq:2.5}, a fluid parcel at height \(z\) has density \(\bar\rho(q)\), where \(q=z-\eta\) is the background height corresponding to that density. By \eqref{eq:2.2}, \(B(z-\eta)\) in the full DJL equation \eqref{eq:2.4} is \(N^2(q)\), the value of the same background profile at \(q\). Writing \eqref{eq:2.4} as \(\nabla^2\eta=-N^2(q)\eta/c^2\) and adding \(N^2(z)\eta/c^2\) to both sides gives

\begin{equation}
\left(\partial_{xx}+\partial_{zz}+\frac{N^2(z)}{c^2}\right)\eta=S(x,z),
\qquad
S(x,z)=\frac{N^2(z)-N^2(z-\eta)}{c^2}\eta.
\label{eq:3.2}
\end{equation}

Equation \eqref{eq:3.2} shows that finite-amplitude elevations and depressions of isopycnals in a nonuniform stratification can locally excite internal wave modes supported by the background stratification. The quantity \(S(x,z)\) (in \(\mathrm{m}^{-1}\)) gives the strength and sign of this excitation at each point in the wave field. With \(S(x,z)\) from \eqref{eq:3.2} on the right-hand side, the original finite-amplitude wave profile satisfies the linear displacement equation for the background stratification pointwise. We therefore call \(S(x,z)\) the equivalent source.

Even when both lobes produce strong local excitation at a given cross-section, their contributions to the short mode-1 wave can cancel. To identify the contribution from each height and the net excitation that remains when these contributions are added, we weight the equivalent source by the vertical eigenfunction \(\phi_1(z)\) in \eqref{eq:3.1}, normalize by the modal norm \(I_0\) in \eqref{eq:2.15} and integrate over depth,

\begin{equation}
\begin{aligned}
W(x,z)&=\frac{\phi_1(z)S(x,z)}{I_0},
&s_1(x)&=\int_{-H}^{0}W(x,z)\,\mathrm dz.
\end{aligned}
\label{eq:3.3}
\end{equation}

\begin{figure}[htbp]
\centering
\includegraphics[width=\linewidth]{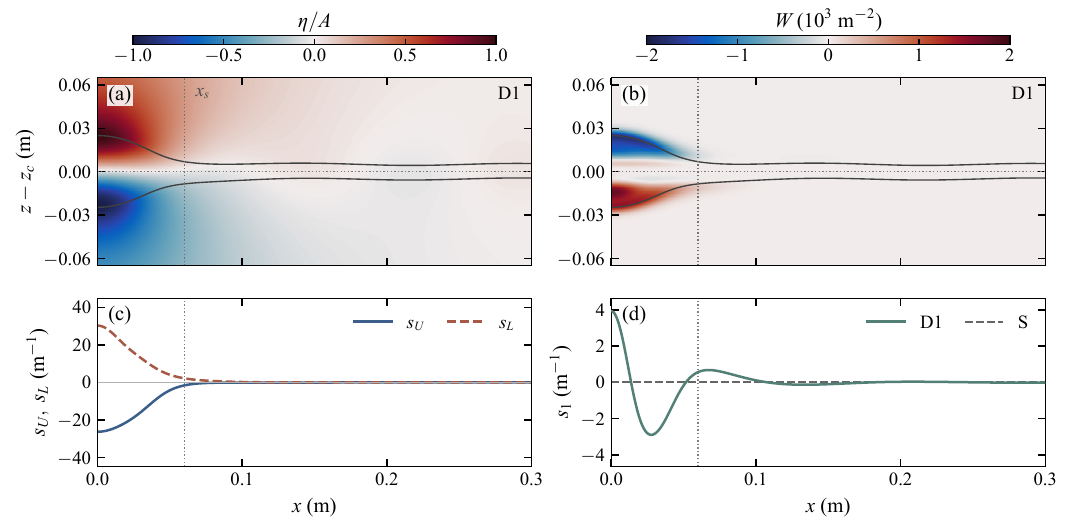}
\caption{Wave core and projection of the source onto the mode-1 eigenfunction in D1. (a) Displacement \(\eta/A\). (b) Mode-weighted source \(W\). (c) Contributions \(s_U\) and \(s_L\) from the upper and lower regions to the net source at each cross-section. (d) Net source \(s_1=s_U+s_L\) at each cross-section. The gray dashed line denotes the symmetric solution S. For D1, \(\epsilon_D=1/12\) and \(A=20\,\mathrm{mm}\). Panels (a,b) have equal horizontal and vertical scales. Solid lines show the isopycnals \(z-\eta=z_1,z_2\). Horizontal and vertical dotted lines mark \(z=z_c\) and \(x_s=0.06\,\mathrm m\), respectively. Panel (c) shows separate depth integrals above and below the midpoint \(z_c\) between the pycnocline centers, and (d) shows the integral over the full depth. The two panels have different vertical scales.}
\label{fig:7}
\end{figure}

We call \(W(x,z)\) the mode-weighted source. It gives the local excitation of the short mode-1 wave per unit vertical length at height \(z\). Integrating \(W(x,z)\) over depth gives the net mode-1 source \(s_1(x)\) at horizontal position \(x\). Figure~\ref{fig:7}(a,b) shows the displacement and the mode-weighted source in D1, respectively. The mode-weighted source is predominantly negative in the upper lobe, where the displacement is positive, and predominantly positive in the lower lobe, where the displacement is negative. In both lobes the displacement is appreciable over a broad range of heights, whereas the stronger sources are concentrated near the deformed isopycnals and weaken rapidly with horizontal distance from the center. This is because the equivalent source in \eqref{eq:3.2} depends on the product of the displacement and \(N^2(z)-N^2(q)\).

We divide each cross-section at the midpoint \(z_c=(z_1+z_2)/2\) between the pycnocline centers and denote the contributions of the upper and lower regions to the net source by \(s_U(x)\) and \(s_L(x)\), respectively. Integrating the mode-weighted source \(W(x,z)\) over depth in each region gives

\[
s_U(x)=\int_{z_c}^{0}W(x,z)\,\mathrm dz,\qquad
s_L(x)=\int_{-H}^{z_c}W(x,z)\,\mathrm dz,\qquad
s_1(x)=s_U(x)+s_L(x).
\]

Near the core of D1, \(s_U\) is negative and \(s_L\) is positive, and the two contributions largely cancel at each cross-section (figure~\ref{fig:7}(c)). At the cross-section marked \(x_s=0.06\,\mathrm m\), the contributions are \(-1.608\) and \(+2.173\,\mathrm{m^{-1}}\), respectively, leaving a net source of \(s_1=+0.565\,\mathrm{m^{-1}}\). Moving outward from the core center, \(s_1\) in D1 changes from positive to negative and then back to positive (figure~\ref{fig:7}(d)), as the contributions from the lower and upper regions dominate in turn.

The symmetric reference solution S helps explain why the net excitation in D1 is much smaller than the contribution from either lobe alone. The gray dashed line for S in figure~\ref{fig:7}(d) coincides with the zero line. For S, denote the wave speed, squared background buoyancy frequency, displacement and background height corresponding to the density of a fluid parcel by \(c_0,N_0^2,\eta_0,q_0\), respectively. At a given cross-section, let \(z\) and \(z^\dagger=-H-z\) be a pair of heights related by reflection about the mid-depth plane. The background stratification is symmetric about this plane and the two-lobed displacement field is antisymmetric, so

\[
N_0^2(z^\dagger)=N_0^2(z),\qquad
\eta_0(x,z^\dagger)=-\eta_0(x,z),\qquad
q_0(x,z^\dagger)=-H-q_0(x,z).
\]

It follows that \(N_0^2(q_0)\) is even about the mid-depth plane, and the equivalent source \(S_0=[N_0^2(z)-N_0^2(q_0)]\eta_0/c_0^2\) in \eqref{eq:3.2} is odd about that plane. The positive mode-1 eigenfunction \(\phi_{1,0}\) for the short wave of matching phase speed is symmetric about mid-depth. Thus each of the products \(\phi_{1,0}\eta_0\) and \(\phi_{1,0}S_0\) takes values of equal magnitude and opposite sign at each pair of reflected heights. Integrating over depth as in \eqref{eq:2.15} and \eqref{eq:3.3}, respectively, gives

\[
S_0(x,z^\dagger)=-S_0(x,z),\qquad
\phi_{1,0}(z^\dagger)=\phi_{1,0}(z),\qquad
a_{1,0}(x)=s_{1,0}(x)=0.
\]

In the symmetric solution S, the local excitations of the short mode-1 wave by the upper and lower regions of the core therefore cancel exactly at every cross-section. The coefficient \(a_{1,0}(x)\) of the displacement projected onto this mode is also zero everywhere. In D1, the unequal density jumps across the upper and lower pycnoclines break this reflection symmetry. The contributions from the two regions cancel only partially, leaving a net source \(s_1(x)\) that changes sign with horizontal position. To explain a persistent tail of the kind shown in figure~\ref{fig:1}(c), we must also determine how these net excitations at different cross-sections combine to affect the mode-1 displacement at a common far-field position.

\subsection{Phase-weighted sum of source contributions along the core}\label{sec:3.2}

To compare how the net excitation at each cross-section contributes to the far-field displacement, we take the right boundary \(x=L\) of the computational half-domain as a common observation point. We denote the projected mode-1 displacement there by \(T=a_1(L)\). The vertical displacement profile of this mode at the boundary is \(T\phi_1(z)\). Since \(\phi_1(z)\) is positive in the interior of the fluid and has a maximum of one, \(|T|\) is the maximum absolute displacement of the mode-1 component at this cross-section. The displacement is upward for \(T>0\) and downward for \(T<0\). For a single harmonic whose phase speed matches the core speed, the zero-slope condition at the right boundary places a crest or a trough there, so \(|T|\) equals the tail amplitude. When the actual tail is close to this waveform, \(|T|\) provides an estimate of the amplitude \(A_1\) of its fundamental harmonic, and the sign of \(T\) gives its polarity at the right boundary. To identify the regions that contribute to this tail response, we sum the contributions from the cross-sections between the core center and the right boundary and compare their sum with \(T\) obtained directly from the full wave field.

To relate the net source \(s_1(x)\) at each cross-section to the mode-1 displacement coefficient \(a_1(x)\) extracted from the wave field, we multiply both sides of \eqref{eq:3.2} by the vertical eigenfunction \(\phi_1(z)\) of the mode-1 wave of matching phase speed and integrate over depth. Integrating the second vertical derivative term by parts twice transfers the \(z\) derivatives from \(\eta\) to \(\phi_1\), giving

\begin{equation}
\int_{-H}^{0}\phi_1\eta_{zz}\,\mathrm dz
=\left[\phi_1\eta_z-\phi_1'\eta\right]_{-H}^{0}
+\int_{-H}^{0}\phi_1''\eta\,\mathrm dz
=\int_{-H}^{0}\phi_1''\eta\,\mathrm dz.
\label{eq:3.4}
\end{equation}

Both \(\eta\) and \(\phi_1\) vanish at the rigid lid \(z=0\) and the rigid bed \(z=-H\), so the boundary term \(\left[\phi_1\eta_z-\phi_1'\eta\right]_{-H}^{0}\) in \eqref{eq:3.4} vanishes. For a given solution, \(\phi_1(z)\) and the limits of integration are independent of \(x\), so both \(x\) derivatives in the horizontal term can be taken outside the integral. Using \eqref{eq:3.4} to rewrite the vertical derivative term and combining it with the background stratification term gives

\[
\frac{\mathrm d^2}{\mathrm d x^2}\int_{-H}^{0}\phi_1\eta\,\mathrm dz
+\int_{-H}^{0}\eta\left(\phi_1''+\frac{N^2(z)}{c^2}\phi_1\right)\,\mathrm dz
=\int_{-H}^{0}\phi_1 S\,\mathrm dz.
\]

By \eqref{eq:2.15}, \(\int_{-H}^{0}\phi_1\eta\,\mathrm dz=I_0 a_1(x)\), and \(I_0\) is independent of \(x\), so the first term on the left is \(I_0 a_1''(x)\). The expression in parentheses in the second term is the left-hand side of the modal equation \eqref{eq:3.1} and equals \(k_*^2\phi_1\), so the integral is \(k_*^2 I_0 a_1(x)\). By \eqref{eq:3.3}, the right-hand side is \(I_0 s_1(x)\). Dividing both sides by \(I_0\) gives

\begin{equation}
a_1''(x)+k_*^2a_1(x)=s_1(x).
\label{eq:3.5}
\end{equation}

Equation \eqref{eq:3.5} relates the net source \(s_1(x)\) at each cross-section to the displacement coefficient \(a_1(x)\) extracted from the wave field. The coefficient \(a_1(x)\) satisfies a second-order differential equation in the horizontal coordinate \(x\) with source term \(s_1(x)=s_U(x)+s_L(x)\). By \eqref{eq:2.6}, \(a_1(x)\) has zero slope at both the core center and the right boundary of the half-domain, so \(a_1'(0)=a_1'(L)=0\). To relate the net sources at the individual cross-sections to the displacement \(T\) at the right boundary, we integrate \eqref{eq:3.5} over the half-domain with weight \(\cos(k_*x)\), which satisfies the zero-slope condition at the center. Green\textquotesingle s identity then gives

\begin{equation}
\begin{aligned}
\int_0^L(a_1''+k_*^2a_1)\cos(k_*x)\,\mathrm dx
&=\left[a_1'\cos(k_*x)+k_*a_1\sin(k_*x)\right]_0^L\\
&=k_*T\sin(k_*L).
\end{aligned}
\label{eq:3.6}
\end{equation}

The left-hand side of \eqref{eq:3.6} equals \(\int_0^L s_1(x)\cos(k_*x)\,\mathrm dx\). To track how different parts of the source region contribute to this integral, we define \(Q(X)=k_*^{-1}\int_0^X s_1(\xi)\cos(k_*\xi)\,\mathrm d\xi\) for any \(0\leq X\leq L\). The quantity \(Q(X)\) has the dimensions of displacement. It gives the net signed contribution from the core center to \(X\) when the source at each cross-section is weighted according to the horizontal phase of the short wave. Two cross-sections separated by half the wavelength of this wave have cosine weights of equal magnitude and opposite sign, so equal net sources at the two cross-sections make contributions to \(Q(X)\) that cancel. At \(X=L\), the integral includes the net sources over the entire half-domain, and \eqref{eq:3.6} gives \(Q(L)=T\sin(k_*L)\). The boundary phase factor \(\sin(k_*L)\) depends on the resonant wavenumber \(k_*\) in \eqref{eq:3.1} and the half-domain length \(L\). Even with the same boundary conditions, this factor can be zero or nonzero. Whether it vanishes determines whether the displacement \(T\) at the right boundary can be obtained from the source integral \(Q(L)\).

When \(\sin(k_*L)=0\), the half-domain spans an integer number of half-wavelengths of the short wave. The product \(T\sin(k_*L)\) then vanishes for any value of \(T\), so \(Q(L)=0\), or equivalently,

\begin{equation}
\int_0^L s_1(x)\cos(k_*x)\,\mathrm dx=0.
\label{eq:3.7}
\end{equation}

Equation \eqref{eq:3.7} is a compatibility condition on the net source. The displacement at the right boundary can still be nonzero. To determine \(T\) in this case, we take the displacement profile \(\eta(L,z)\) at the right boundary from the full DJL solution that satisfies the amplitude constraint on the main wave. Projecting this profile onto \(\phi_1(z)\) as in \eqref{eq:2.15} gives the coefficient \(T=a_1(L)\). When \(\sin(k_*L)\ne0\), the source integral \(Q(L)\) over the whole half-domain yields the displacement at the right boundary directly as \(T=Q(L)/\sin(k_*L)\).

When \(\sin(k_*L)\ne0\), we can determine the contributions of the upper and lower regions to the displacement \(T\) at the right boundary by multiplying \(s_U(x)\) and \(s_L(x)\) separately by the horizontal weight \(\cos(k_*x)/[k_*\sin(k_*L)]\) and integrating over the half-domain. To distinguish the contributions to \(T\) from different heights within each region, we use \eqref{eq:3.3} to write the net source \(s_1(x)\) at each cross-section as the depth integral of the mode-weighted source \(W(x,z)\), giving

\[
\begin{aligned}
T&=\int_0^L \frac{\cos(k_*x)}{k_*\sin(k_*L)}\,s_1(x)\,\mathrm dx\\
 &=\int_0^L \frac{\cos(k_*x)}{k_*\sin(k_*L)}
   \left[\int_{-H}^{0}W(x,z)\,\mathrm dz\right]\mathrm dx.
\end{aligned}
\]

At each cross-section the horizontal weight \(\cos(k_*x)/[k_*\sin(k_*L)]\) is independent of height \(z\) and can be taken inside the depth integral. We denote its product with \(W(x,z)\) by

\begin{equation}
K(x,z)=\frac{W(x,z)\cos(k_*x)}{k_*\sin(k_*L)}.
\label{eq:3.8}
\end{equation}

Here \(K(x,z)\) is the signed contribution per unit area from the source at \((x,z)\) to the displacement \(T\) at the right boundary. Integrating \(K\) over the entire half-domain gives

\begin{equation}
T=\int_0^L\int_{-H}^{0}K(x,z)\,\mathrm dz\,\mathrm dx.
\label{eq:3.9}
\end{equation}

To distinguish the contributions from different horizontal intervals to the displacement \(T\) at the right boundary, we first integrate \(K(x,z)\) in \eqref{eq:3.9} over depth at each horizontal position \(x\). This gives the signed contribution per unit horizontal length, \(g(x)\). Integrating \(g(x)\) from the core center \(x=0\) to \(X\) then gives the cumulative contribution \(\mathcal T(X)\) from that interval to \(T\),

\begin{equation}
\begin{aligned}
g(x)&=\int_{-H}^{0}K(x,z)\,\mathrm dz
=s_1(x)\mathcal G(x),
\qquad \mathcal G(x)=\frac{\cos(k_*x)}{k_*\sin(k_*L)},\\
\mathcal T(X)&=\int_0^Xg(x)\,\mathrm dx
=\frac{Q(X)}{\sin(k_*L)},\qquad \mathcal T(L)=T.
\end{aligned}
\label{eq:3.10}
\end{equation}

In \eqref{eq:3.10}, \(\mathcal G(x)\) is the horizontal weight applied to the net source \(s_1(x)\) at each cross-section in the integral for the displacement at the right boundary. For a given solution, the denominator \(k_*\sin(k_*L)\) is the same at every cross-section, while the numerator \(\cos(k_*x)\) varies with the horizontal phase of the short wave. The interval \([x,x+\mathrm dx]\) contributes \(g(x)\,\mathrm dx\) to \(T\). When \(s_1(x)\) and \(\mathcal G(x)\) have the same sign, this interval makes a positive (upward) contribution to \(T\). When they have opposite signs, it is negative (downward). As the upper limit of integration \(X\) moves to the right from the core center, the cumulative contribution \(\mathcal T(X)\) rises over intervals of positive contribution and falls over intervals of negative contribution. At \(X=L\) the integral includes the contributions from the entire half-domain, giving \(\mathcal T(L)=T=a_1(L)\).

To recover the waveform in the fitting window from the displacement \(T\) obtained by integrating the source, we also need the horizontal phase of the short wave at each cross-section relative to its phase at the right boundary. Where the net source vanishes, the solution of \eqref{eq:3.5} can be written as \(a_1(x)=C\cos(k_*x)+Q\sin(k_*x)\) with constant coefficients \(C\) and \(Q\). To examine how the net source near the core affects the shape of the tail, we use the same cosine and sine functions where the source is present, but allow \(C\) and \(Q\) to vary with horizontal position. At each cross-section \(X\), we choose the cosine and sine coefficients \(C(X)\) and \(Q(X)\) so that the resulting sinusoid matches both the displacement \(a_1(X)\) and its horizontal slope \(a_1'(X)\) there,

\begin{equation}
\begin{aligned}
a_1(X)&=C(X)\cos(k_*X)+Q(X)\sin(k_*X),\\
a_1'(X)&=k_*[-C(X)\sin(k_*X)+Q(X)\cos(k_*X)].
\end{aligned}
\label{eq:3.11}
\end{equation}

Solving these two equations gives

\begin{equation}
\begin{aligned}
C(X)&=a_1(X)\cos(k_*X)
       -\frac{a_1'(X)}{k_*}\sin(k_*X),\\
Q(X)&=a_1(X)\sin(k_*X)
       +\frac{a_1'(X)}{k_*}\cos(k_*X).
\end{aligned}
\label{eq:3.12}
\end{equation}

On differentiation with respect to \(X\), the cross terms containing \(a_1'\) cancel, and \eqref{eq:3.5} gives

\begin{equation}
\begin{aligned}
C'(X)&=-\frac{a_1''(X)+k_*^2a_1(X)}{k_*}\sin(k_*X)
      =-\frac{s_1(X)}{k_*}\sin(k_*X),\\
Q'(X)&=\frac{a_1''(X)+k_*^2a_1(X)}{k_*}\cos(k_*X)
      =\frac{s_1(X)}{k_*}\cos(k_*X).
\end{aligned}
\label{eq:3.13}
\end{equation}

The condition \(a_1'(0)=0\) at the core center gives \(C(0)=a_1(0)\) and \(Q(0)=0\). Integrating from the center to \(X\) then gives

\begin{equation}
\begin{aligned}
C(X)&=a_1(0)-\frac{1}{k_*}\int_0^X s_1(\xi)\sin(k_*\xi)\,\mathrm d\xi,\\
Q(X)&=\frac{1}{k_*}\int_0^X s_1(\xi)\cos(k_*\xi)\,\mathrm d\xi.
\end{aligned}
\label{eq:3.14}
\end{equation}

Equation \eqref{eq:3.14} shows how the net source obtained by integrating over depth changes \(C\) and \(Q\) through the sine and cosine weights, respectively. Even if the net sources at two positions have the same sign, their contributions to the same coefficient can cancel if the short wave has different phases at the two positions. The sine coefficient \(Q(X)\) accumulates from zero at the center and is precisely the cosine-weighted source integral defined after \eqref{eq:3.6}. The cosine coefficient \(C(X)\) also contains the central displacement coefficient \(a_1(0)\), which is determined by the full boundary-value problem.

Setting \(X=L\) in \eqref{eq:3.12} and substituting the displacement \(a_1(L)=T\) and the zero-slope condition \(a_1'(L)=0\) at the right boundary gives

\begin{equation}
C(L)=T\cos(k_*L),\qquad
Q(L)=T\sin(k_*L),\qquad
T=\frac{Q(L)}{\sin(k_*L)}\quad[\sin(k_*L)\ne0].
\label{eq:3.15}
\end{equation}

If \(s_1(x)=0\) throughout a fitting window extending to the right boundary, \eqref{eq:3.13} shows that the cosine and sine coefficients \(C\) and \(Q\) retain their respective boundary values throughout that window. Substituting \(C(L)\) and \(Q(L)\) from \eqref{eq:3.15} into \eqref{eq:3.11} then gives the mode-1 waveform and the amplitude of its fundamental harmonic in the fitting window,

\begin{equation}
a_1(x)=T\cos[k_*(x-L)],\qquad
A_1=\sqrt{C^2+Q^2}=|T|.
\label{eq:3.16}
\end{equation}

When \(T\ne0\), the mode-1 tail oscillates as a cosine with wavenumber \(k_*\) in this window of vanishing net source. The right boundary is a crest for \(T>0\) and a trough for \(T<0\). If the net source at each cross-section in the fitting window is sufficiently weak, \eqref{eq:3.16} gives an approximate waveform for the tail, and \(|T|\) can be used to estimate the amplitude \(A_1\) of its fundamental harmonic.

To quantify cancellation between the upper and lower regions at the same cross-section and cancellation between different cross-sections separately, we consider the phase integral \(Q(L)\) in \eqref{eq:3.15}. By \eqref{eq:3.13}, the contribution per unit horizontal length from the net source at position \(x\) to \(Q(L)\) is

\begin{equation}
\begin{aligned}
Q_x(x)&\equiv\frac{\mathrm dQ(x)}{\mathrm dx}
=\frac{s_1(x)\cos(k_*x)}{k_*},\\
Q(L)&=\int_0^LQ_x(x)\,\mathrm dx,\qquad
g(x)=\frac{Q_x(x)}{\sin(k_*L)}
\quad[\sin(k_*L)\ne0].
\end{aligned}
\label{eq:3.17}
\end{equation}

For a given solution, the boundary phase factor \(\sin(k_*L)\) is the same at every cross-section. We can therefore quantify cancellation between source contributions in the phase integral \(Q(L)\) and then use \eqref{eq:3.15} to obtain the displacement at the right boundary. To compare the total absolute contributions before and after cancellation between the upper and lower regions, we apply the same weight \(|\cos(k_*x)|/k_*\) in both totals at each cross-section and define

\begin{equation}
\begin{aligned}
V_0&=\int_0^L\left(|s_U|+|s_L|\right)
              \frac{|\cos(k_*x)|}{k_*}\,\mathrm dx,\\
V_1&=\int_0^L|s_U+s_L|
              \frac{|\cos(k_*x)|}{k_*}\,\mathrm dx
     =\int_0^L|Q_x(x)|\,\mathrm dx,\\
|T|&=\frac{V_0}{|\sin(k_*L)|}
      \frac{V_1}{V_0}\frac{|Q(L)|}{V_1}
\qquad[V_1>0,\ \sin(k_*L)\ne0].
\end{aligned}
\label{eq:3.18}
\end{equation}

The quantity \(V_0\) is the total absolute contribution over the half-domain before cancellation between the upper and lower regions. Adding \(s_U\) and \(s_L\) with their signs at each cross-section and then integrating the remaining absolute contributions gives \(V_1\). Thus \(V_1/V_0\) is the fraction retained after cancellation within each cross-section. When the net sources at different cross-sections are then combined according to the horizontal phase of the short wave, the signed sum of the positive and negative contributions is \(Q(L)\), and \(|Q(L)|/V_1\) is the fraction retained after this second step.

\begin{figure}[htbp]
\centering
\includegraphics[width=\linewidth]{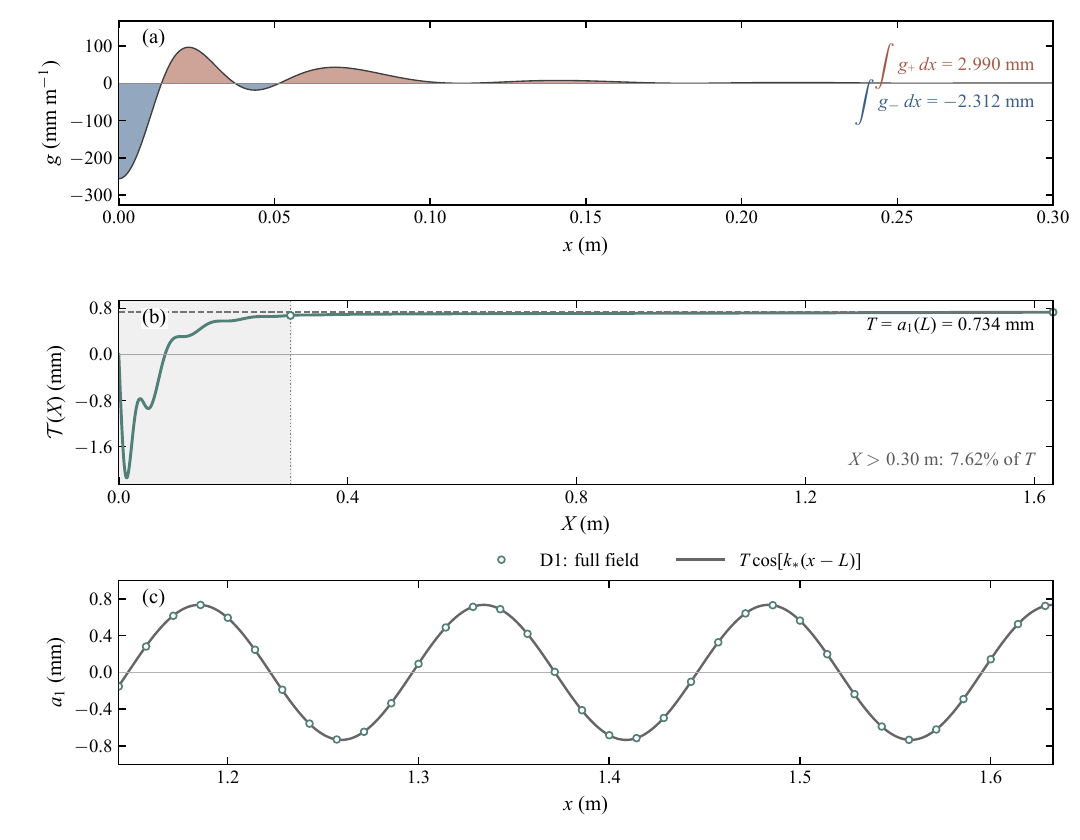}
\caption{Contributions from different horizontal positions and reconstruction of the tail in D1. (a) Contribution per unit length \(g(x)\) to the displacement \(T=a_1(L)\) at the right boundary. Red and blue indicate the positive and negative parts, respectively. The annotations give the integrals of \(g_+=\max(g,0)\) and \(g_-=\min(g,0)\) over \(0\leq x\leq0.30\,\mathrm m\). (b) Cumulative contribution \(\mathcal T(X)\) over the full half-domain. Gray shading marks the interval shown in (a), the dashed line gives the boundary value from the original wave field, and the dots mark \(X=0.30\,\mathrm m\) and \(X=L\). (c) Mode-1 projection of the computed field (open circles) and reconstruction from \eqref{eq:3.16} (solid line). Here \(L=1.63\,\mathrm m\) and \(k_*=42.1\,\mathrm{m^{-1}}\). The reconstruction uses \(T\) from the full source integral.}
\label{fig:8}
\end{figure}

Consider D1 as an example of a solution with a tail. Integrating over the half-domain in \eqref{eq:3.18} gives a total absolute contribution of \(V_0=30.3\,\mathrm{mm}\) before cancellation between the upper and lower regions. After cancellation within each cross-section, the total available for horizontal superposition is \(V_1=1.96\,\mathrm{mm}\), only \(6.47\%\) of \(V_0\). Figure~\ref{fig:8}(a) shows \(g(x)\), the contribution per unit horizontal length to the displacement at the right boundary. By \eqref{eq:3.17}, we obtain this quantity by dividing \(Q_x(x)\), the corresponding contribution per unit length to the phase integral, by the boundary phase factor. Near the core center, the net source in figure~\ref{fig:7}(d) is positive. In D1, however, \(\sin(k_*L)=-0.365\), so \(\mathcal G(0)<0\) and this region makes a negative contribution in figure~\ref{fig:8}(a). Farther from the center there are two distinct regions of positive contribution, followed by weaker contributions of alternating sign. Integrating the positive and negative parts of \(g\) separately over \(0\leq x\leq0.30\,\mathrm m\) gives the signed areas of the red and blue regions. The corresponding contributions are \(+2.990\) and \(-2.312\,\mathrm{mm}\), leaving only \(+0.678\,\mathrm{mm}\) when added.

Figure~\ref{fig:8}(b) shows the integral of \(g(x)\) from the core center to successive positions out to the right boundary. The negative contribution near the center initially brings \(\mathcal T(X)\) down to about \(-2.14\,\mathrm{mm}\). The curve then rises through the regions of positive contribution, reaching the value of \(+0.678\,\mathrm{mm}\) calculated in figure~\ref{fig:8}(a) at \(X=0.30\,\mathrm m\). The cross-sections beyond this interval contribute a further \(+0.0559\,\mathrm{mm}\), or \(7.62\%\) of the displacement at the right boundary. Integrating to \(L\) gives \(T=+0.734\,\mathrm{mm}\), in agreement with the direct projection of the numerical solution D1 at this boundary. By \eqref{eq:3.15}, the corresponding phase integral over the full half-domain is \(Q(L)=T\sin(k_*L)=-0.268\,\mathrm{mm}\), whose magnitude is only \(13.7\%\) of \(V_1\).

We can also group the contributions to \(T\) over the whole half-domain according to whether the source lies in the upper or the lower region. Multiplying \(s_U\) and \(s_L\) separately by the horizontal weight \(\mathcal G(x)\) in \eqref{eq:3.10} and integrating gives \(+32.352\,\mathrm{mm}\) from the upper region and \(-31.618\,\mathrm{mm}\) from the lower region. Both contributions are much larger in magnitude than the resulting \(|T|\). The upward contribution from the upper region is slightly larger, leaving a displacement of \(+0.734\,\mathrm{mm}\) at the right boundary.

Substituting the endpoint value \(T=+0.734\,\mathrm{mm}\) from the integral in figure~\ref{fig:8}(b) and the resonant wavenumber \(k_*\) into \eqref{eq:3.16} reconstructs the horizontal waveform of D1 throughout the fitting window (figure~\ref{fig:8}(c)). Over \(0.7L\leq x\leq L\), the ratio \(\|s_1\|_2/\|k_*^2a_1\|_2\) is only \(0.0744\%\), and the relative \(L_2\) difference between the reconstructed waveform and the projection \(a_1(x)\) of the numerical solution is \(0.397\%\). A harmonic fit to this projection gives a fundamental amplitude \(A_1=0.734\,\mathrm{mm}\) close to \(|T|\). The displacement of the fundamental at the right boundary is also close to \(T\), and the fitted wavenumber differs from \(k_*\) by \(0.0327\%\). The vertical profile of the fundamental displacement agrees with the shape of the eigenfunction \(\phi_1(z)\) for the short wave whose phase speed matches the core speed, with a relative error of \(0.0313\%\) according to \eqref{eq:2.18}. Because \(\phi_1(z)\) has the same sign throughout the interior of the fluid, this fundamental component makes the upper and lower isopycnals rise together at a crest and fall together at the adjacent trough. The mode-1 component excited by the core continues to oscillate approximately as a cosine in the horizontal direction through the fitting window, where the net source is very weak, forming a persistent mode-1 tail.

\begin{figure}[htbp]
\centering
\includegraphics[width=\linewidth]{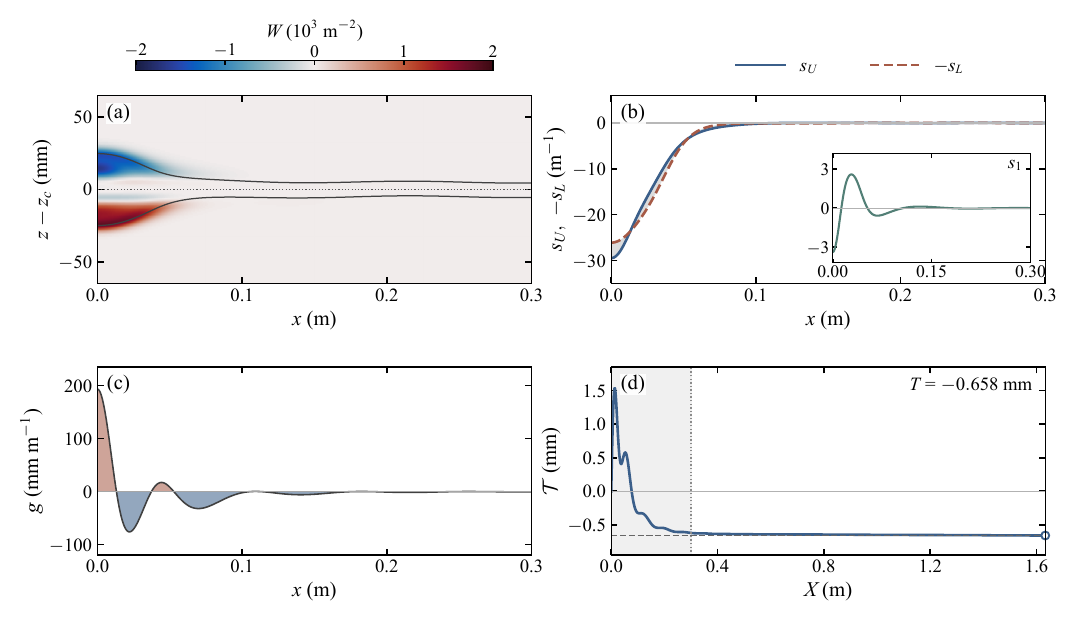}
\caption{Vertical projection of the source and contributions from different horizontal positions in T1. (a) Mode-weighted source \(W\). Solid lines show the isopycnals \(z-\eta=z_1,z_2\), and the dotted line marks \(z=z_c\). (b) Upper and lower contributions \(s_U\) and \(s_L\) to the net source at each cross-section, with the lower contribution plotted as \(-s_L\). The inset shows the net source \(s_1=s_U+s_L\), with the vertical axis in \(\mathrm{m^{-1}}\). (c) Horizontal contribution per unit length \(g\), with positive and negative parts in red and blue, respectively. (d) Cumulative contribution \(\mathcal T(X)\) over the full half-domain. The dashed line and the open circle at the endpoint indicate \(T=a_1(L)\) from the original wave field. Gray shading marks the horizontal interval shown in (a--c). Panel (a) has equal horizontal and vertical scales and the same color scale limits as figure~\ref{fig:7}(b).}
\label{fig:9}
\end{figure}

\begin{figure}[htbp]
\centering
\includegraphics[width=\linewidth]{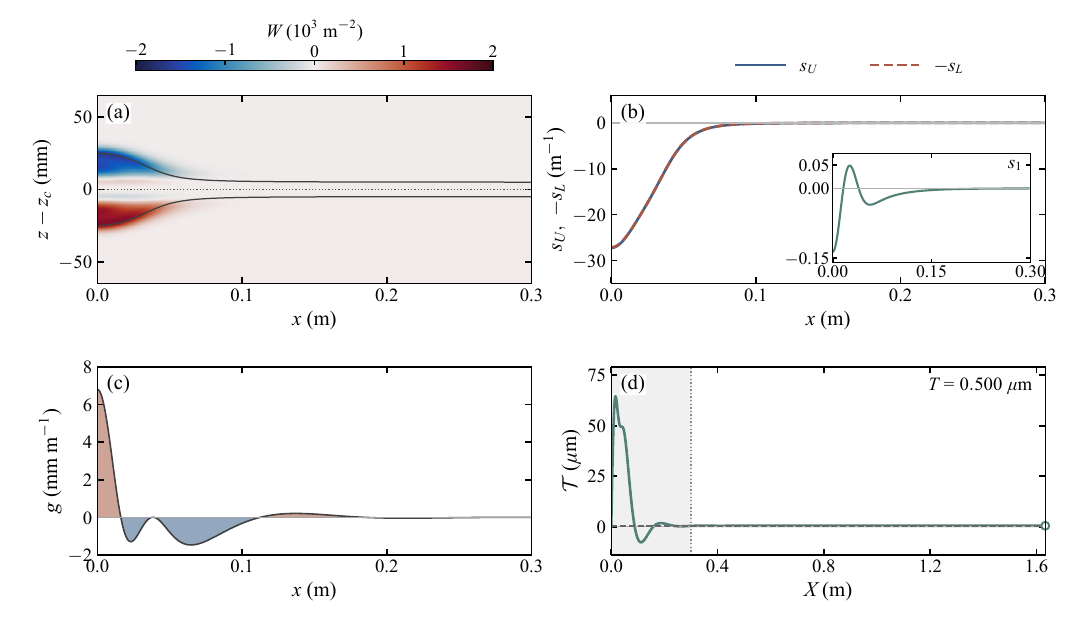}
\caption{Vertical projection of the source and contributions from different horizontal positions in P1. Quantities and symbols in each panel are as in figure~\ref{fig:9}. In (a), height is measured from the midpoint \(z_c\) between the pycnocline centers in P1, and the color scale is the same as in figure~\ref{fig:9}(a). The vertical axis ranges in the inset of (b) and in (c) are smaller than in figure~\ref{fig:9}, and the cumulative contribution \(\mathcal T(X)\) in (d) is expressed in \(\mu\mathrm{m}\).}
\label{fig:10}
\end{figure}

In the core of D1, the source is predominantly negative in the upper region and positive in the lower region, and the tail displacement at the right boundary is upward. T1, with pycnocline-thickness asymmetry, and P1, with pycnocline offset, also have two source regions of opposite sign (figures~\ref{fig:9}(a) and \ref{fig:10}(a)), but the net effect of these contributions differs between the two cases. In both, the region near the core center makes a positive contribution to the displacement at the right boundary. Once contributions from the full half-domain are included, the displacement there is downward in T1, whereas only a small upward displacement remains in P1. To explain this difference, we use the background stratification and wave speed of each solution to determine the vertical mode and wavenumber of the short mode-1 wave whose phase speed matches the core speed. Following the procedure in figure~\ref{fig:8}(a,b), we then compare the net sources left after cancellation between the upper and lower regions at each cross-section and their contributions to the displacement at the right boundary.

At the core center in D1, the positive contribution from the lower region dominates the net source (figure~\ref{fig:7}(c,d)). In T1, the negative contribution from the upper region dominates at the core center (figure~\ref{fig:9}(b)). There, \(s_U\) and \(s_L\) are \(-29.480\) and \(+26.105\,\mathrm{m^{-1}}\), respectively, leaving a net source of \(-3.375\,\mathrm{m^{-1}}\). Moving outward from the center in T1, the net source changes from negative to positive, followed by a weaker negative region. This reverses the sequence found near the core in D1, where the net source changes from positive to negative and back to positive.

In T1 the total absolute contribution over the half-domain decreases from \(V_0=29.8\,\mathrm{mm}\) before cancellation between the upper and lower regions to \(V_1=1.69\,\mathrm{mm}\) after cancellation, leaving \(5.68\%\) of the original total. Both the net source at the center and the weight \(\mathcal G(0)\) in \eqref{eq:3.10} are negative, so the region near the center makes a positive contribution to the displacement at the right boundary (figure~\ref{fig:9}(c)). The cumulative contribution \(\mathcal T(X)\) in figure~\ref{fig:9}(d) initially rises to about \(+1.54\,\mathrm{mm}\). Farther out, the negative contributions together exceed the net positive contribution accumulated up to that point. The curve falls and crosses zero, ultimately giving \(T=-0.658\,\mathrm{mm}\). Multiplying this boundary value by the phase factor \(\sin(k_*L)=-0.415\) gives \(Q(L)=+0.273\,\mathrm{mm}\), whose magnitude is \(16.1\%\) of \(V_1\). Since the boundary phase factors in D1 and T1 are both negative, the opposite displacements at the right boundary arise from the opposite signs of the two phase integrals. In each case the displacement of the fitted fundamental at the right boundary is close to the corresponding \(T\). The tail thus has a crest at the right boundary in D1 and a trough there in T1.

In P1, the upper and lower contributions to the net source at each cross-section cancel more fully within the core. The curves for \(s_U\) and \(-s_L\) in figure~\ref{fig:10}(b) nearly coincide. At the core center the upper and lower contributions are \(-27.246\) and \(+27.110\,\mathrm{m^{-1}}\), respectively. These are comparable in magnitude to their counterparts at the center in T1, yet their sum is only \(-0.136\,\mathrm{m^{-1}}\). The inset shows that the small residual net source still takes both positive and negative values at different horizontal positions.

For P1, \(V_0=28.9\,\mathrm{mm}\), close to the values for D1 and T1. After cancellation between the upper and lower regions within each cross-section, the total over the half-domain is only \(0.244\%\) of \(V_0\), giving \(V_1=70.5\,\mathrm{\mu m}\). In figure~\ref{fig:10}(c,d), the positive contribution near the center first raises \(\mathcal T(X)\) to about \(+64.5\,\mathrm{\mu m}\). The negative contribution from the adjacent region then brings it down to about \(-7.64\,\mathrm{\mu m}\). As the contributions from cross-sections farther out are included, the curve returns close to zero, leaving a small positive displacement \(T=+0.500\,\mathrm{\mu m}\). Since \(\sin(k_*L)=-0.477\), the corresponding phase integral is \(Q(L)=-0.238\,\mathrm{\mu m}\), whose magnitude is only \(0.337\%\) of \(V_1\). The sources in the two lobes of P1 largely cancel within each cross-section, and the remaining net sources again cancel almost completely when summed along the horizontal direction. Thus, although both source regions are clearly visible in figure~\ref{fig:10}(a), the displacement at the right boundary is only of the order of a micrometer.

In figures~\ref{fig:9}(d) and \ref{fig:10}(d), the cumulative source contribution at \(L\) agrees in each case with the projection \(a_1(L)\) at the right boundary obtained from the corresponding numerical solution. To test whether the cosine waveform reconstructed from the boundary displacement reproduces the oscillations throughout the fitting window, we substitute the endpoint value \(T\) from the source integral and the resonant wavenumber \(k_*\) for each of T1 and P1 into \eqref{eq:3.16}. We compare the result point by point with the projection \(a_1(x)\) over \(0.7L\leq x\leq L\). The relative \(L_2\) difference is \(0.320\%\) for T1 and less than \(10^{-4}\%\) for P1.

The background stratification in each case examined here admits a short mode-1 wave whose phase speed matches the speed of the mode-2 core. Finite-amplitude isopycnal deformations within the core can excite this short wave through nonlinear interactions. In the symmetric solution S, the effects of the upper and lower lobes on the short wave cancel exactly at each cross-section, and there is no persistent mode-1 tail in the far field. In the three solutions with tails, the net excitations at different cross-sections reinforce or cancel one another according to the horizontal phase of the short wave. For the given boundary conditions, their sum determines the strength of the tail and its polarity at the common far boundary. Both D1 and T1 have predominantly negative sources in the upper part of the core and positive sources in the lower part, yet the resulting displacements give a crest at the right boundary in D1 and a trough there in T1. In P1, the contributions from the two lobes largely cancel within each cross-section, and the remaining net excitations at different cross-sections cancel almost completely when summed along the horizontal direction, leaving a very weak tail. In these solutions with tails, the mode-1 displacement continues to vary approximately as a cosine with horizontal position beyond the main region of excitation, forming a persistent tail whose phase speed matches the speed of the core. Because this mode has the same sign throughout the interior of the fluid, the upper and lower isopycnals rise together at a crest and fall together at the adjacent trough. In the next section we examine how the structure of the core changes with the stratification and how these changes affect the strength and polarity of the tail.

\FloatBarrier

\section{Effects of stratification asymmetry on the wave core and its tail}\label{sec:4}

In this section we examine how the core and its tail change as the stratification becomes more asymmetric at fixed main-wave amplitude. We follow the amplitudes and positions of the upper and lower lobes and the flow within the core along three parameter paths, varying the density jumps, pycnocline thicknesses and pycnocline offset, respectively. We use the phase integral from Section~\ref{sec:3.2} to explain how the strength and polarity of the tail change with the stratification.

We take the symmetric solution S from Section~\ref{sec:3} as the common reference. The water depth is \(H=0.46\,\mathrm m\), and the centers of the two density transitions are at \(z_1=-0.225\,\mathrm m\) and \(z_2=-0.235\,\mathrm m\), separated by \(\ell=10\,\mathrm{mm}\). The mean nominal density jump is \(\Delta\rho=12\,\mathrm{kg\,m^{-3}}\), the mean thickness parameter is \(d=5\,\mathrm{mm}\), and the reference density is \(\rho_0=1012\,\mathrm{kg\,m^{-3}}\). Starting from S, we follow three paths by increasing the density-jump asymmetry \(\epsilon_D\), the pycnocline-thickness asymmetry \(\epsilon_T\) or the pycnocline offset \(\epsilon_P\) as defined in \eqref{eq:2.3}. Along each path, only one parameter varies and the other two remain zero. Each path covers \(0\leq\epsilon\leq5/12\), where \(\epsilon\) denotes the parameter varied along that path. At \(\epsilon=i/12\) (\(i=1,\ldots,5\)), the cases on the three paths are denoted by D\(i\), T\(i\) and P\(i\), respectively. The three cases with \(i=1\) are D1, T1 and P1, used in Section~\ref{sec:3.2} to test the reconstruction of the tail.

For all three families we use a half-domain of length \(L=1.63\,\mathrm m\), a \(512\times480\) grid and the boundary conditions in \eqref{eq:2.6}. As in Section~\ref{sec:3}, we prescribe \(A=20\,\mathrm{mm}\), where the amplitude is the maximum absolute displacement of the larger lobe on the continuous vertical profile at the core center (Appendix~\ref{sec:A.1}). As a check on the solutions, we also reverse the continuation over selected intervals, decreasing the stratification parameter and comparing the full displacement fields obtained by forward and reverse continuation at the same parameter value. The largest relative \(L_2\) difference over the intervals checked in families D and T is \(1.26\times10^{-12}\). For each wave field, we use its own background stratification to determine the vertical structure of the short mode-1 wave whose phase speed matches the speed of that field\textquotesingle s core. This allows us to compare the displacement directions of the computed tails at a common far boundary and to use the spatial integrals of Section~\ref{sec:3} to identify the regions responsible for changes in that displacement.

\subsection{Effect of internal asymmetry in the stratification}\label{sec:4.1}

\begin{figure}[htbp]
\centering
\includegraphics[width=\linewidth]{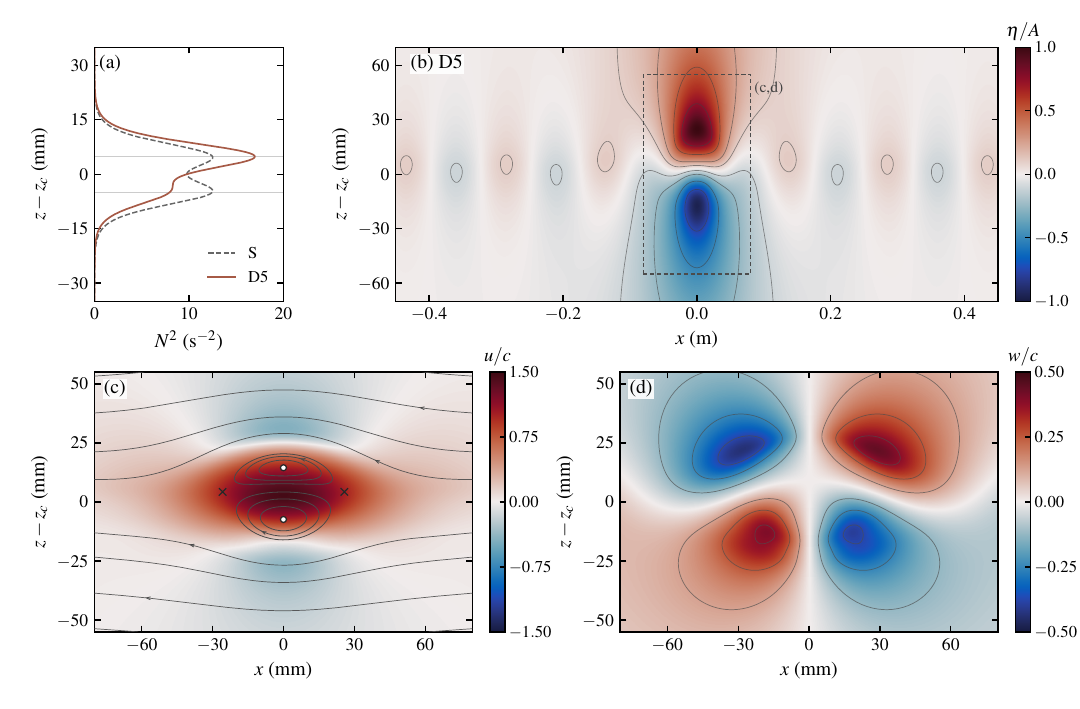}
\caption{Wave field in case D5 with density-jump asymmetry (\(\epsilon_D=5/12\), \(A=20\,\mathrm{mm}\), \(z_c=-0.23\,\mathrm m\)). (a) Squared background buoyancy frequency for D5 (solid red line) and S (dashed gray line). Thin gray horizontal lines mark the centers of the two density transitions. (b) Displacement \(\eta/A\) and its contours. Dashed boxes mark the windows shown in (c) and (d). (c) Horizontal velocity \(u/c\) in the fixed frame and streamlines in the wave-moving frame. Open circles and crosses mark elliptic and hyperbolic stagnation points, respectively. Arrows show the flow direction in the wave-moving frame. (d) Vertical velocity \(w/c\). The velocities in each field are normalized by its own wave speed. The components \(u,w\) are velocities in the fixed frame, and the streamlines correspond to \((u-c,w)\). Closed streamlines within the core show its internal structure. The vertical exaggeration in (b) is approximately 2.71. Panels (c) and (d) have equal horizontal and vertical scales.}
\label{fig:11}
\end{figure}

\begin{figure}[htbp]
\centering
\includegraphics[width=\linewidth]{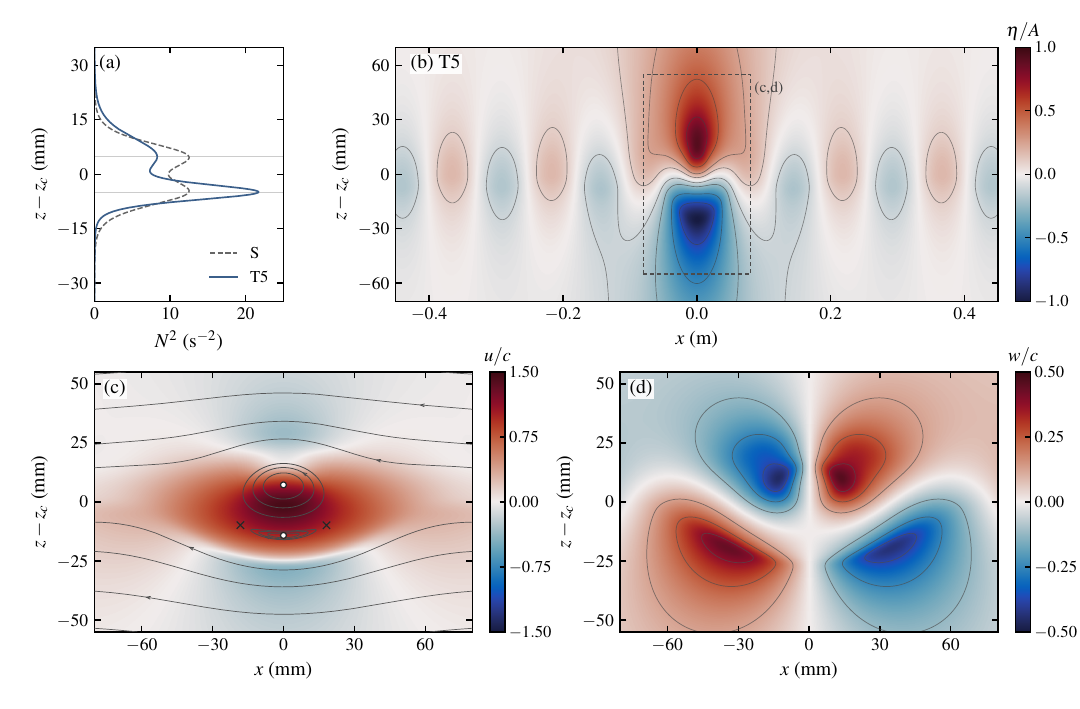}
\caption{Wave field in case T5 with pycnocline-thickness asymmetry (\(\epsilon_T=5/12\), \(d_1=7.083\), \(d_2=2.917\,\mathrm{mm}\), \(\Delta\rho_1=\Delta\rho_2=12\,\mathrm{kg\,m^{-3}}\)). (a) Squared background buoyancy frequency for T5 (solid blue line) and S (dashed gray line). (b) Displacement \(\eta/A\). (c) Horizontal velocity \(u/c\), with streamlines and elliptic and hyperbolic stagnation points in the wave-moving frame. (d) Vertical velocity \(w/c\). The windows, color scales, symbols and display scales in (b--d) are the same as in figure~\ref{fig:11}.}
\label{fig:12}
\end{figure}

Both density-jump asymmetry and pycnocline-thickness asymmetry leave the centers of the two density transitions fixed. We can therefore compare the cores relative to the same midpoint \(z_c=(z_1+z_2)/2=-0.23\,\mathrm m\) between the pycnocline centers. In family D both transitions retain a thickness of \(5\,\mathrm{mm}\). As \(\epsilon_D\) increases, the upper transition accounts for a larger share of the total nominal density jump and the lower transition for a correspondingly smaller share (figure~\ref{fig:11}(a)). In family T the nominal density jump across each transition remains constant, and changes in thickness redistribute the density gradient over depth (figure~\ref{fig:12}(a)). By \eqref{eq:2.2}, the peak squared buoyancy frequency of an individual density component is proportional to \(\Delta\rho_j/d_j\). In D5 the nominal density jumps across the upper and lower transitions are \(17\) and \(7\,\mathrm{kg\,m^{-3}}\), respectively. The upper gradient is stronger and the lower gradient weaker than in the symmetric background. The D5 core retains its two lobes of opposite displacement. The upper, positive lobe retains the main-wave amplitude, the lower, negative lobe weakens, and an oscillatory tail is visible on either side of the core (figure~\ref{fig:11}(b)).

In family T the upper and lower transitions each account for a nominal density jump of \(12\,\mathrm{kg\,m^{-3}}\). As \(\epsilon_T\) increases, the upper transition thickens and the lower one thins, with thickness parameters reaching \(d_1=7.083\) and \(d_2=2.917\,\mathrm{mm}\), respectively, in T5. The upper gradient is therefore gentler, and the region of strong gradient in the lower transition is more concentrated (figure~\ref{fig:12}(a)). In this case the lower, negative displacement lobe retains the main-wave amplitude, the upper, positive lobe weakens, and the tail near the core is more pronounced than in D5 (figure~\ref{fig:12}(b)). D5 and T5 have the same total nominal density jump and mean thickness, yet the stronger lobe is on opposite sides of the core in the two cases.

These differences are also evident in the flow within the core. In both figure~\ref{fig:11}(c) and figure~\ref{fig:12}(c), the larger horizontal velocities are concentrated between the two displacement lobes. Each field has two elliptic stagnation points, one above the other, with closed streamlines around them and hyperbolic stagnation points on the flanks. The closed streamlines within the core are flatter on the upper side in D5 and on the lower side in T5. The vertical arrangement of the elliptic and hyperbolic points also differs between the two cases. The vertical velocity changes sign between the front and rear of the core, with regions of alternating sign over depth. The shapes of the regions of large vertical velocity also differ between the upper and lower parts of the core (figures~\ref{fig:11}(d) and \ref{fig:12}(d)).

\begin{figure}[htbp]
\centering
\includegraphics[width=\linewidth]{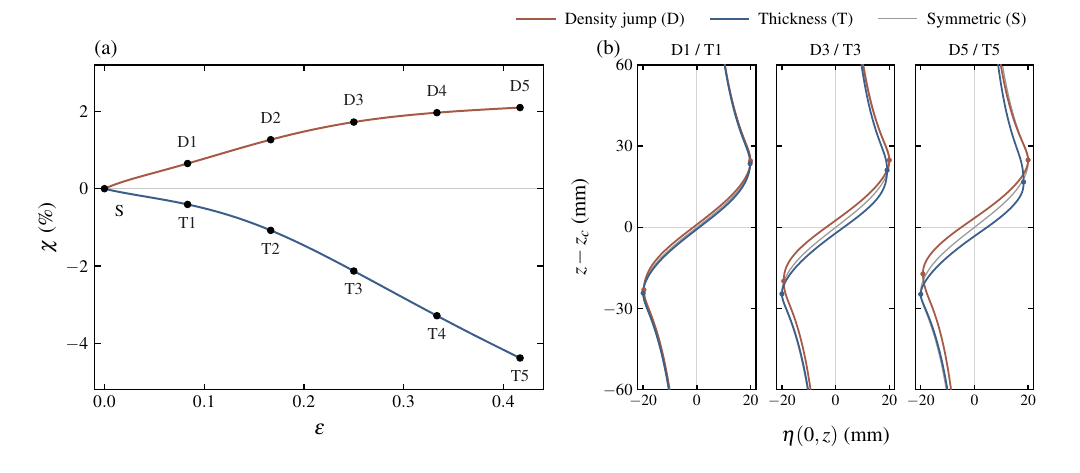}
\caption{Amplitudes and peak positions of the upper and lower core lobes as asymmetry between the two density transitions increases. (a) Lobe asymmetry \(\chi\). Solid lines connect the steady states obtained by forward continuation, and filled black circles mark the values of \(\chi\) for S, D1--D5 and T1--T5. (b) Vertical displacement profiles at the core center for D1/T1, D3/T3 and D5/T5, from left to right. Small colored dots mark the extrema in the upper and lower lobes. Solid red and blue lines denote families D and T, respectively, and the thin solid gray line denotes the common symmetric reference S. All profiles use the same displacement and height scales, with \(z_c=-0.23\,\mathrm m\).}
\label{fig:13}
\end{figure}

Figures~\ref{fig:11} and \ref{fig:12} show the wave fields at the ends of the two parameter paths. From the symmetric solution S to D5 or T5, one lobe retains the main-wave amplitude while the other weakens progressively as asymmetry increases (figure~\ref{fig:13}). To quantify the difference in amplitude and identify the stronger lobe, we take the amplitudes \(a_+\) and \(a_-\) of the positive and negative displacements on the central profile and define the lobe asymmetry \(\chi\) by

\begin{equation}
a_+=\max_z\eta_h(0,z),\qquad
a_-=-\min_z\eta_h(0,z),\qquad
\chi=\frac{a_+-a_-}{a_++a_-}.
\label{eq:4.1}
\end{equation}

Here \(a_+,a_->0\). The two lobes have equal amplitudes in the symmetric solution S, so \(\chi=0\). Starting from S, the two curves in figure~\ref{fig:13}(a) diverge on opposite sides of zero. As the upper pycnocline accounts for a larger share of the density jump, the lower, negative displacement lobe weakens. Thus \(\chi\) increases from zero in family D, with the increase slowing at larger \(\epsilon_D\). When the upper pycnocline thickens and the lower one thins, the upper, positive displacement lobe weakens, and \(\chi\) becomes increasingly negative in family T. At D5 and T5, the amplitudes of the weakened lobes are \(19.178\) and \(18.322\,\mathrm{mm}\), respectively, giving \(\chi=+2.10\%\) and \(-4.38\%\).

Figure~\ref{fig:13}(b) shows how the difference between the upper and lower lobes is reflected in the core shape. From D1/T1, close to S, to the more asymmetric D5/T5, the peak of the weakening lobe shifts progressively toward the midpoint between the pycnocline centers. The peak of the lobe that retains the main-wave amplitude stays at nearly the same height. Relative to the midpoint, the upper and lower peaks in S lie at \(+24.1\) and \(-24.1\,\mathrm{mm}\), respectively. The lower peak in D5 shifts to about \(-17.2\,\mathrm{mm}\) and the upper peak in T5 to about \(+16.8\,\mathrm{mm}\). In both cases the peak of the weakened lobe has moved about \(7\,\mathrm{mm}\) toward the midpoint, whereas the peak of the lobe that retains the main-wave amplitude lies within \(1\,\mathrm{mm}\) of its height in S.

\begin{figure}[htbp]
\centering
\includegraphics[width=\linewidth]{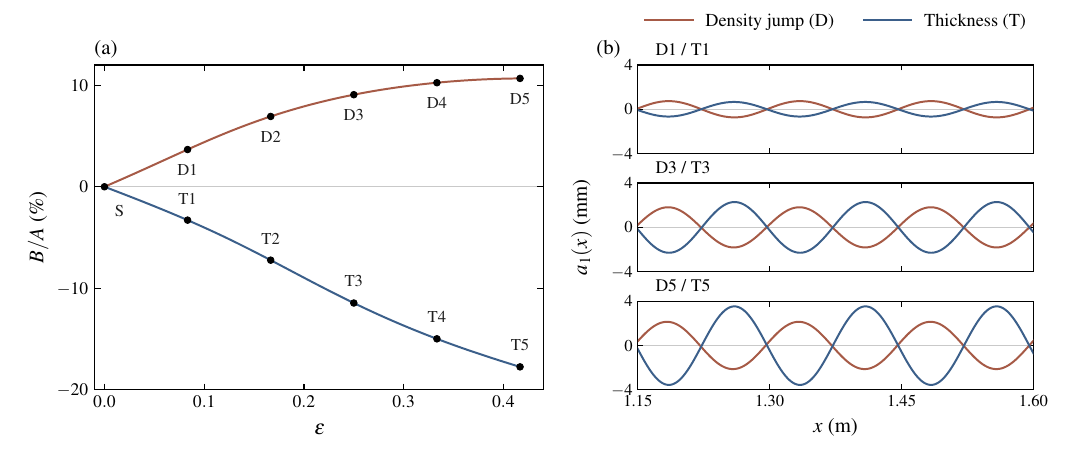}
\caption{Strength and polarity of the mode-1 tail as asymmetry between the two density transitions increases (common main-wave amplitude \(A=20\,\mathrm{mm}\)). (a) \(B/A\) as a function of the asymmetry parameter. Filled black circles mark S and the five numbered cases in each family. (b) Mode-1 projections of the computed tails for D1/T1, D3/T3 and D5/T5, from top to bottom. Solid red and blue lines denote families D and T, respectively. Each row in (b) shows the actual amplitudes and phases. The core center is at \(x=0\), and thin gray lines mark zero displacement.}
\label{fig:14}
\end{figure}

As the amplitude difference between the upper and lower lobes grows, the mode-1 tail strengthens progressively along both paths. At the common far boundary the tail displacement is upward for density-jump asymmetry and downward for pycnocline-thickness asymmetry (figure~\ref{fig:14}). To compare tail strength and polarity, we fit harmonics to the mode-1 displacement projection \(a_1(x)\) of the computed tail as in Section~\ref{sec:2.2.3}. We denote the signed displacement of the fitted fundamental at \(x=L\) by \(B\),

\begin{equation}
B=C_1\cos(k_{\mathrm{fit}}L)+D_1\sin(k_{\mathrm{fit}}L).
\label{eq:4.2}
\end{equation}

where \(C_1,D_1\) are the coefficients of the fundamental in \eqref{eq:2.16}. For each field, the mode-1 eigenfunction \(\phi_1(z)\) is taken to be positive and normalized as in \eqref{eq:2.14}. The sign of \(B/A\) in figure~\ref{fig:14}(a) therefore gives the displacement direction of the fundamental at the common far boundary, and its magnitude gives the size of that displacement relative to the main-wave amplitude. Over the positive parameter range examined, the curve for family D remains above zero and that for family T below zero. Both move progressively farther from zero as asymmetry increases. The corresponding waveforms can be seen in the computed tails in figure~\ref{fig:14}(b). From D1/T1 to D3/T3 and D5/T5, the oscillations increase in amplitude in both families, while the crests of one family still roughly coincide with the troughs of the other.

The tail amplitudes grow at different rates along the two paths, so the relative strengths of the two tails change with the degree of asymmetry. In the weakly asymmetric cases D1 and T1, the magnitudes of the fundamental displacement at the far boundary are \(0.734\) and \(0.658\,\mathrm{mm}\), respectively. The D1 tail is slightly stronger. As asymmetry increases, the growth in tail amplitude slows for density-jump asymmetry but remains pronounced for pycnocline-thickness asymmetry, so the tails in family T become stronger than those in family D. By D5 and T5, \(B/A\) has reached \(+10.67\%\) and \(-17.74\%\), respectively, corresponding to fundamental displacements of \(+2.135\) and \(-3.549\,\mathrm{mm}\) at the boundary. Thus, even at the same main-wave amplitude and the same numerical value of the asymmetry parameter, changing the density jumps or the pycnocline thicknesses can produce tails of different strengths and opposite polarities.

\begin{figure}[htbp]
\centering
\includegraphics[width=\linewidth]{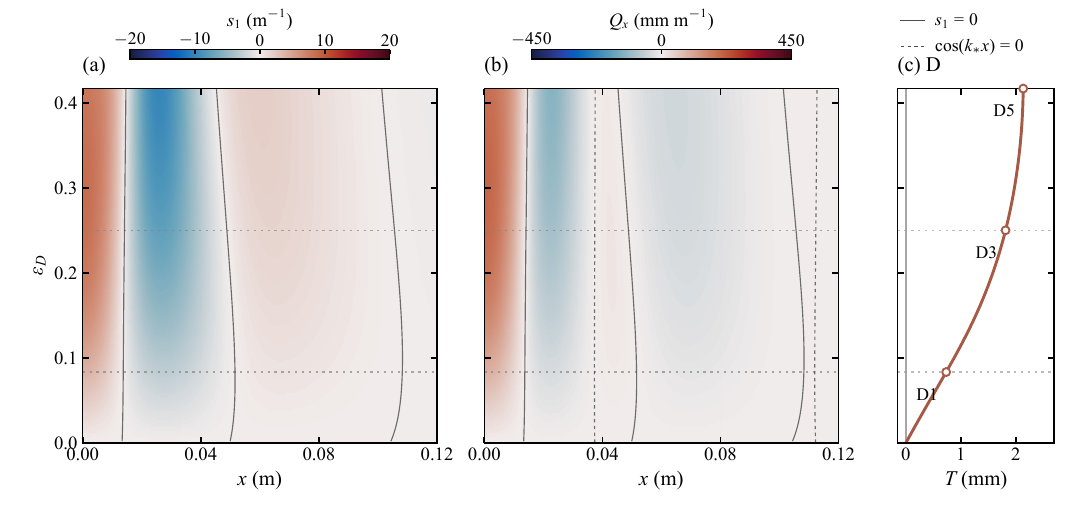}
\caption{Net source, contributions to the phase integral and tail response for density-jump asymmetry. (a) \(s_1(x,\epsilon_D)\). (b) \(Q_x(x,\epsilon_D)\). (c) Full mode-1 projection \(T\) at the right boundary. The three panels share a vertical parameter axis. Horizontal dotted lines and open circles mark D1, D3 and D5. Thin solid lines show \(s_1=0\), and thin dashed lines in (b) show \(\cos(k_*x)=0\). The color maps cover \(0\leq x\leq0.12\,\mathrm m\) and show the actual signed values, with \(Q_x\) in \(\mathrm{mm\,m^{-1}}\).}
\label{fig:15}
\end{figure}

To explain why the two families have opposite tail polarities at the right boundary and why the tails in family T become stronger than those in family D as asymmetry increases, we examine how stratification asymmetry changes the net excitation at each cross-section of the core and how these excitations reinforce or cancel one another according to the horizontal phase of the short wave of matching phase speed. For the density-jump asymmetry path, figure~\ref{fig:15} shows the net source \(s_1\), the contribution \(Q_x\) to the phase integral and the full boundary projection \(T\) for the steady solutions in order of increasing \(\epsilon_D\). Each row in figure~\ref{fig:15}(a,b) represents one steady solution and shows the source and its contribution in the near-core interval \(0\leq x\leq0.12\,\mathrm m\). The solid curves \(s_1=0\) mark where the net source changes sign after the upper and lower contributions are added. The dashed curves \(\cos(k_*x)=0\) mark where the horizontal phase weight changes sign. Together these zero contours delineate the regions of positive and negative contribution to \(Q(L)\).

In family D the net source is positive near the core center and negative in the adjacent region. Farther out, the net source is weaker and alternates in sign. From D1 to D5, the first zero of the source shifts outward from \(x=13.7\,\mathrm{mm}\) to \(14.6\,\mathrm{mm}\) and the second shifts inward from \(51.6\,\mathrm{mm}\) to \(45.3\,\mathrm{mm}\), narrowing the region of negative source between them (figure~\ref{fig:15}(a)). Figure~\ref{fig:15}(b) shows that intervals with net sources of the same sign can nevertheless make opposite contributions to the integral if the short wave has different phases there. Along this path, \(V_1\) increases from \(1.96\,\mathrm{mm}\) in D1 to \(4.93\,\mathrm{mm}\) in D3 and \(5.64\,\mathrm{mm}\) in D5. The total contribution available for horizontal superposition grows more slowly in the latter part of the path. The full boundary projection in figure~\ref{fig:15}(c) remains positive and its growth likewise slows, consistent with the variation of \(B/A\) in figure~\ref{fig:14}(a).

\begin{figure}[htbp]
\centering
\includegraphics[width=\linewidth]{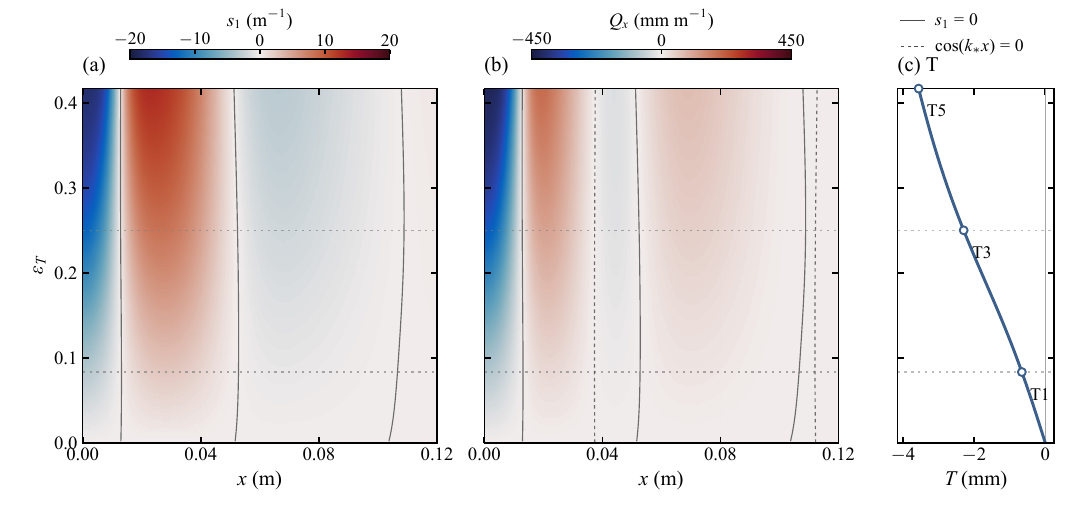}
\caption{Net source, contributions to the phase integral and tail response for pycnocline-thickness asymmetry. (a) \(s_1(x,\epsilon_T)\). (b) \(Q_x(x,\epsilon_T)\). (c) Full mode-1 projection \(T\) at the right boundary. The markers indicate T1, T3 and T5. The other symbols, the spatial window and the limits of both color scales are the same as in figure~\ref{fig:15}.}
\label{fig:16}
\end{figure}

For pycnocline-thickness asymmetry, both the negative source at the center and the positive source farther out in figure~\ref{fig:16}(a) strengthen as \(\epsilon_T\) increases. From T1 to T5, the first two zeros of the source move from \(13.1\) and \(52.8\,\mathrm{mm}\) to \(12.9\) and \(51.2\,\mathrm{mm}\), respectively. These shifts are small. The main change is the increase in source strength within these regions. In figure~\ref{fig:16}(b), weighting by the horizontal phase gives a negative contribution near the center and a positive contribution in the adjoining outer region. In family T, \(V_1\) increases from \(1.69\,\mathrm{mm}\) in T1 to \(6.63\,\mathrm{mm}\) in T3 and increases further to \(11.6\,\mathrm{mm}\) in T5. The full boundary projection in figure~\ref{fig:16}(c) remains negative and its magnitude continues to increase appreciably in the latter part of the path.

When the asymmetry parameter on each path reaches \(5/12\), summing the net excitations at different cross-sections according to the horizontal phase gives a negative phase integral \(Q(L)\) for D5 and a positive one for T5. The boundary phase factors are both close to \(-0.75\). The source integrals give an upward displacement of \(2.137\,\mathrm{mm}\) at the right boundary in D5 and a downward displacement of \(3.560\,\mathrm{mm}\) in T5, consistent with the directions and relative magnitudes of the fundamental displacements in figure~\ref{fig:14}(a). After partial cancellation between the upper and lower contributions at each cross-section, the total absolute contribution \(V_1\) available for horizontal superposition is \(5.64\,\mathrm{mm}\) in D5 and \(11.6\,\mathrm{mm}\) in T5. When the contributions from different cross-sections are then added according to the horizontal phase, D5 retains \(28.1\%\) of this total and T5 retains \(23.3\%\). The total available before horizontal cancellation is about twice as large in T5 as in D5. Thus, even though horizontal cancellation is more complete in T5, it leaves the larger-amplitude tail seen in figure~\ref{fig:14}(b).

Along the two paths examined here, the lower lobe weakens when the upper transition accounts for a larger share of the density jump, while the upper lobe weakens when the upper transition thickens and the lower one thins. In both cases the extremum of the weakening lobe moves toward the midpoint between the pycnocline centers. The opposite tail polarities of the two families at the common far boundary can be traced to the horizontal distribution of the net source \(s_1=s_U+s_L\) and to the phase-weighted contributions from these sources at different positions to the displacement at that boundary. The growth in tail amplitude also depends on how much of the local excitation remains to be summed over horizontal positions. This is why pycnocline-thickness asymmetry can give a stronger tail than density-jump asymmetry even when horizontal cancellation is more complete.

\subsection{Effect of pycnocline offset}\label{sec:4.2}

\begin{figure}[htbp]
\centering
\includegraphics[width=\linewidth]{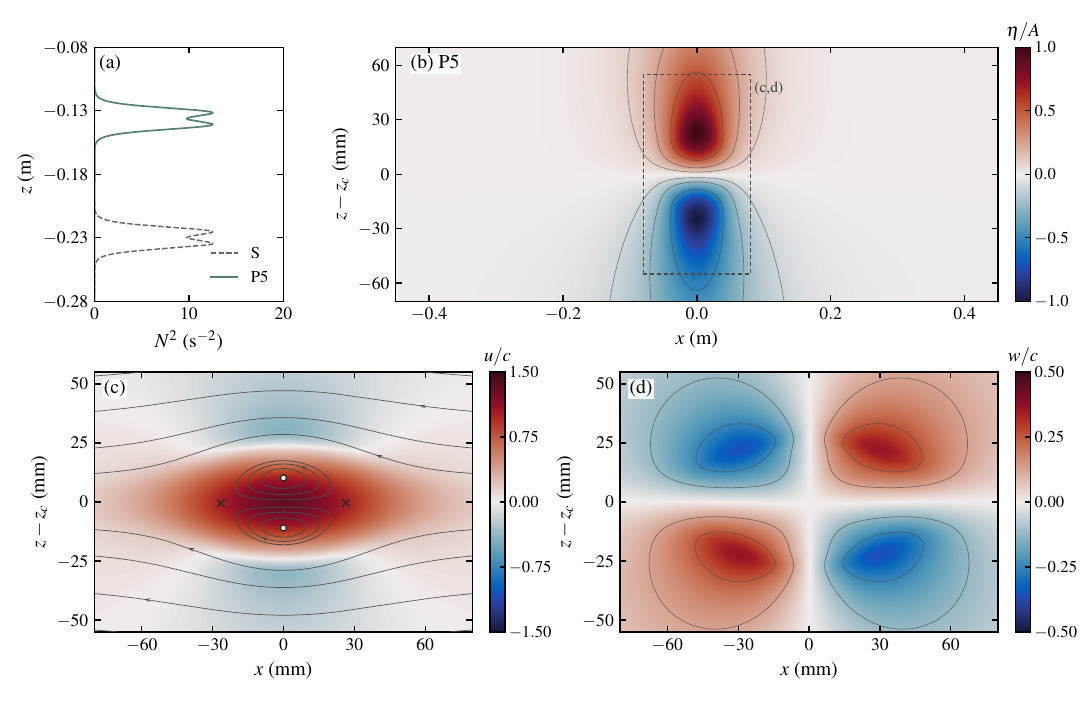}
\caption{Wave field in case P5 with pycnocline offset (\(\epsilon_P=5/12\)). (a) Squared background buoyancy frequency for P5 (solid teal line) and S (dashed gray line), plotted against actual height \(z\). (b) Isopycnal displacement \(\eta/A\). (c) Horizontal velocity \(u/c\), with streamlines and elliptic and hyperbolic stagnation points in the wave-moving frame. (d) Vertical velocity \(w/c\). In (b--d) the vertical coordinate is measured from the midpoint \(z_c=-0.13625\,\mathrm m\) between the pycnocline centers in P5. The windows, color scales, symbols and display scales are the same as in figure~\ref{fig:11}. Here \(d_1=d_2=5\,\mathrm{mm}\), \(\Delta\rho_1=\Delta\rho_2=12\,\mathrm{kg\,m^{-3}}\) and \(A=20\,\mathrm{mm}\).}
\label{fig:17}
\end{figure}

When the two pycnoclines shift upward together, the local background stratification in which the upper and lower lobes lie remains symmetric about the midpoint between the pycnocline centers. In family P the density jumps, thicknesses and separation of the two transitions remain fixed. Their midpoint shifts upward from mid-depth to \(z_c=-H/2+h\epsilon_P\), where \(h=0.225\,\mathrm m\). Figure~\ref{fig:17}(a) compares the symmetric reference S with P5, the case with the largest offset. In P5 the entire \(N^2\) profile has shifted upward by \(93.75\,\mathrm{mm}\), with the same peak values, peak separation and profile shape as in S.

With the pycnocline midpoint in P5 as the reference height, figure~\ref{fig:17}(b) shows that the upper and lower displacement lobes still have nearly equal amplitudes. Along this path the lower lobe retains the main-wave amplitude of \(20\,\mathrm{mm}\), while the upper lobe weakens slightly as the offset increases. Even in P5, where the offset is largest, the upper lobe has an amplitude of \(19.827\,\mathrm{mm}\), giving a lobe asymmetry of only \(\chi=-0.435\%\) (figure~\ref{fig:17}(b)). By \eqref{eq:4.1}, \(|\chi|\) is much smaller in P5 than in D5 and T5 at the same numerical value of the asymmetry parameter. The flow within the core also retains this correspondence between the upper and lower lobes. In figure~\ref{fig:17}(c), the larger horizontal velocities are concentrated between the lobes, and the closed streamlines around the upper and lower elliptic stagnation points have similar shapes. At a given horizontal position in figure~\ref{fig:17}(d), the vertical velocities in the two lobes have opposite signs and similar magnitudes. A periodic mode-1 tail is barely discernible on either side of the core in figure~\ref{fig:17}(b). The fundamental amplitude of the mode-1 tail in P5 is only about \(4\,\mu\mathrm{m}\), roughly 1/5000 of the main-wave amplitude.

\begin{figure}[htbp]
\centering
\includegraphics[width=\linewidth]{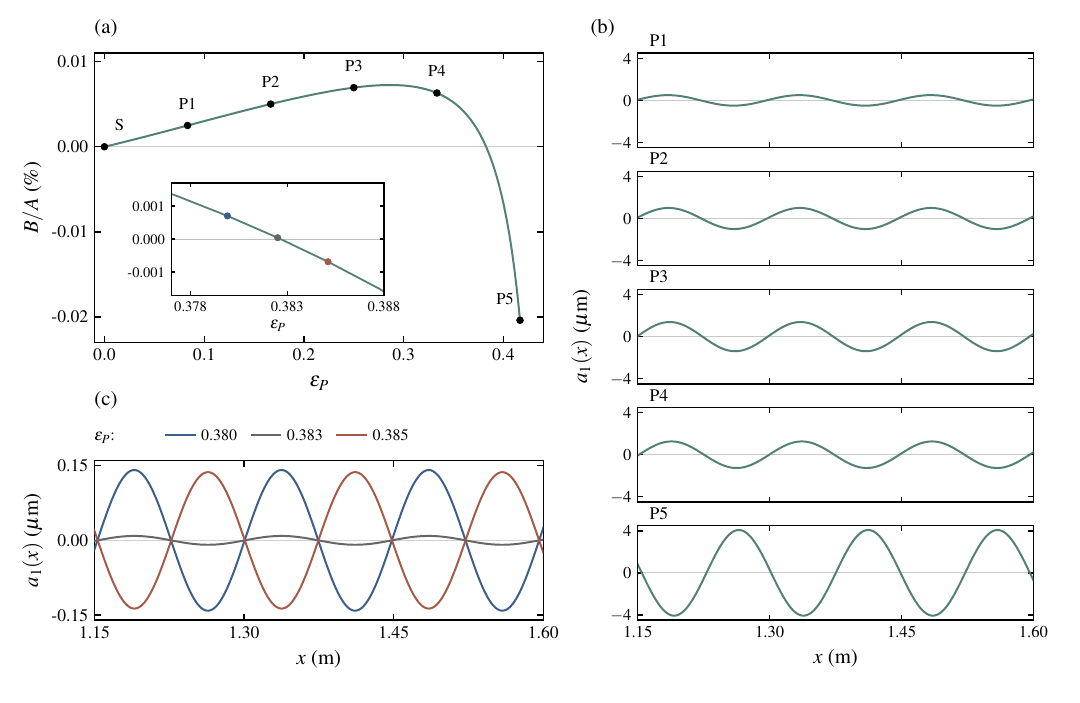}
\caption{Effect of pycnocline offset on the strength and polarity of the mode-1 tail (\(A=20\,\mathrm{mm}\)). (a) \(B/A\) as a function of \(\epsilon_P\). Black dots mark S and P1--P5. The inset enlarges the interval in which the sign changes. The three colored dots denote the cases shown in (c). (b) Mode-1 projections of the computed tails from P1 to P5, from top to bottom. All rows use the same displacement range in micrometers. (c) Projected tails near the change of sign. The blue and red lines correspond to \(\epsilon_P\approx0.380\) and \(0.385\), respectively, and the gray line to the weak-tail solution at \(\epsilon_P\approx0.383\). Panels (b,c) use the same horizontal interval, with an expanded vertical scale in (c). Thin gray lines mark zero displacement.}
\label{fig:18}
\end{figure}

Figure~\ref{fig:18}(a) shows the ratio of the fundamental displacement \(B\) at the common far boundary, calculated from \eqref{eq:4.2}, to the main-wave amplitude \(A\). Starting from S, \(B\) increases from zero and reaches about \(+1.45\,\mathrm{\mu m}\) at a sample point between P3 and P4. The tail amplitude then decreases, and the far-boundary displacement turns downward as the solution passes through a weak-tail region between P4 and P5. With a further increase in offset, the tail amplitude grows again. At P5, \(B=-4.08\,\mathrm{\mu m}\), corresponding to \(B/A=-0.0204\%\). Figure~\ref{fig:18}(b) shows the projected waveforms from P1 to P5. As the offset increases from P1 to P4, the crest positions shift progressively while the far-boundary polarity stays the same. By P5, the pattern of crests and troughs has reversed.

Figure~\ref{fig:18}(c) shows an enlarged view of the tails in three neighboring solutions near the reversal. On either side of the reversal, at \(\epsilon_P\approx0.380\) and \(0.385\), \(B\) is \(+0.141\) and \(-0.137\,\mathrm{\mu m}\), respectively. The two tails have similar amplitudes, and the crests of one coincide almost exactly with the troughs of the other. Between them lies the weak-tail solution at \(\epsilon_P\approx0.383\), which has the smallest tail amplitude among the original samples. Its projected displacement is small throughout the window, though weak periodic oscillations remain discernible, with \(A_1\simeq |B|\simeq0.00884\,\mathrm{\mu m}\) and a positive fundamental displacement at the far boundary. Both forward and reverse continuation reproduce the change of sign, indicating that the weak-tail state and the tails of opposite polarity on either side belong to the same continuous family of solutions.

\begin{figure}[htbp]
\centering
\includegraphics[width=\linewidth]{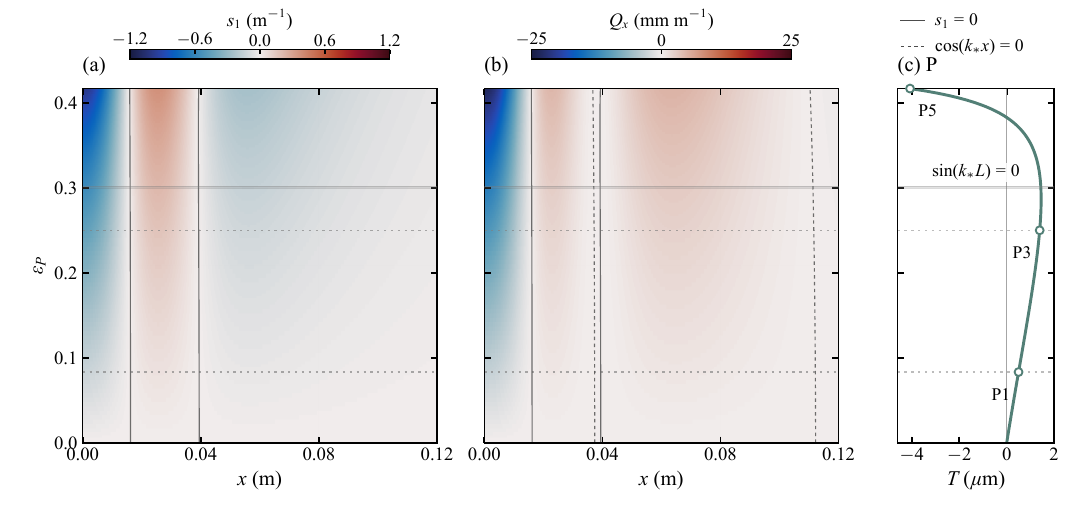}
\caption{Net source at each cross-section, contributions to the horizontal phase integral and tail displacement at the right boundary for pycnocline offset. (a) \(s_1(x,\epsilon_P)\). (b) \(Q_x(x,\epsilon_P)\). (c) Full mode-1 projection \(T\) at the right boundary, in \(\mathrm{\mu m}\). Horizontal dotted lines and open circles mark P1, P3 and P5. In (a,b), the spatial window and the markings for the zeros of the source and phase weight are the same as in figure~\ref{fig:15}. The color scales cover the ranges for family P. The narrow gray band marks the sampled interval \(\epsilon_P=0.299\)--\(0.302\) across which \(\sin(k_*L)\) changes sign.}
\label{fig:19}
\end{figure}

To understand why the tail weakens even as the difference between the upper and lower lobes grows, we examine how the contributions from different cross-sections combine along the horizontal direction. Figure~\ref{fig:19}(a) shows that as the pycnoclines shift upward, the negative source near the core center and the positive source just outside it remain at nearly the same positions. From P1 to P5 the first zero of the source shifts only from \(16.2\) to \(16.0\,\mathrm{mm}\) and the second from \(39.4\) to \(39.3\,\mathrm{mm}\). The main source regions near the core grow progressively stronger. After \(s_U\) and \(s_L\) are added at each cross-section, the total absolute contribution \(V_1\) available for horizontal superposition increases steadily from \(0.0705\) to \(0.486\,\mathrm{mm}\). Figure~\ref{fig:19}(b) shows the signed contribution \(Q_x=s_1\cos(k_*x)/k_*\) at each position. Both the net source \(s_1\) at each cross-section and the resonant wavenumber \(k_*\) change as the offset increases. Hence the magnitudes of the positive and negative contributions and the balance between them also change. On either side of the gray band in figure~\ref{fig:19} (\(\epsilon_P\approx0.299\) and \(0.302\)), \(Q(L)\) changes from \(-0.00400\) to \(+0.0106\,\mathrm{\mu m}\), and \(\sin(k_*L)\) changes from \(-0.00278\) to \(+0.00738\). Both numerator and denominator change sign between these sample points. Their ratio is positive at both sampled offsets, giving a right-boundary displacement \(T\) of about \(+1.44\,\mathrm{\mu m}\) in each solution. The tail reverses polarity at larger offsets (figure~\ref{fig:18}(c)). The boundary phase factor is positive for all three solutions shown in this reversal interval. In the weak-tail solution at \(\epsilon_P\approx0.383\), the positive and negative contributions from different horizontal positions nearly cancel. With a slightly larger offset the negative contributions outweigh the positive ones, and \(Q(L)\) changes from positive to negative, corresponding to the interchange of crests and troughs in figure~\ref{fig:18}(c).

Thus, even when the pycnocline midpoint lies well away from mid-depth, the upper and lower core lobes remain nearly equal in amplitude and approximately symmetric in shape. The accompanying mode-1 tail varies nonmonotonically as the pycnoclines shift upward. Its amplitude first increases and then decreases. Near the polarity reversal, the total absolute contribution from the cross-sections available for horizontal superposition is still increasing, but the positive and negative contributions from different positions cancel almost completely. Just before the reversal the positive contributions slightly outweigh the negative ones, leaving only a small upward isopycnal displacement at the right boundary. As the pycnoclines shift farther upward, the negative contributions prevail, the isopycnals at the right boundary are displaced downward, and the tail strengthens again.

\subsection{Tail suppression in asymmetric stratification}\label{sec:4.3}

We have seen that a mode-2 core can excite a short mode-1 wave of matching phase speed through nonlinear interactions. Excitations from different positions in the core reinforce or cancel one another according to the horizontal phase of the short wave, determining the strength of the tail and its polarity at a common far boundary. In Section~\ref{sec:4.2} the tail became very weak near the polarity reversal because these contributions almost completely canceled. If the stratification can be adjusted further so that the contributions cancel exactly, a finite-amplitude mode-2 core in asymmetric stratification may have no persistent mode-1 tail. To test this possibility, we seek tail-free solutions along two paths. First, we make small adjustments to the pycnocline position within the polarity reversal interval. Second, starting from P5, we keep the pycnocline position fixed and make small adjustments to the distribution of the total density jump between the upper and lower pycnoclines.

\subsubsection{Adjusting the pycnocline position}\label{sec:4.3.1}

\begin{figure}[htbp]
\centering
\includegraphics[width=\linewidth]{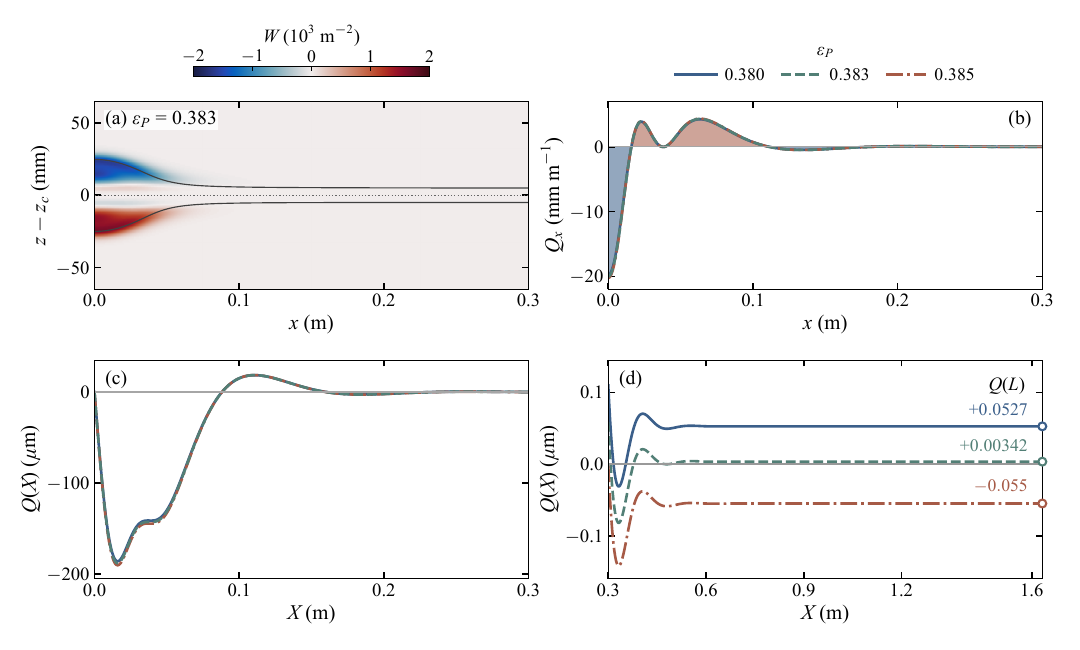}
\caption{Spatial cancellation near the reversal of tail polarity. (a) Mode-weighted source \(W\) in the weak-tail solution at \(\epsilon_P\approx0.383\). Solid lines show \(z-\eta=z_1,z_2\), and the dotted line marks the pycnocline midpoint. (b) Horizontal contributions \(Q_x=s_1\cos(k_*x)/k_*\) in three neighboring fields. Red and blue shading indicate the positive and negative contributions, respectively, for the weak-tail solution. (c) Cumulative integral \(Q(X)\) over \(0\leq X\leq0.3\,\mathrm m\). (d) Finer-scale variation of the same integral over \(0.3\,\mathrm m\leq X\leq L_0\). Open circles and labels give the values \(Q(L_0)\) accumulated over the entire half-domain, where \(L_0\) is the length of the original computational half-domain. Solid blue, dashed teal and dash-dotted brick-red lines correspond to \(\epsilon_P\approx0.380\), \(0.383\) and \(0.385\), respectively. Each field uses its own mode of matching phase speed and the corresponding wavenumber. Panels (c,d) use the same units but different vertical axis ranges.}
\label{fig:20}
\end{figure}

In figure~\ref{fig:18}(c), the tail has a crest at the right boundary for \(\epsilon_P\approx0.380\). The weak-tail solution at \(\epsilon_P\approx0.383\) has only a small upward displacement there. By the time the offset reaches approximately \(0.385\), the right boundary is at a trough. To explain this reversal in polarity, we compare the contributions from different horizontal positions to the phase integral for these three solutions (figure~\ref{fig:20}). In the weak-tail solution, the negative source in the upper lobe and the positive source in the lower lobe remain concentrated near the deformed isopycnals in the core and weaken rapidly farther out (figure~\ref{fig:20}(a)). The horizontal contributions \(Q_x\) in the three fields are also very similar. They are negative near the center and positive over a broader interval farther out, with weaker contributions of alternating sign beyond that interval (figure~\ref{fig:20}(b)). From \eqref{eq:3.18}, the total absolute contributions \(V_1\) available for horizontal superposition after \(s_U\) and \(s_L\) are added are \(0.415\), \(0.420\) and \(0.424\,\mathrm{mm}\), respectively. This total continues to increase slightly as the tail passes through its weakest sampled state.

In figure~\ref{fig:20}(c) the cumulative curves \(Q(X)\) for the three solutions nearly coincide. In the weak-tail solution at \(\epsilon_P\approx0.383\), the negative contribution near the core center brings \(Q(X)\) down to about \(-188\,\mu\mathrm m\) at \(X\approx0.016\,\mathrm m\). The positive contributions farther out then bring the curve back across zero to about \(+18.6\,\mu\mathrm m\). At \(X=0.3\,\mathrm m\), cancellation between intervals leaves only \(+0.0581\,\mu\mathrm m\). Figure~\ref{fig:20}(d) shows the subsequent variation on an expanded vertical scale. Between \(0.3\,\mathrm m\) and the right boundary the intervals contribute a further \(-0.0547\,\mu\mathrm m\) in total, almost canceling the earlier balance. The resulting \(Q(L_0)\) is only \(+0.00342\,\mu\mathrm m\), or \(0.000816\%\) of \(V_1\) for this solution. In the solution at \(\epsilon_P\approx0.380\), the positive contributions prevail and the endpoint value is \(+0.0527\,\mu\mathrm m\). At \(\epsilon_P\approx0.385\), the negative contributions prevail and the endpoint value becomes \(-0.0550\,\mu\mathrm m\). All three solutions have positive boundary phase factors \(\sin(k_*L_0)\). Thus the change in sign of the phase integral \(Q(L_0)\) from positive to negative in figure~\ref{fig:20}(d) corresponds to the change from a crest to a trough at the right boundary in figure~\ref{fig:18}(c).

\begin{figure}[htbp]
\centering
\includegraphics[width=\linewidth]{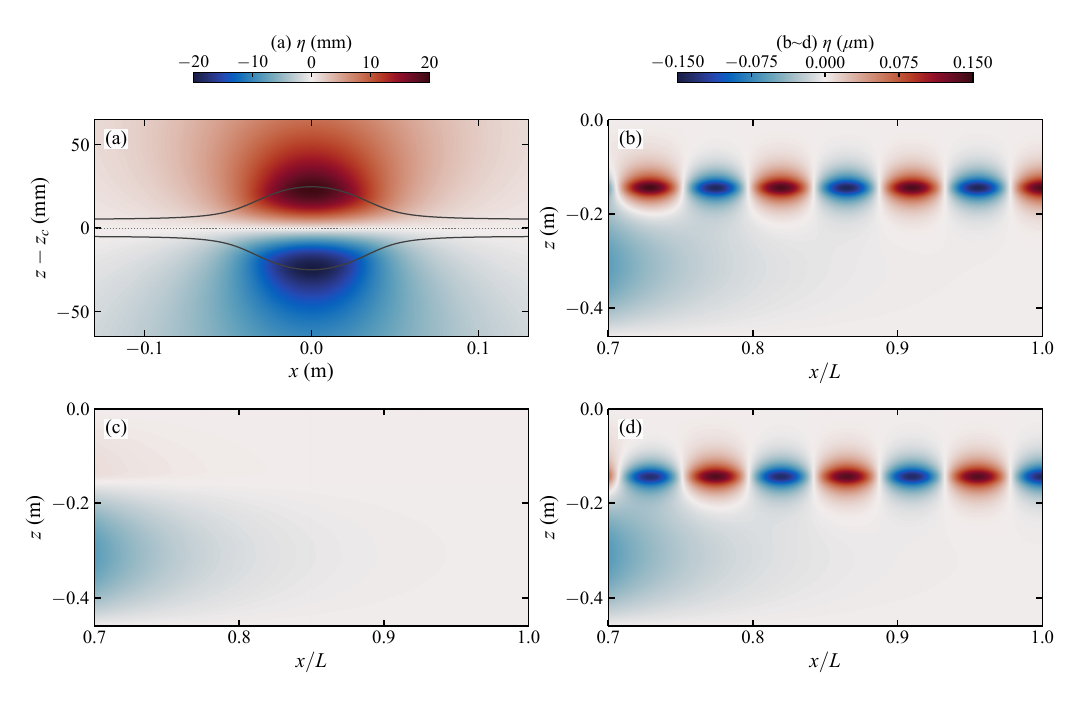}
\caption{Core of the tail-free solution and full tail fields across the polarity reversal. (a) Displacement \(\eta\) in millimeters near the core at \(\epsilon_P\approx0.38267\). Solid lines show selected isopycnals, and the dotted line marks the pycnocline midpoint. The field at negative \(x\) is shown by even reflection of the half-domain solution. (b) Full tail field before the reversal at \(\epsilon_P\approx0.380\). (c) Full tail field for the solution in (a). (d) Full tail field after the reversal at \(\epsilon_P\approx0.385\). Panels (b--d) cover the same window \(0.7\leq x/L_0\leq1\) and the full water depth, with a common color scale of \(\pm0.15\,\mu\mathrm m\). The fields include all vertical components of the displacement. The color scale in (a) is \(\pm20\,\mathrm{mm}\).}
\label{fig:21}
\end{figure}

With the main-wave amplitude fixed at \(A=20\,\mathrm{mm}\), we increase the offset further from the weak-tail solution labeled \(0.383\) in figure~\ref{fig:20} (\(\epsilon_P\approx0.38251\)). At \(\epsilon_P\approx0.38267\), the mode-1 displacement at the right boundary is \(T=a_1(L_0)=0\). To determine whether a persistent mode-1 tail is still present, we compare the far field of this solution with the far fields on either side of the reversal (figure~\ref{fig:21}).

This solution retains a finite-amplitude, two-lobed core, with the isopycnals bending outward in both the upper and lower lobes (figure~\ref{fig:21}(a)). Over the same far-field window and with the same displacement color scale, the solution before the reversal shows periodic bands of displacement alternating in sign along the horizontal direction (figure~\ref{fig:21}(b)). After the reversal the bands reappear in the opposite order (figure~\ref{fig:21}(d)). At \(\epsilon_P\approx0.38267\), the periodic bands disappear, leaving only a broad, slowly varying displacement that weakens with distance from the core (figure~\ref{fig:21}(c)).

To test whether the displacement in figure~\ref{fig:21}(c) that weakens toward the far boundary comes mainly from the mode-2 core, we first separate the mode-1 component from the full displacement field and denote the remainder by \(\eta_\perp\),

\begin{equation}
\eta(x,z)=\phi_1(z)a_1(x)+\eta_\perp(x,z),\qquad
\int_{-H}^{0}\phi_1(z)\eta_\perp(x,z)\,\mathrm dz=0.
\label{eq:4.3}
\end{equation}

For the background stratification \(N^2(z)\) and wave speed \(c\) of this solution, define the vertical operator \(\mathscr L_c=\partial_{zz}+N^2(z)/c^2\). With zero displacement at the upper and lower boundaries, its first eigenfunction \(\phi_1(z)\) is the mode-1 eigenfunction in \eqref{eq:3.1} for the short wave whose phase speed matches the core speed. The second eigenfunction \(\phi_2(z)\) changes sign once in the interior of the fluid and gives the vertical displacement structure of the mode-2 component. The two eigenfunctions satisfy

\begin{equation}
\mathscr L_c\phi_1=k_*^2\phi_1,\qquad
\mathscr L_c\phi_2=-\kappa_2^2\phi_2,\qquad
\phi_j(-H)=\phi_j(0)=0,\quad j=1,2,
\label{eq:4.4}
\end{equation}

where \(\kappa_2>0\) and both eigenfunctions are normalized by \(\max_z|\phi_j|=1\). To extract the second-mode component of the remaining displacement, we multiply \eqref{eq:3.2} by \(\phi_2\) and integrate over depth. The vertical boundary conditions eliminate the boundary terms from integration by parts, giving

\begin{equation}
\begin{aligned}
I_2&=\int_{-H}^{0}\phi_2^2\,\mathrm dz,\\
a_2(x)&=\frac{1}{I_2}\int_{-H}^{0}\phi_2(z)\eta(x,z)\,\mathrm dz,\qquad
s_2(x)=\frac{1}{I_2}\int_{-H}^{0}\phi_2(z)S(x,z)\,\mathrm dz,\\
a_2''-\kappa_2^2a_2&=s_2.
\end{aligned}
\label{eq:4.5}
\end{equation}

The homogeneous solutions of \eqref{eq:3.5} oscillate horizontally with wavenumber \(k_*\), whereas those of \eqref{eq:4.5} vary exponentially with horizontal position. In the region of small displacements far from the core, the nonlinear source in \eqref{eq:3.2} can be expanded as

\[
S(x,z)=\frac{(N^2)'(z)}{c^2}\eta^2+O(\eta^3).
\]

When the projected source \(s_2(x)\) is negligible in the fitting window, \(a_2(x)\) approximately satisfies the homogeneous form of \eqref{eq:4.5}. With the zero-slope condition \(a_2'(L_0)=0\) at the right boundary, this gives

\begin{equation}
a_2(x)\simeq a_2(L_0)\cosh\!\left[\kappa_2(L_0-x)\right].
\label{eq:4.6}
\end{equation}

In the fitting window \(0.7L_0\leq x\leq L_0\) shown in figure~\ref{fig:21}(c), we use \(\phi_2(z)a_2(x)\) to reconstruct the residual field \(\eta_\perp\) in \eqref{eq:4.3}. The relative \(L_2\) difference between the two fields over the full depth is only \(0.00166\%\). Thus the vertical structure of the residual field is predominantly mode-2, with opposite isopycnal displacements on either side of the node. The mode-2 eigenvalue in \eqref{eq:4.4} gives \(\kappa_2=10.3\,\mathrm{m^{-1}}\), corresponding to a horizontal decay scale \(\kappa_2^{-1}=0.0971\,\mathrm m\). At positions sufficiently far from the right boundary, \(|a_2(x)|\) decreases with distance from the core approximately as \(\exp(-\kappa_2x)\), as given by \eqref{eq:4.6}. The profile gradually flattens as it approaches the right boundary. Holding this decay rate fixed and fitting only the coefficient of the \(\cosh\) term gives a curve that agrees with \(a_2(x)\) extracted from the numerical field, with a relative \(L_2\) difference of \(4.51\times10^{-9}\) (see table~\ref{tab:B1} in Appendix~\ref{sec:B}).

The broad displacement in figure~\ref{fig:21}(c) that fades to the right from the side nearer the core therefore comes mainly from the spatially decaying outer part of the mode-2 core. Harmonic fits to \(a_1(x)\) in the fitting window give fundamental amplitudes \(A_1\) of order \(10^{-15}\)--\(10^{-14}\,\mathrm m\) for the different grids and domain lengths (table~\ref{tab:B1}). These results show that, within the numerical accuracy of the tests, the persistent oscillatory mode-1 tail has disappeared from the far field of this solution.

\subsubsection{Adjusting the density jumps at fixed pycnocline offset}\label{sec:4.3.2}

Section~\ref{sec:4.1} showed that redistributing the density jump between the upper and lower pycnoclines also changes how each cross-section contributes to the excitation of the short wave of matching phase speed. To test whether this adjustment alone can yield a tail-free solution, we start from P5, which has the largest tail amplitude along the offset path in Section~\ref{sec:4.2}. We fix the pycnocline offset at \(\epsilon_P=5/12\), so the ratio of the distances from the upper and lower boundaries to their respective pycnocline centers remains \(h_{\mathrm U}:h_{\mathrm L}=7:17\). The water depth \(H=0.460\,\mathrm m\), the thickness parameters \(d_1=d_2=5\,\mathrm{mm}\) of the two transitions (\(\epsilon_T=0\)) and the main-wave amplitude \(A=20\,\mathrm{mm}\) also remain fixed. Equation \eqref{eq:2.3} gives the adjusted density jumps as

\[
\Delta\rho_1=12(1+\epsilon_D)\,\mathrm{kg\,m^{-3}},\qquad
\Delta\rho_2=12(1-\epsilon_D)\,\mathrm{kg\,m^{-3}}.
\]

The total nominal density jump remains \(24\,\mathrm{kg\,m^{-3}}\). For \(\epsilon_D>0\), the upper transition accounts for a larger share of the density jump and the lower transition for a correspondingly smaller share. This allows us to vary the distribution of the density gradient between the two transitions while keeping the pycnoclines at their P5 positions relative to the upper and lower boundaries.

The projected displacement at the far boundary in P5 is \(T=-4.08\,\mu\mathrm m\). Starting from P5, we set \(\epsilon_D=-10^{-4}\) and \(+10^{-4}\) in turn. The full solutions give \(T=-7.20\) and \(-0.901\,\mu\mathrm m\), respectively. Increasing the upper density jump weakens the initially negative tail displacement. The central difference between these two neighboring solutions gives a slope of \((\partial T/\partial\epsilon_D)_{\mathrm{P5}}\approx3.15\times10^{-2}\,\mathrm m\). We use this slope to estimate the density parameter at which the boundary displacement crosses zero,

\[
\epsilon_{D,\mathrm{lin}}
=-\frac{T(0)}{(\partial T/\partial\epsilon_D)_{\mathrm{P5}}}
\approx1.29\times10^{-4}.
\]

In the full nonlinear solution, the displacement \(T\) at the right boundary crosses zero at \(\epsilon_{D,\star}\approx1.28\times10^{-4}\), close to the linear estimate. At this parameter value the fundamental amplitude \(A_1\) of the mode-1 displacement in the fitting window is only of order \(10^{-15}\)--\(10^{-13}\,\mathrm m\) (see table~\ref{tab:B1} for fits on different grids and in domains of different lengths). Within the numerical accuracy of these tests, the persistent mode-1 tail seen in P5 has disappeared at this adjusted density jump. We denote the resulting tail-free solution by \(P5+D_\star\).

\begin{figure}[htbp]
\centering
\includegraphics[width=\linewidth]{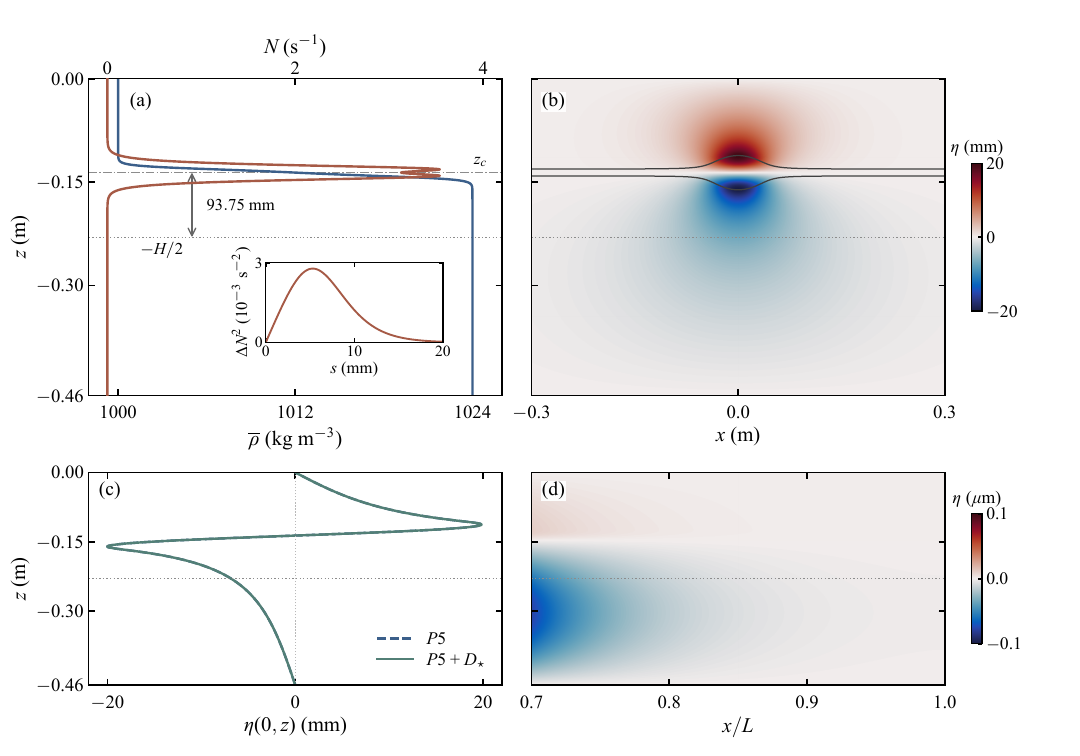}
\caption{Stratification, wave core and decaying residual field of the tail-free solution at the P5 offset. (a) Background density \(\overline\rho\) (blue, lower horizontal axis) and buoyancy frequency \(N\) (red, upper horizontal axis). The dash-dotted line marks the pycnocline midpoint \(z_c\). The inset shows \(\Delta N^2(s)=N^2(z_c+s)-N^2(z_c-s)\). (b) Full displacement field in the core. Solid lines show the isopycnals \(z-\eta=z_1,z_2\). The field at negative \(x\) is shown by even reflection of the half-domain solution. (c) Displacement profiles at the core center for P5 (dashed blue line) and \(P5+D_\star\) (solid teal line). (d) Full tail field for \(P5+D_\star\). Panels (a,b,d) correspond to \(\epsilon_D=\epsilon_{D,\star}\approx1.28\times10^{-4}\). The four main panels span the full depth, and gray dotted lines mark \(z=-H/2\). The color scales are \(\pm20\,\mathrm{mm}\) in (b) and \(\pm0.1\,\mu\mathrm m\) in (d). Panel (b) has equal horizontal and vertical scales.}
\label{fig:22}
\end{figure}

Figure~\ref{fig:22}(a) shows the background density and buoyancy frequency over the actual water depth to illustrate how small a change in density this adjustment requires. In the tail-free solution the pycnocline midpoint is still at \(z_c=(z_1+z_2)/2=-0.13625\,\mathrm m\), which is \(93.75\,\mathrm{mm}\) above mid-depth, yet the density jumps across the upper and lower transitions differ by only \(3.07\times10^{-3}\,\mathrm{kg\,m^{-3}}\). To resolve this small internal asymmetry in a profile with such a large offset, we take points a distance \(s\) above and below the pycnocline midpoint and define the difference in squared buoyancy frequency between them as

\[
\Delta N^2(s)=N^2(z_c+s)-N^2(z_c-s),\qquad s\geq0.
\]

Near the pycnoclines, \(\Delta N^2\) in the inset of figure~\ref{fig:22}(a) is positive, with a maximum of about \(2.78\times10^{-3}\,\mathrm{s^{-2}}\). Thus the upper density gradient is only slightly stronger than at the corresponding position below the midpoint. In figure~\ref{fig:22}(b) the two-lobed core of the tail-free solution remains close to the displaced pycnoclines, and the isopycnals bend outward in the upper and lower lobes. Figure~\ref{fig:22}(c) superimposes the displacement profiles at the core center for the tail-free solution and P5. The two curves nearly coincide, and the peak displacement magnitudes of the upper and lower lobes in the tail-free solution are about \(19.8\) and \(20.0\,\mathrm{mm}\), respectively. Thus, when the small adjustment in density jumps eliminates the persistent tail, the position of the core and its nearly symmetric two-lobed shape are largely preserved.

Figure~\ref{fig:22}(d) uses a smaller displacement range to show the displacement that remains far from the core in the tail-free solution. Moving the start of the fitting window from \(0.7L_0\) to \(0.9L_0\) reduces the maximum absolute displacement over the full depth within the window from \(0.0774\) to \(0.00302\,\mu\mathrm m\). Fitting the \(\cosh\) profile in \eqref{eq:4.6} to the mode-2 coefficient \(a_2(x)\) of this solution gives a relative \(L_2\) difference of \(5.47\times10^{-9}\). After this mode is removed from the orthogonal residual field \(\eta_\perp\), the \(L_2\) norm of the remainder is only \(0.00166\%\) of the original norm of \(\eta_\perp\). Here \(\kappa_2\approx10.0\,\mathrm{m^{-1}}\), corresponding to a decay scale of about \(99.5\,\mathrm{mm}\). Thus the displacement that remains visible in figure~\ref{fig:22}(d) also comes mainly from the spatially decaying outer part of the mode-2 core.

\begin{figure}[htbp]
\centering
\includegraphics[width=\linewidth]{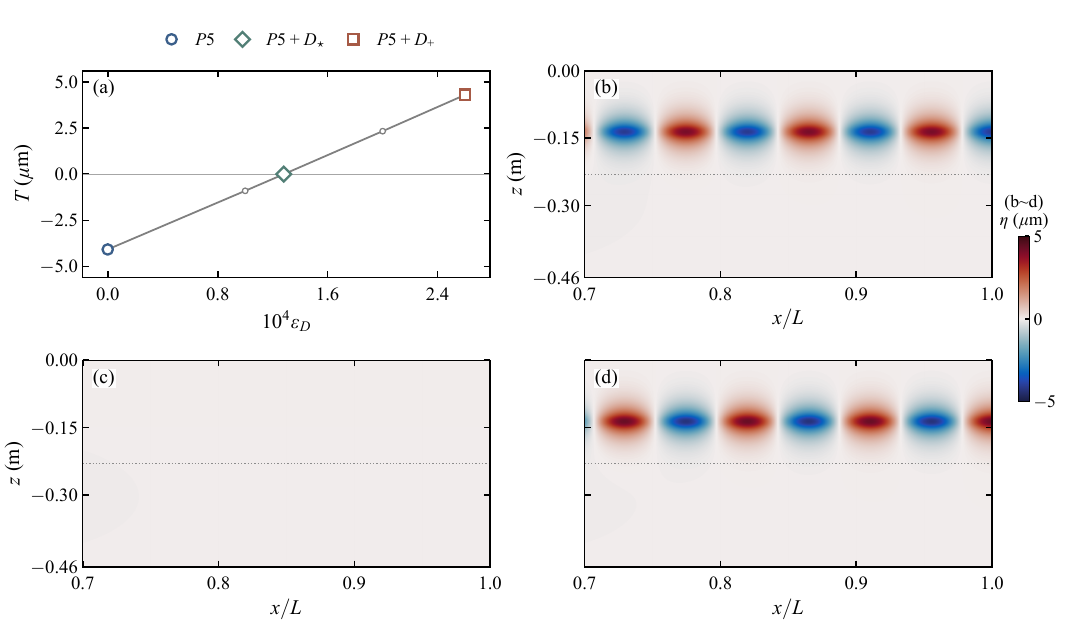}
\caption{Response to changes in the density-jump parameter and reversal of the tail at fixed pycnocline offset. (a) Full mode-1 projection \(T=a_1(L_0)\) at the right boundary as a function of \(\epsilon_D\). The line connects the computed solutions. The circle, diamond and square denote P5, \(P5+D_\star\) and \(P5+D_+\), respectively. (b--d) Full tail fields of the three solutions, respectively, over \(0.7\leq x/L_0\leq1\). The density parameters are 0, approximately \(1.28\times10^{-4}\) and \(2.60\times10^{-4}\), respectively. All three panels use the \(\pm5\,\mu\mathrm m\) color scale on the right. All fields have \(\epsilon_P=5/12\), \(\epsilon_T=0\) and \(A=20\,\mathrm{mm}\). Gray dotted lines mark mid-depth.}
\label{fig:23}
\end{figure}

Increasing the density parameter further to \(\epsilon_D=2.60\times10^{-4}\) gives a solution \(P5+D_+\) with a tail of reversed polarity. Its mode-1 tail amplitude is \(4.30\,\mu\mathrm m\), close to the \(4.08\,\mu\mathrm m\) in P5. Figure~\ref{fig:23}(a) shows that over the small interval examined, \(T\) increases approximately linearly with \(\epsilon_D\), changing from negative to positive as the parameter passes through its value for \(P5+D_\star\). Figure~\ref{fig:23}(b--d) shows the full far fields of the three solutions on the same color scale. The tail of alternating positive and negative displacements in P5 disappears at \(P5+D_\star\) and reappears with the opposite polarity at \(P5+D_+\). Thus, with the pycnocline position fixed, transferring only a small share of the density jump from the lower to the upper transition first weakens the P5 tail, then gives a tail-free state, beyond which the tail grows with the opposite polarity.

In P5, the negative contributions slightly outweigh the positive ones when the excitation of the short wave at each cross-section is weighted by the horizontal phase of the wave and summed. Over the whole half-domain, the positive and negative totals each have a magnitude of about \(240\,\mu\mathrm m\), leaving only \(Q(L_0)=-2.35\,\mu\mathrm m\) after cancellation. When the share of the density jump across the upper pycnocline increases slightly, both totals decrease in magnitude, with the larger decrease in the negative contribution. By \(P5+D_\star\), the total absolute contribution \(V_1\) available for horizontal superposition is only about \(1\%\) smaller than in P5 (see \eqref{eq:3.18}), yet the positive and negative contributions cancel within numerical accuracy. With a further increase in \(\epsilon_D\), the positive contributions prevail in \(P5+D_+\). The boundary phase factor \(\sin(k_*L_0)\) is positive for all three solutions. Thus, by \eqref{eq:3.15}, as the phase integral \(Q(L_0)\) changes from negative to positive, so does the right-boundary displacement \(T\) shown in figure~\ref{fig:23}(a).

By adjusting different stratification parameters, we have obtained two tail-free solutions in asymmetric stratification. The modal decomposition of these solutions shows that the displacement still discernible in the fitting window comes mainly from the spatially decaying outer part of the mode-2 core. In the symmetric solution S, the contributions from the upper and lower lobes cancel within each cross-section. In the two asymmetric solutions, the stratification still admits a short mode-1 wave whose phase speed matches the speed of the core, and cross-sections near the core still provide net excitation of this wave. When these net excitations are combined according to the horizontal phase of the short wave, the positive and negative contributions from different positions cancel exactly, so a persistent oscillatory mode-1 tail is no longer present in the far field.

\FloatBarrier

\section{Discussion}\label{sec:5}

Previous studies have shown that a mode-2 core can be accompanied by an oscillatory tail of mode-1 waves whose phase speed matches the speed of the core. In some asymmetric stratifications, the persistent tail can disappear even when the stratification admits such short waves. By tracing the contributions of different parts of the core to the excitation of these short waves, we have explained how the tail forms and how cancellation among these contributions can cause it to disappear. Here we compare these findings with previous work and summarize the contributions and limitations of the present study.

\subsection{Mechanisms of tail formation and suppression}\label{sec:5.1}

Akylas and Grimshaw \citeyearpar{Akylas1992OscillatoryTails} noted that in the small-amplitude, long-wave limit, short mode-1 waves whose phase speed matches the speed of the mode-2 core can form a persistent oscillatory tail. In this limit the tail amplitude is exponentially small in the amplitude parameter of the main wave. For a finite-amplitude core in continuous stratification, we trace the far-field mode-1 displacement to contributions from different parts of the core. At a given cross-section, the nonlinear contributions of the upper and lower lobes to the excitation of the short wave can cancel partially or completely. Even if two cross-sections produce net excitation of the same sign, their contributions to the displacement at a common far boundary have opposite signs if their horizontal separation is half the wavelength of the short wave. If the phase-weighted contributions from the individual cross-sections sum to a nonzero value under the given endpoint conditions, a mode-1 tail whose phase speed matches the core speed can form in the far field.

In symmetric stratification, previous studies have obtained fully nonlinear solutions for mode-2 ISWs without tails \citep{Tung1982LongMode2, Zhang2027Mode2DJL}. For asymmetric stratification, studies using three-layer models \citep{Barros2020StronglyNonlinear, Doak2022Mode2DJL} and studies of continuous stratification \citep{Doak2026ContinuousStratificationsPreprint} have shown that, at particular parameter values, the periodic tail can disappear from the far field even though the speed of the mode-2 core remains within the range of linear mode-1 phase speeds. These studies provide evidence for the existence of tail-free solutions in asymmetric stratification. Those studies did not identify the mechanism responsible for the disappearance of the tail in symmetric stratification or in certain asymmetric cases. The mechanism of tail formation described in Section~\ref{sec:3} also explains how the tail disappears in both cases. In the symmetric solution, the contributions of the upper and lower lobes to the excitation of the short wave of matching phase speed cancel exactly within each cross-section. In the asymmetric tail-free solutions, cross-sections near the core still produce net excitation of the short wave. When these contributions are added according to the horizontal phase of the short wave, the positive and negative contributions from different positions cancel exactly, so the far field no longer contains a persistent mode-1 tail.

\subsection{Motion of wave packets in the tail relative to the core}\label{sec:5.2}

Olsthoorn et al. \citeyearpar{OlsthoornBaglaenkoStastna2013Mode2Asymmetry} noted that mode-1 tail waves have a phase speed equal to the propagation speed of the mode-2 core and a group velocity lower than that speed. The crests of the tail can therefore travel with the core, while the envelope of a small-amplitude wave packet moves backward relative to the core. The packet can thus carry energy into the region behind the core. In the small-amplitude, long-wave limit, Akylas and Grimshaw \citeyearpar{Akylas1992OscillatoryTails} noted that the energy fluxes at the two ends of a symmetric steady tail are in the same direction. They anticipated that a main wave arising from a localized initial disturbance could radiate small-amplitude short waves behind it and decay slowly as it loses energy.

Here we consider a nonrotating Boussinesq fluid with stable, continuous stratification and no background flow. Under these conditions we can show from the linear far-field modal equation that a small-amplitude tail wave packet propagates in the same direction as the core, with a group velocity lower than the core speed. Let the core propagate to the right at speed \(c>0\), and let \(c_p(k)\) be the phase speed of a short mode-1 wave of horizontal wavenumber \(k\). Consider a small-amplitude wave packet with a narrow spectrum centered on the resonant wavenumber \(k_*>0\). From the definition of group velocity, \(c_g=\mathrm d(kc_p)/\mathrm dk\), and the phase-speed matching condition \(c_p(k_*)=c\), the velocity of the packet relative to the core is \(c_g-c=k_*c_p'(k_*)\). To obtain the slope of the phase-speed curve at this point, we hold the background stratification \(N^2(z)\) fixed and write \eqref{eq:3.1} in terms of the horizontal wavenumber \(k\) as

\begin{equation}
(-\partial_{zz}+k^2)\phi=\lambda(k)N^2(z)\phi,
\qquad \lambda(k)=c_p(k)^{-2},
\qquad \phi(-H)=\phi(0)=0.
\label{eq:5.1}
\end{equation}

Here \(\phi(z;k)\) is the vertical mode-1 eigenfunction for the positive phase speed \(c_p(k)\). With the normalization in \eqref{eq:3.1}, \(\phi(z;k_*)=\phi_1(z)\) at the point of phase-speed matching. Define \(I_0=\int_{-H}^{0}\phi^2\,\mathrm dz\), \(I_z=\int_{-H}^{0}\phi_z^2\,\mathrm dz\) and \(I_N=\int_{-H}^{0}N^2\phi^2\,\mathrm dz\). These are the depth integrals of the squared eigenfunction, its squared vertical gradient and the squared eigenfunction weighted by \(N^2\), respectively. All three depend on \(k\). At the point of phase-speed matching, \(I_0\) is the modal norm in \eqref{eq:2.15}. Multiplying \eqref{eq:5.1} by \(\phi\) and integrating over depth, we integrate the vertical derivative term by parts and apply the upper and lower boundary conditions to obtain

\begin{equation}
I_z+k^2I_0=\lambda I_N.
\label{eq:5.2}
\end{equation}

We differentiate \eqref{eq:5.1} with respect to \(k\) along the same branch of simple eigenvalues, multiply the resulting equation by \(\phi\) and integrate over depth. The vertical operator is self-adjoint under the stated boundary conditions, so the integrals involving \(\partial_k\phi\) on the two sides cancel, leaving \(2kI_0=\lambda'I_N\). Since \(\lambda=c_p^{-2}\), we obtain

\begin{equation}
\lambda'(k)=\frac{2kI_0}{I_N},
\qquad
c_p'(k)=-c_p^3\frac{kI_0}{I_N}<0
\quad(k>0).
\label{eq:5.3}
\end{equation}

Thus the phase speed decreases with increasing horizontal wavenumber along this modal branch. Substituting \eqref{eq:5.2} and \eqref{eq:5.3} into \(c_g=c_p+kc_p'\) gives, at the point of phase-speed matching \(k=k_*\),

\begin{equation}
c_g=c\frac{I_z}{I_z+k_*^2I_0},
\qquad
c_g-c=-c\frac{k_*^2I_0}{I_z+k_*^2I_0}<0
\quad(c>0,\ k_*>0).
\label{eq:5.4}
\end{equation}

For a nonzero mode, \(I_0>0\) and \(I_z>0\), so \(0<c_g<c\). In the fixed frame, both the packet and the core travel to the right, but the packet moves more slowly. For D1, substituting the mode at the resonant wavenumber into \eqref{eq:5.4} gives \(c_g/c=0.371\). If there is one such packet ahead of the core and another behind it, the core gradually gains on the packet ahead and draws away from the one behind.

The DJL solutions obtained here retain their shape in the wave-moving frame. The imposed even symmetry in the horizontal coordinate relates the tails ahead of and behind the core. In such a two-sided wave field, a packet behind the core can carry energy away from it, while a packet ahead can carry energy toward it. The shape of the steady tail and the packet velocity relative to the core are insufficient to determine the net energy loss of a freely propagating core. Time-dependent simulations are needed to track the evolution of the tail envelope, the energy flux and the core amplitude, to determine whether the mode-2 core continually radiates energy behind it and to assess the stability of the mode-2 wave during propagation.

\FloatBarrier

\section{Conclusions}\label{sec:6}

We have developed a complete method for computing fully nonlinear steady wave fields of mode-2 ISWs in asymmetric continuous stratification. Using this method, we examined the effects of pycnocline offset, density-jump asymmetry and pycnocline-thickness asymmetry on the core and its tail, and analyzed the mechanisms governing the formation and suppression of a mode-1 tail whose phase speed matches the core speed. Our main conclusions are as follows.

\begin{enumerate}
\item Combining preconditioned Newton--Krylov iteration with continuation in the stratification parameters yields full numerical solutions of the Dubreil-Jacotin-Long equation for mode-2 ISWs. Within a single finite domain, the method can determine the wave speed, the finite-amplitude core and any accompanying mode-1 tail self-consistently.

\item Through nonlinear interactions, a mode-2 core can excite short mode-1 waves whose phase speed matches the core speed. Nonlinear contributions from different parts of the core reinforce or cancel one another according to the horizontal phase of the short waves, determining the strength and polarity of the mode-1 tail. A packet of these mode-1 tail waves propagates in the same direction as the core, but its group velocity is lower than the core speed, so the packet moves backward relative to the core.

\item At fixed main-wave amplitude, pycnocline offset, density-jump asymmetry and pycnocline-thickness asymmetry affect the core and its tail in different ways. As the upper pycnocline accounts for a larger share of the density jump, the lower lobe of the core weakens. When the upper pycnocline becomes relatively thicker, the upper lobe weakens. The tails in both families grow stronger as asymmetry increases. At the same far boundary, the isopycnal displacement is upward for density-jump asymmetry and downward for pycnocline-thickness asymmetry. When the two pycnoclines shift upward together, the lobes remain nearly equal in amplitude. The tail first strengthens, then weakens and finally strengthens again with the opposite polarity.

\item A mode-2 core in asymmetric continuous stratification can also occur without a persistent mode-1 tail. Different parts of the core contribute to the nonlinear excitation of the first vertical mode at the matching phase speed. When these contributions cancel exactly, the persistent oscillatory mode-1 tail disappears from the far field.
\end{enumerate}

\FloatBarrier

\appendix
\renewcommand{\theequation}{\thesection\,\arabic{equation}}
\renewcommand{\theHsection}{appendix.\Alph{section}}

\setcounter{table}{0}
\renewcommand{\thetable}{A\arabic{table}}
\renewcommand{\theHtable}{appendix.A.\arabic{table}}

\section{Numerical implementation}\label{sec:A}

For a given stratification, the DJL equations at all grid points, together with a single amplitude condition, determine the discrete displacement field and wave speed. Starting from this augmented system, we describe the scaling of the variables, the preconditioned Newton--Krylov iteration and the continuation in the stratification parameters. The discrete basis functions and parameter path are given in \eqref{eq:2.7} and \eqref{eq:2.13}, respectively.

\subsection{Augmented discrete system and scaling}\label{sec:A.1}

We collect the displacements at the grid points in a matrix \(E\in\mathbb R^{N_z\times N_x}\) with entries \(E_{ji}=\eta(x_i,z_j)\). Stacking the vertical columns in order of horizontal position gives the displacement vector \(\boldsymbol\eta=\operatorname{vec}(E)\). Let \(Z_{ji}=z_j\), and let \(D_{xx}\) and \(D_{zz}\) be the horizontal and vertical second-derivative matrices for the spectral discretization, respectively. The discrete DJL residual is then

\begin{equation}
\boldsymbol F_h(\boldsymbol\eta,c)=
\operatorname{vec}\!\left[
D_{zz}E+ED_{xx}^{\mathsf T}
+\frac{B(Z-E)\odot E}{c^2}
\right],
\label{eq:A.1}
\end{equation}

where \(\odot\) denotes elementwise multiplication and \(B(Z-E)\) is the squared background buoyancy frequency evaluated at the shifted sampling coordinate for each grid point. The basis functions in \eqref{eq:2.7} determine the spectral differentiation operators. The matrix form shows how the terms are related. To evaluate the residual, we apply the differentiation operators using Fourier transforms and evaluate the nonlinear term at the grid points.

Within a Newton correction, the amplitude sampling node \(j_*\) and displacement sign \(\sigma_*\) are fixed. Let \(\boldsymbol e_{j_*}\) be the corresponding coordinate unit vector and set \(\boldsymbol a=(\sigma_*/A_*)\boldsymbol e_{j_*}\). The amplitude constraint residual is then \(g_A=\boldsymbol a^{\mathsf T}\boldsymbol\eta-1\). The Jacobian of the augmented system with respect to the unknown vector \(\boldsymbol y=(\boldsymbol\eta^{\mathsf T},c)^{\mathsf T}\) has the block form

\begin{equation}
\begin{aligned}
J&=\begin{pmatrix}
K&\boldsymbol b\\
\boldsymbol a^{\mathsf T}&0
\end{pmatrix},\\
K&=I_{N_x}\otimes D_{zz}+D_{xx}\otimes I_{N_z}
+\operatorname{diag}[\operatorname{vec}(V)],\\
V&=\frac{B(Z-E)-E\odot B'(Z-E)}{c^2},
\qquad
\boldsymbol b=-\frac{2}{c^3}\operatorname{vec}[B(Z-E)\odot E].
\end{aligned}
\label{eq:A.2}
\end{equation}

Here \(I_n\) is the identity matrix of order \(n\), \(\otimes\) denotes the Kronecker product, and \(\boldsymbol b\) gives the effect of a change in wave speed on the field equations. The scalar equation in the last row depends only on the sampled displacement, so its derivative with respect to wave speed is zero. Equations \eqref{eq:A.2} and \eqref{eq:2.10} give the same analytical linearization. In each Krylov iteration we compute the full Jacobian--vector product by applying spectral differentiation and pointwise multiplication to an arbitrary displacement perturbation, adding the wave-speed perturbation term \(\gamma\boldsymbol b\) and evaluating the linear change in the amplitude constraint.

We use the same augmented structure when fixing the maximum absolute displacement of the continuous spectral interpolant at the core center, \(A=\max_{-H\le z\le 0}|\eta_h(0,z)|=20\,\mathrm{mm}\). Before each correction we locate both the positive and negative extrema of the profile at \(x=0\). We take the height \(z_*\) and sign \(\sigma_*\) of the extremum with the larger absolute value, choosing the positive peak if the magnitudes are equal. Let \(\boldsymbol r_*^{\mathsf T}\) be the row vector that evaluates the full spectral expansion at \((0,z_*)\), so that \(\boldsymbol r_*^{\mathsf T}\boldsymbol\eta=\eta_h(0,z_*)\). The constraint then uses \(\boldsymbol a=(\sigma_*/A_*)\boldsymbol r_*\), giving \(\mathrm Dg_A[v,\gamma]=\sigma_*v_h(0,z_*)/A_*\). We hold \(z_*,\sigma_*\) fixed throughout the Newton correction and recheck the peak of the continuous profile after convergence. If the peak differs from the target by more than the applicable amplitude tolerance, we select the sampling point anew and repeat the correction.

Displacement, wave speed and residual have different dimensions and numerical magnitudes. To balance their scales in the iteration, we take fixed positive values \(\eta_s,c_s,F_s\) as the displacement, wave-speed and DJL residual scales, respectively, and define

\begin{equation}
\begin{aligned}
S_y&=\operatorname{diag}(\eta_s I_N,c_s),
&S_R&=\operatorname{diag}(F_s I_N,1),\\
\widetilde{\boldsymbol R}&=S_R^{-1}\boldsymbol R,
&\widetilde J&=S_R^{-1}JS_y
=\begin{pmatrix}
(\eta_s/F_s)K&\widetilde{\boldsymbol b}\\
\widetilde{\boldsymbol a}^{\mathsf T}&0
\end{pmatrix},\\
\widetilde{\boldsymbol b}&=(c_s/F_s)\boldsymbol b,
&\widetilde{\boldsymbol a}&=\eta_s\boldsymbol a,
\qquad N=N_x\times N_z.
\end{aligned}
\label{eq:A.3}
\end{equation}

Since the amplitude condition is already normalized by \(A_*\), its residual has unit scale. When setting up the initial system, we use the reference solution \((E_{\mathrm r},c_{\mathrm r})\) and its domain dimensions \(H_{\mathrm r},L_{\mathrm r}\) to choose the scales as follows.

\begin{equation}
\eta_s=\max_{i,j}|(E_{\mathrm r})_{ji}|,
\qquad c_s=c_{\mathrm r},
\qquad
F_s=\eta_s\max\!\left[
\left(\frac{\pi}{H_{\mathrm r}}\right)^2,
\left(\frac{\pi}{L_{\mathrm r}}\right)^2,
(1\,\mathrm m)^{-2}
\right].
\label{eq:A.4}
\end{equation}

We carry these scales forward from the initial system and keep them fixed during subsequent amplitude corrections and continuation in stratification. The product of the reference displacement and a second-derivative scale gives \(F_s\) the dimensions of inverse length, as required for the DJL residual. Once the correction in the scaled variables is known, we recover the correction in physical variables from \(\Delta\boldsymbol y=S_y\Delta\widetilde{\boldsymbol y}\).

\subsection{Preconditioned Newton--Krylov solution}\label{sec:A.2}

The preconditioner uses the horizontal averaging approximation in \eqref{eq:2.11}. For the coefficient \(V\) in \eqref{eq:A.2}, we define

\begin{equation}
\overline V_j=\frac{1}{N_x}\sum_iV_{ji},\qquad
K_z=D_{zz}+\operatorname{diag}(\overline{\boldsymbol V}),\qquad
d_{\ell m}=\lambda_\ell-\left(\frac{m\pi}{L}\right)^2.
\label{eq:A.5}
\end{equation}

Here \(\lambda_\ell\) are the eigenvalues of the symmetric part of the numerical matrix \(K_z\). A change of basis to the vertical eigenmodes and an orthogonal cosine transform in the horizontal direction allow us to invert the approximate displacement operator mode by mode using the denominators \(d_{\ell m}\). For near-zero denominators, we impose a lower bound on the magnitude while preserving the sign. The threshold is determined by \(\varepsilon_p\max_{\ell,m}|d_{\ell m}|\) and floating-point precision.

Let \(\mathcal B\) denote the resulting approximate inverse of the scaled displacement block \((\eta_s/F_s)K\). For an augmented right-hand side \((\boldsymbol r^{\mathsf T},r_g)^{\mathsf T}\), we treat the wave speed and amplitude constraint together by block elimination. The action of the inverse preconditioner is then

\begin{equation}
\begin{aligned}
\boldsymbol w&=\mathcal B\widetilde{\boldsymbol b},\qquad
\gamma=\frac{\widetilde{\boldsymbol a}^{\mathsf T}\mathcal B\boldsymbol r-r_g}
{\widetilde{\boldsymbol a}^{\mathsf T}\boldsymbol w},\\
\boldsymbol v&=\mathcal B\boldsymbol r-\boldsymbol w\gamma,\qquad
P^{-1}\begin{pmatrix}\boldsymbol r\\r_g\end{pmatrix}
=\begin{pmatrix}\boldsymbol v\\\gamma\end{pmatrix}.
\end{aligned}
\label{eq:A.6}
\end{equation}

The vectors \(\widetilde{\boldsymbol a}\) and \(\widetilde{\boldsymbol b}\) are defined in \eqref{eq:A.3}. If the scalar denominator is too small for reliable inversion in floating-point arithmetic, the correction fails. At Newton iteration \(k\) we compute the correction using right-preconditioned GMRES \citep{SaadSchultz1986GMRES} and check its linear residual with the full Jacobian as follows.

\begin{equation}
\begin{aligned}
\widetilde J_kP_k^{-1}\boldsymbol z_k&=-\widetilde{\boldsymbol R}_k,\\
\Delta\widetilde{\boldsymbol y}_k&=P_k^{-1}\boldsymbol z_k,\qquad
\Delta\boldsymbol y_k=S_y\Delta\widetilde{\boldsymbol y}_k,\\
r_{\mathrm{lin}}&=
\frac{\|\widetilde J_k\Delta\widetilde{\boldsymbol y}_k+\widetilde{\boldsymbol R}_k\|_2}
{\max(\|\widetilde{\boldsymbol R}_k\|_2,\epsilon_{\mathrm{mach}})}
\leq\tau_{\mathrm{lin}}.
\end{aligned}
\label{eq:A.7}
\end{equation}

Here \(\boldsymbol z_k\) is an auxiliary vector and \(\epsilon_{\mathrm{mach}}\) is the machine precision. We keep \(J_k\) and \(P_k\) fixed during each GMRES solve and rebuild them after accepting a Newton update. We use Armijo backtracking for the update, starting at \(\alpha=1\). A trial step must satisfy \(\|\widetilde{\boldsymbol R}(\boldsymbol y_k+\alpha\Delta\boldsymbol y_k)\|_2\leq(1-\chi\alpha)\|\widetilde{\boldsymbol R}_k\|_2\), together with \(c\geq c_{\min}\) and \(q\in[-H,0]\). Otherwise we set \(\alpha\leftarrow\beta\alpha\). After each accepted update we check nonlinear convergence using \eqref{eq:2.12}. If the scaled update is smaller than the stagnation threshold \(\tau_{\mathrm{step}}\) while the residual still fails the convergence test, we terminate the current correction. Table~\ref{tab:A1} gives the control parameters.

\subsection{Updating the amplitude constraint and continuing in the stratification parameters}\label{sec:A.3}

Continuation on the fixed domain starts from a converged, fully nonlinear, symmetric mode-2 solution \citep{Zhang2027Mode2DJL}. We first correct it to the target amplitude \(A_*\) in symmetric stratification, then advance in segments along \eqref{eq:2.13} to the target stratification. As shown in figure~\ref{fig:2}, for each trial stratification we predict an initial state from the most recently accepted state, then correct the displacement field and wave speed together while holding the trial stratification fixed.

We illustrate the procedure with the nodal peak constraint in \eqref{eq:2.8}. When fixing the peak of the continuous spectral interpolant, we use the same procedure with the sampling point selection and peak check described in Appendix~\ref{sec:A.1}. Let \(\mathcal I_c=\{j+(i-1)N_z:x_i\leq0.2L,\ 1\leq j\leq N_z\}\) be the set of displacement vector indices corresponding to near-core nodes. To use a fixed linear constraint in each Newton correction, we select the sampling index and sign from the current initial guess and rescale the displacement field as follows.

\begin{equation}
j_*=\min\underset{\ell\in\mathcal I_c}{\operatorname{arg\,max}}
|\boldsymbol\eta_\ell|,
\qquad \sigma_*=\operatorname{sign}(\boldsymbol\eta_{j_*}),
\qquad
E^{(0)}=\frac{A_*}{A_h}E.
\label{eq:A.8}
\end{equation}

If the maximum occurs at more than one node, we choose the first in the ordering of the displacement vector. The entire initial displacement field is rescaled to the target amplitude, and the initial wave speed is retained. We then hold \(j_*,\sigma_*\) fixed and carry out the correction described in Appendices~\ref{sec:A.1} and \ref{sec:A.2}. Once the field equations and the constraint at the sampling point satisfy the convergence criteria, we recompute \(A_h\) over the entire near-core region. If \eqref{eq:2.8} is satisfied, we accept the solution at this position on the stratification path. If the actual peak is still outside the tolerance, we follow the return path in figure~\ref{fig:2}(b), select the sampling point anew in the converged field and rescale the displacement, retaining the wave speed obtained in this correction. If the linear correction or backtracking fails, the iteration stagnates, or the maximum number of corrections is reached without the conditions being met, we return to the outer continuation procedure through the lower exit in figure~\ref{fig:2}(b).

We use the stratification path in \eqref{eq:2.13}. Let \(s_n\) denote the last accepted position on the path, \(\boldsymbol y_n\) the corresponding displacement field and wave speed, and \(\Delta s_n\) the current trial step size. The trial position is \(s_{\mathrm t}=\min(1,s_n+\Delta s_n)\). For each trial we use \(\boldsymbol y_n\) as the initial guess or construct a secant predictor from neighboring converged states, then carry out the amplitude correction described above with the new background profile. The new solution replaces the last accepted state only if the equation residual, field validity and actual peak all pass their respective checks. We adjust the step size according to

\begin{equation}
\Delta s_{n+1}=\begin{cases}
\min(\Delta s_{\max},\gamma_+\Delta s_n),
&\text{if the correction succeeds},\\
\gamma_-\Delta s_n,
&\text{if the correction fails}
\end{cases}
\label{eq:A.9}
\end{equation}

After a successful correction, we update the path position to \(s_{\mathrm t}\). On the failure branch in figure~\ref{fig:2}(a), we retain \(s_n\) and its accepted state \(\boldsymbol y_n\) and construct a new trial stratification with a smaller step size. Thus \(\Delta s_n\) controls the change in the stratification parameters, while \(\alpha\) controls the Newton update at fixed stratification. If the required step size falls below \(\Delta s_{\min}\), or if the maximum number of stratification trials is reached before the target, we terminate continuation along that path and retain the last accepted solution. This procedure adapts the change in stratification to the local difficulty of the solve while keeping the domain and grid fixed. At \(s=1\) we recompute the full residual and near-core peak for the target stratification to confirm that the solution satisfies the specified conditions.

Table~\ref{tab:A1} lists the control parameters for the standard Newton correction and for continuation in segments along the three single-parameter paths. On each segment \(s\) increases from 0 at the last accepted endpoint to 1 at the next target. We take \(\Delta s_{\max}=1/16\) for the first three segments of family P and \(1/32\) for all other segments. The internal GMRES tolerance controls the computation of the linear update. We use \(\tau_{\mathrm{lin}}\) for the independent check in \eqref{eq:A.7} and \(\tau_{\mathrm{step}}\) to detect stagnation. Equation \eqref{eq:2.12} determines nonlinear convergence in the standard calculations. We tighten the thresholds when refining the parameter values for tail-free solutions.

\begin{table}
\renewcommand{\arraystretch}{1.10}
\centering\small
\begin{tabularx}{\linewidth}{@{}>{\raggedright\arraybackslash}p{.23\linewidth}lY@{}}
\toprule
Parameter & Value & Purpose \\
\midrule
\(\varepsilon_p\) & \(10^{-7}\) & Relative lower bound on the magnitudes of the spectral denominators in the preconditioner \\
Internal relative tolerance for GMRES & \(10^{-8}\) & Stopping criterion for the Krylov iteration \\
\(\tau_{\mathrm{lin}}\) & \(5\times10^{-7}\) & Upper bound on the actual scaled linear residual \\
\(\chi\) & \(10^{-4}\) & Required residual decrease during backtracking \\
\(\beta\) & \(1/2\) & Reduction factor for a trial Newton step \\
\(\tau_{\mathrm{step}}\) & \(10^{-10}\) & Stagnation threshold for the scaled accepted step \\
\(c_{\min}\) & \(0.01\,\mathrm{m\,s^{-1}}\) & Lower bound on the trial wave speed \\
\(\Delta s_0\) & \(1/32\) & Initial step size in each continuation segment \\
\(\Delta s_{\min},\Delta s_{\max}\) & \(1/1024,\ 1/32\text{--}1/16\) & Step size bounds in each continuation segment \\
\(\gamma_+,\gamma_-\) & \(1.25,\ 1/2\) & Step size factors after a successful or failed correction, respectively \\
\bottomrule
\end{tabularx}
\caption{Main control parameters for the standard Newton correction and for continuation in segments along the three single-parameter paths.}
\label{tab:A1}
\end{table}

For each converged field we record \(1-\eta_z\), the density gradient \(\rho_z=\bar\rho'(q)(1-\eta_z)\) and the streamlines in the wave-moving frame to examine the local density and recirculation structure. We use the central profile and horizontal envelope to examine the two-lobed mode-2 core. Tail post-processing follows \eqref{eq:2.14}--\eqref{eq:2.19}, with the mean and the first three harmonics retained in the baseline fit. In Section~\ref{sec:2.3} we use the original horizontal nodes and a common wavenumber determined in the main fitting window to compare the three windows extending from \(0.6L\), \(0.7L\) and \(0.8L\), respectively, to \(L\). For the comparison of the three types of stratification asymmetry, we sample the spectral reconstruction at 401 equally spaced points in each window. The main window is \([0.7L,L]\), and the auxiliary windows are \([0.6L,0.9L]\) and \([0.8L,L]\). We optimize the wavenumber separately in each window and extend the fit to six harmonics as a check. When optimizing the wavenumber, we first search over \([0.92k_*,1.08k_*]\), obtaining the harmonic coefficients by linear least squares at each trial wavenumber. For the three types of asymmetry we then refine the wavenumber and harmonic coefficients jointly.

\FloatBarrier

\setcounter{table}{0}
\renewcommand{\thetable}{B\arabic{table}}
\renewcommand{\theHtable}{appendix.B.\arabic{table}}

\section{Numerical checks on the tail-free solutions}\label{sec:B}

Table~\ref{tab:B1} summarizes the numerical checks on the two tail-free states obtained by adjusting the pycnocline position and by adjusting the density jumps at fixed pycnocline offset, respectively. For each column, we retain the stratification parameters of the corresponding tail-free solution and hold the maximum absolute displacement on the spectrally interpolated core-center profile at \(A=20\,\mathrm{mm}\). In one domain-length check we extend the half-domain by one quarter of the resonant wavelength of the corresponding baseline field, and in the other we extend it by \(0.50\,\mathrm m\), where \(\lambda_*=2\pi/k_*\) is the resonant wavelength. In each domain we determine \(A_1\) in its own fitting window \(0.7L\leq x\leq L\), holding the wavenumber fixed at the resonant value and fitting a mean and the first three harmonics. Starting from the tail-free solution obtained by adjusting the pycnocline position, we decrease \(\epsilon_P\) by \(10^{-6}\) in one calculation and increase it by the same amount in another, both on the original grid. The resulting mode-1 displacements \(T\) at the right boundary are approximately \(+5.36\times10^{-11}\) and \(-5.36\times10^{-11}\,\mathrm m\), respectively.

\begin{table}
\renewcommand{\arraystretch}{1.10}
\centering\small
\begin{tabularx}{\linewidth}{@{}Y>{\centering\arraybackslash}p{.23\linewidth}>{\centering\arraybackslash}p{.19\linewidth}@{}}
\toprule
Quantity & Tail-free solution obtained by adjusting the pycnocline offset & \(P5+D_\star\) \\
\midrule
\(A_1\) on the \(512\times480\) grid (m) & \(1.47\times10^{-15}\) & \(1.34\times10^{-15}\) \\
\(A_1\) on the \(768\times720\) grid (m) & \(4.47\times10^{-14}\) & \(1.14\times10^{-13}\) \\
\(A_1\) on the \(1024\times960\) grid (m) & \(4.46\times10^{-14}\) & \(1.13\times10^{-13}\) \\
\(A_1\) after extending the half-domain by \(\lambda_*/4\) (m) & \(1.64\times10^{-15}\) & \(1.59\times10^{-15}\) \\
\(A_1\) after extending the half-domain by \(0.50\,\mathrm m\) (m) & \(3.09\times10^{-15}\) & \(5.12\times10^{-15}\) \\
Relative \(L_2\) difference from the original full field upon return to the original parameters & \(3.01\times10^{-13}\) & \(3.09\times10^{-14}\) \\
Relative \(L_2\) difference between the mode-2 coefficient and its cosh reconstruction & \(4.51\times10^{-9}\) & \(5.47\times10^{-9}\) \\
Percentage of the original orthogonal residual field's \(L_2\) norm remaining after removal of the mode-2 component & \(0.00166\%\) & \(0.00166\%\) \\
\bottomrule
\end{tabularx}
\caption{Numerical checks for the two paths to tail suppression. Small values of the tail measures are assessed in light of their variation with grid resolution and the differences between extraction methods. The mode-2 reconstruction and the orthogonal remainder are used to identify the decaying outer part of the core that remains in the far field.}
\label{tab:B1}
\end{table}

\FloatBarrier


\begin{thebibliography}{28}
\expandafter\ifx\csname natexlab\endcsname\relax\def\natexlab#1{#1}\fi
\def\au#1{#1} \def\ed#1{#1} \def\yr#1{#1}\def\at#1{#1}\def\jt#1{\textit{#1}}
  \def\bt#1{#1}\def\bvol#1{\textbf{#1}} \def\vol#1{#1} \def\pg#1{#1}
  \def\publ#1{#1}\def\arxiv#1{#1}\def\org#1{#1}\def\st#1{\textit{#1}}

\bibitem[Akylas \& Grimshaw(1992)]{Akylas1992OscillatoryTails}
{\sc \au{Akylas, T.~R.} \& \au{Grimshaw, R. H.~J.}} \yr{1992}  \at{Solitary
  internal waves with oscillatory tails}.  \jt{Journal of Fluid Mechanics}
  \bvol{242},  \pg{279--298}.

\bibitem[Barros {\em et~al.\/}(2020)Barros, Choi \&
  Milewski]{Barros2020StronglyNonlinear}
{\sc \au{Barros, Ricardo}, \au{Choi, Wooyoung} \& \au{Milewski, Paul~A.}}
  \yr{2020}  \at{Strongly nonlinear effects on internal solitary waves in
  three-layer flows}.  \jt{Journal of Fluid Mechanics}  \bvol{883},  \pg{A16}.

\bibitem[Brandt \& Shipley(2014)]{Brandt2014Mode2MassTransport}
{\sc \au{Brandt, A.} \& \au{Shipley, K.~R.}} \yr{2014}  \at{Laboratory
  experiments on mass transport by large amplitude mode-2 internal solitary
  waves}.  \jt{Physics of Fluids}  \bvol{26}~(4),  \pg{046601}.

\bibitem[Carr {\em et~al.\/}(2015)Carr, Davies \&
  Hoebers]{CarrDaviesHoebers2015Mode2Stability}
{\sc \au{Carr, M.}, \au{Davies, P.~A.} \& \au{Hoebers, R.~P.}} \yr{2015}
  \at{Experiments on the structure and stability of mode-2 internal
  solitary-like waves propagating on an offset pycnocline}.  \jt{Physics of
  Fluids}  \bvol{27}~(4),  \pg{046602}.

\bibitem[Deepwell \& Stastna(2016)]{DeepwellStastna2016Mode2MassTransport}
{\sc \au{Deepwell, David} \& \au{Stastna, Marek}} \yr{2016}  \at{Mass transport
  by mode-2 internal solitary-like waves}.  \jt{Physics of Fluids}
  \bvol{28}~(5),  \pg{056606}.

\bibitem[Doak {\em et~al.\/}(2022)Doak, Barros \& Milewski]{Doak2022Mode2DJL}
{\sc \au{Doak, A.}, \au{Barros, R.} \& \au{Milewski, P.~A.}} \yr{2022}
  \at{Large mode-2 internal solitary waves in three-layer flows}.  \jt{Journal
  of Fluid Mechanics}  \bvol{953},  \pg{A42}.

\bibitem[Doak {\em et~al.\/}(2026)Doak, Barros \&
  Milewski]{Doak2026ContinuousStratificationsPreprint}
{\sc \au{Doak, Alex}, \au{Barros, Ricardo} \& \au{Milewski, Paul~A.}} \yr{2026}
  Mode-2 solitary waves in continuous stratifications. Preprint,
  arXiv:2610.37289v1, submitted 27 October 2026.

\bibitem[Dubreil-Jacotin(1932)]{DubreilJacotin1932PermanentWaves}
{\sc \au{Dubreil-Jacotin, Marie-Louise}} \yr{1932}  \at{Sur les ondes de type
  permanent dans les liquides h{\'e}t{\'e}rog{\`e}nes}.  \jt{Atti Accademia
  Nazionale dei Lincei. Rendiconti della Classe di Scienze Fisiche, Matematiche
  e Naturali (ser. 6)}  \bvol{15},  \pg{814--819}.

\bibitem[Dunphy {\em et~al.\/}(2011)Dunphy, Subich \&
  Stastna]{DunphySubichStastna2011Spectral}
{\sc \au{Dunphy, Michael}, \au{Subich, Christopher} \& \au{Stastna, Marek}}
  \yr{2011}  \at{Spectral methods for internal waves: Indistinguishable density
  profiles and double-humped solitary waves}.  \jt{Nonlinear Processes in
  Geophysics}  \bvol{18}~(3),  \pg{351--358}.

\bibitem[Li \& Zhang(2026)]{LiZhang2026NeuralDJLPreprint}
{\sc \au{Li, Qiang} \& \au{Zhang, Yaoyin}} \yr{2026} Selection versus
  residuals: deep-learning solvers for the {Dubreil-Jacotin-Long} equation and
  application to mode-2 internal solitary waves. Preprint, arXiv:2611.09498v1,
  submitted 6 November 2026.

\bibitem[Long(1953)]{Long1953StratifiedFluidsI}
{\sc \au{Long, Robert~R.}} \yr{1953}  \at{Some aspects of the flow of
  stratified fluids: I. a theoretical investigation}.  \jt{Tellus}
  \bvol{5}~(1),  \pg{42--58}.

\bibitem[Olsthoorn {\em et~al.\/}(2013)Olsthoorn, Baglaenko \&
  Stastna]{OlsthoornBaglaenkoStastna2013Mode2Asymmetry}
{\sc \au{Olsthoorn, Jason}, \au{Baglaenko, Anton} \& \au{Stastna, Marek}}
  \yr{2013}  \at{Analysis of asymmetries in propagating mode-2 waves}.
  \jt{Nonlinear Processes in Geophysics}  \bvol{20}~(1),  \pg{59--69}.

\bibitem[Peng {\em et~al.\/}(2026)Peng, Liu, Li, Ning, Chen, Sun, Sangmanee \&
  Fang]{Peng2026AndamanMode1}
{\sc \au{Peng, Yuchen}, \au{Liu, Yanliang}, \au{Li, Kuiping}, \au{Ning,
  Chunlin}, \au{Chen, Liang}, \au{Sun, Lina}, \au{Sangmanee, Chalermrat} \&
  \au{Fang, Yue}} \yr{2026}  \at{Internal wave behaviors in the central
  {Andaman Sea} observed by a moored buoy}.  \jt{Deep Sea Research Part I:
  Oceanographic Research Papers}  \bvol{230},  \pg{104715}.

\bibitem[Ramp {\em et~al.\/}(2012)Ramp, Yang, Reeder \&
  Bahr]{Ramp2012Mode2HengChun}
{\sc \au{Ramp, S.~R.}, \au{Yang, Y.~J.}, \au{Reeder, D.~B.} \& \au{Bahr,
  F.~L.}} \yr{2012}  \at{Observations of a mode-2 nonlinear internal wave on
  the northern {Heng-Chun Ridge} south of {Taiwan}}.  \jt{Journal of
  Geophysical Research: Oceans}  \bvol{117}~(C3),  \pg{C03043}.

\bibitem[Rayson {\em et~al.\/}(2019)Rayson, Jones \&
  Ivey]{Rayson2019Mode2Observations}
{\sc \au{Rayson, Matthew~D.}, \au{Jones, Nicole~L.} \& \au{Ivey, Gregory~N.}}
  \yr{2019}  \at{Observations of large-amplitude mode-2 nonlinear internal
  waves on the {Australian North West Shelf}}.  \jt{Journal of Physical
  Oceanography}  \bvol{49}~(1),  \pg{309--328}.

\bibitem[Rus{\aa}s \& Grue(2002)]{RusasGrue2002ConjugateFlows}
{\sc \au{Rus{\aa}s, Per-Olav} \& \au{Grue, John}} \yr{2002}  \at{Solitary waves
  and conjugate flows in a three-layer fluid}.  \jt{European Journal of
  Mechanics - B/Fluids}  \bvol{21}~(2),  \pg{185--206}.

\bibitem[Saad \& Schultz(1986)]{SaadSchultz1986GMRES}
{\sc \au{Saad, Youcef} \& \au{Schultz, Martin~H.}} \yr{1986}  \at{{GMRES}: A
  generalized minimal residual algorithm for solving nonsymmetric linear
  systems}.  \jt{SIAM Journal on Scientific and Statistical Computing}
  \bvol{7}~(3),  \pg{856--869}.

\bibitem[Salloum {\em et~al.\/}(2012)Salloum, Knio \&
  Brandt]{Salloum2012Mode2MassTransport}
{\sc \au{Salloum, Maher}, \au{Knio, Omar~M.} \& \au{Brandt, Alan}} \yr{2012}
  \at{Numerical simulation of mass transport in internal solitary waves}.
  \jt{Physics of Fluids}  \bvol{24}~(1),  \pg{016602}.

\bibitem[Sha \& Vanden-Broeck(1997)]{ShaVandenBroeck1997Stratification}
{\sc \au{Sha, Huyun} \& \au{Vanden-Broeck, J.-M.}} \yr{1997}  \at{Internal
  solitary waves with stratification in density}.  \jt{The Journal of the
  Australian Mathematical Society. Series B. Applied Mathematics}
  \bvol{38}~(4),  \pg{563--580}.

\bibitem[Shroyer {\em et~al.\/}(2010)Shroyer, Moum \&
  Nash]{Shroyer2010Mode2Shelf}
{\sc \au{Shroyer, E.~L.}, \au{Moum, J.~N.} \& \au{Nash, J.~D.}} \yr{2010}
  \at{Mode 2 waves on the continental shelf: Ephemeral components of the
  nonlinear internal wavefield}.  \jt{Journal of Geophysical Research: Oceans}
  \bvol{115}~(C7),  \pg{C07001}.

\bibitem[Shroyer {\em et~al.\/}(2011)Shroyer, Moum \&
  Nash]{Shroyer2011NewJerseyShelf}
{\sc \au{Shroyer, E.~L.}, \au{Moum, J.~N.} \& \au{Nash, J.~D.}} \yr{2011}
  \at{Nonlinear internal waves over {New Jersey}'s continental shelf}.
  \jt{Journal of Geophysical Research: Oceans}  \bvol{116}~(C3),  \pg{C03022}.

\bibitem[Stastna \& Legare(2024)]{StastnaLegare2024ShoalingPerspectives}
{\sc \au{Stastna, Marek} \& \au{Legare, Sierra}} \yr{2024}  \at{Simulations of
  shoaling large-amplitude internal waves: Perspectives and outlook}.
  \jt{Flow}  \bvol{4},  \pg{E11}.

\bibitem[Terletska {\em et~al.\/}(2016)Terletska, Jung, Talipova, Maderich,
  Brovchenko \& Grimshaw]{Terletska2016BreatherStep}
{\sc \au{Terletska, Kateryna}, \au{Jung, Kyung~Tae}, \au{Talipova, Tatiana},
  \au{Maderich, Vladimir}, \au{Brovchenko, Igor} \& \au{Grimshaw, Roger}}
  \yr{2016}  \at{Internal breather-like wave generation by the second mode
  solitary wave interaction with a step}.  \jt{Physics of Fluids}
  \bvol{28}~(11),  \pg{116602}.

\bibitem[Tung {\em et~al.\/}(1982)Tung, Chan \& Kubota]{Tung1982LongMode2}
{\sc \au{Tung, Ka-Kit}, \au{Chan, Tony~F.} \& \au{Kubota, Toshi}} \yr{1982}
  \at{Large amplitude internal waves of permanent form}.  \jt{Studies in
  Applied Mathematics}  \bvol{66}~(1),  \pg{1--44}.

\bibitem[Turkington {\em et~al.\/}(1991)Turkington, Eydeland \&
  Wang]{TurkingtonEydelandWang1991DJL}
{\sc \au{Turkington, Bruce}, \au{Eydeland, Alexander} \& \au{Wang, Sheng}}
  \yr{1991}  \at{A computational method for solitary internal waves in a
  continuously stratified fluid}.  \jt{Studies in Applied Mathematics}
  \bvol{85}~(2),  \pg{93--127}.

\bibitem[Yang {\em et~al.\/}(2023)Yang, Jan, Yang, Chang, Wang, Wang, Ramp,
  Reeder \& Ko]{Yang2023Mode1Seaglider}
{\sc \au{Yang, Kai-Chieh}, \au{Jan, Sen}, \au{Yang, Yiing~Jang}, \au{Chang,
  Ming-Huei}, \au{Wang, Joe}, \au{Wang, Shih-Hong}, \au{Ramp, Steven~R.},
  \au{Reeder, D.~Benjamin} \& \au{Ko, Dong~S.}} \yr{2023}  \at{Anatomy of
  mode-1 internal solitary waves derived from {Seaglider} observations in the
  northern {South China Sea}}.  \jt{Journal of Physical Oceanography}
  \bvol{53}~(11),  \pg{2519--2536}.

\bibitem[Yang {\em et~al.\/}(2009)Yang, Fang, Chang, Ramp, Kao \&
  Tang]{Yang2009Mode2Observations}
{\sc \au{Yang, Yiing~Jang}, \au{Fang, Ying~Chih}, \au{Chang, Ming-Huei},
  \au{Ramp, Steven~R.}, \au{Kao, Chih-Chung} \& \au{Tang, Tswen~Yung}}
  \yr{2009}  \at{Observations of second baroclinic mode internal solitary waves
  on the continental slope of the northern {South China Sea}}.  \jt{Journal of
  Geophysical Research: Oceans}  \bvol{114}~(C10),  \pg{C10003}.

\bibitem[Zhang {\em et~al.\/}(2027)Zhang, Zhang, Chen, Li \&
  Han]{Zhang2027Mode2DJL}
{\sc \au{Zhang, Zihan}, \au{Zhang, Qinghe}, \au{Chen, Tongqing}, \au{Li,
  Xiayang} \& \au{Han, Tao}} \yr{2027}  \at{Numerical solutions of the
  {Dubreil-Jacotin-Long} equation for second baroclinic mode internal solitary
  waves}.  \jt{Communications in Nonlinear Science and Numerical Simulation}
  \bvol{167},  \pg{111123},
  {\href{https://doi.org/10.1016/j.cnsns.2026.111123}{doi:10.1016/j.cnsns.2026.111123}}.

\end{thebibliography}
\end{document}